\documentclass[]{elsarticle}

\usepackage[
    a4paper,
    left=25mm,
    right=25mm,
    top=25mm,
    bottom=25mm
]{geometry}
\usepackage{fancyhdr}
\fancypagestyle{pprintTitle}{%
  \fancyhf{}
  \fancyfoot[L]{\footnotesize\itshape Preprint submitted to Elsevier}
  \fancyfoot[R]{\footnotesize\itshape December 1, 2026}

}

\usepackage[T1]{fontenc}
\usepackage{lmodern}

\usepackage{amsmath}
\usepackage{amsfonts,amsbsy}
\usepackage{mathtools}
\usepackage{amssymb}
\usepackage{mathrsfs}
\usepackage{array}
\newtheorem{remark}{Remark}

\usepackage[exponent-product = \cdot]{siunitx}
\DeclareSIUnit\nounit{\relax}

\usepackage[table,dvipsnames]{xcolor}

\definecolor{APnote}{HTML}{8B2E5F}

\usepackage{graphicx}
\usepackage{tikz}

\usetikzlibrary{fit, backgrounds,
shapes.geometric,
arrows.meta,                        
calc,                               
decorations.pathmorphing,           
backgrounds,                        
positioning,                        
arrows
}

\usepackage[nolist]{acronym}

\usepackage{hyperref}
\usepackage[nameinlink, capitalize]{cleveref}
\crefname{equation}{}{}
\crefname{appendix}{}{}

\usepackage[labelfont=bf, figurename=Fig.]{caption}
\usepackage{subcaption}
\usepackage{multirow}
\usepackage{booktabs}
\usepackage{enumitem}
\usepackage{tabularx}

\usepackage{pgfplots}
\pgfplotsset{compat=1.18}
\usepgfplotslibrary{fillbetween,groupplots}
\usetikzlibrary{calc,positioning,arrows.meta}

\newcommand{\bm}[1]{\boldsymbol{#1}}

\newcommand{\strainTensor}{\ten{\varepsilon}}
\newcommand{\stressTensor}{\ten{\sigma}}
\newcommand{\deviatoricStress}{\ten{s}}
\newcommand{\pressure}{\sca{p}}
\newcommand{\identityTensor}{\ten{I}}
\newcommand{\internalVars}{\bm{\alpha}}
\newcommand{\maxwellStrain}{\ten{\alpha}}
\newcommand{\viscoplasticStrain}{\ten{\alpha}_{\mathrm{I}}}
\newcommand{\isoHardeningVar}{\sca{\alpha}_{\mathrm{II}}}
\newcommand{\kinHardeningVar}{\ten{\alpha}_{\mathrm{III}}}
\newcommand{\freeEnergy}{\psi}
\newcommand{\freeEnergyInc}{\bar{\psi}}
\newcommand{\dissipation}{\mathscr{D}}
\newcommand{\dualDissipation}{\pi^{*}}
\newcommand{\dualDissipationInc}{\bar{\pi}^{*}}
\newcommand{\dualdissipationVEInc}{\dualDissipationInc_\mathrm{VE}}
\newcommand{\dualdissipationVPInc}{\dualDissipationInc_\mathrm{VP}}
\newcommand{\dualdissipationEPInc}{\dualDissipationInc_\mathrm{EP}}
\newcommand{\drivingForce}{\ten{\mathcal{A}}}
\newcommand{\drivingForcescalar}{{\mathcal{A}}}
\newcommand{\drivingForceDis}{\drivingForce}
\newcommand{\drivingForceDisscalar}{\drivingForcescalar}
\newcommand{\loadingProgram}{\mathcal{E}}
\newcommand{\loadingMode}{\ell}
\newcommand{\closureOperator}{\mathcal{C}}

\newcommand{\indMaxwell}{\mathrm{MW}}
\newcommand{\shearModulus}{G}
\newcommand{\maxwellShearModulus}{G_{\indMaxwell}}
\newcommand{\maxwellRelaxationTime}{g_{\indMaxwell}}
\newcommand{\yieldStress}{\sigma_y}
\newcommand{\vpViscosity}{\eta_p}
\newcommand{\isoHardeningModulus}{H_{\mathrm{iso}}}
\newcommand{\kinHardeningModulus}{H_{\mathrm{kin}}}

\newcommand{\coverageFor}[1]{\mathrm{C}_{95\%,#1}}

\newcommand{\materialParams}{\bm{\kappa}}
\newcommand{\numMaterialParams}{n_{\kappa}}
\newcommand{\reducedMaterialParams}{\bm{\tilde{\kappa}}}
\newcommand{\numReducedMaterialParams}{\tilde{n}_{\kappa}}
\newcommand{\gpParams}{\bm{w}}
\newcommand{\gpParamsOptimal}{\bm{w}^{*}}
\newcommand{\nfParams}{\bm{\theta}_{\mathrm{NF}}}
\newcommand{\nfParamsOptimal}{\bm{\theta}_{\mathrm{NF}}^{*}}
\newcommand{\reducedNFParams}{\tilde{\bm{\theta}}_{\mathrm{NF}}}
\newcommand{\reducedNFParamsOptimal}{\tilde{\bm{\theta}}_{\mathrm{NF}}^{*}}
\newcommand{\criticParams}{\bm{\theta}_{\mathrm C}}

\newcommand{\dataSet}{\mathcal{D}}
\newcommand{\observedDataVectorTest}{\mathbf{d}_{\mathrm{f}}^{(\indTests)}}

\newcommand{\numTests}{n_{\mathrm{r}}}
\newcommand{\indTests}{r}
\newcommand{\setTestIndices}{\mathcal{R}}
\newcommand{\numStressQuantitiesTesti}{n_{C^{(\indTests)}}}
\newcommand{\setTests}{\mathcal{T}}

\newcommand{\referenceResponseVector}{\mathbf{f}_{\mathrm{ref}}}
\newcommand{\referenceResponseVectorTest}{\mathbf{f}_{\mathrm{ref}}^{(\indTests)}}
\newcommand{\integrationResponseVectorTest}{\mathbf{f}_{\mathrm{int}}^{(\indTests)}}
\newcommand{\referenceIntegrationResponseVectorTest}{\mathbf{f}_{\mathrm{int}}^{(\indTests)}\left(\materialParams^{\star};       \loadingProgram^{(\indTests)}\right)}
\newcommand{\noisyIntegrationResponseVectorTest}{\hat{\mathbf{f}}_{\mathrm{int}}^{(\indTests)}}

\newcommand{\stressExtractionMap}{\mathbf{O}^{(\loadingMode)}}
\newcommand{\stressExtractionMapForTest}[1]{\mathbf{O}^{(\loadingMode^{(#1)})}}
\newcommand{\stressExtractionMapTest}{\stressExtractionMapForTest{\indTests}}
\newcommand{\stressExtractionMapSpecific}[1]{\mathbf{O}^{(\mathrm{#1})}}
\newcommand{\measurementGridSelectionOperator}{\mathbf{S}}

\newcommand{\gpCovarianceMatrix}{\ten{K}}
\newcommand{\gpCovarianceMatrixNoise}{\tildeten{K}}

\newcommand{\gp}{\mathcal{N}}

\newcommand{\gpInput}{\vec{x}}
\newcommand{\gpInputDifferent}{\vec{x}'}

\newcommand{\gpKernelOutputScale}{\sigma_{\mathrm f}}

\newcommand{\errorCovariance}{\bm{\Sigma}_{\epsilon}}
\newcommand{\errorCovarianceFit}{\bm{\Sigma}_{\epsilon,\mathrm{fit}}}
\newcommand{\relativeErrorStddev}{\sigma_{\mathrm{rel}}}
\newcommand{\minErrorStddev}{\sigma_{\mathrm{min}}}

\newcommand{\func}{\mathbf{f}}
\newcommand{\functest}{\mathbf{f}^{(\indTests)}}

\newcommand{\numFuncPoints}{n_{\mathrm{s}}}
\newcommand{\indFuncPoints}{d}
\newcommand{\indFuncPointsTesti}{\indFuncPoints^{(\indTests)}}

\newcommand{\numFuncPointsTesti}{n_{\indFuncPointsTesti}}
\newcommand{\funcGP}{\mathbf{f}_{\mathrm{GP}}}
\newcommand{\funcModel}{\mathbf{f}_{\mathrm{M}}}

\newcommand{\funcModelDensityNF}{p_{\mathrm{M}}(\func;\nfParams)}
\newcommand{\funcModelDensityTest}{p_{\mathrm{M}}^{(\indTests)}(\functest;\nfParams)}

\newcommand{\responseStandardization}{\operatorname{Z}}
\newcommand{\testewiseWDiscrepancy}{D^{(\indTests)}_{W_1}}

\newcommand{\criticFunction}{\sca{f}_{\mathrm C}}
\newcommand{\lipschitzPenaltyCoefficient}{\lambda_{\mathrm{L}}}

\newcommand{\materialParamsDensity}{p_{\kappa}(\materialParams)}
\newcommand{\materialParamsDensityNF}{p_{\kappa}(\materialParams; \nfParams)}
\newcommand{\materialParamsDensityNFoptimized}{p_{\kappa}(\materialParams; \nfParamsOptimal)}
\newcommand{\materialParamsDensityOptimal}{p_{\kappa}^{*}(\materialParams)}
\newcommand{\reducedMaterialParamsDensityNFOptimized}{p_{\tilde{\kappa}}(\reducedMaterialParams;\reducedNFParamsOptimal)}
\newcommand{\reducedMaterialParamsDensity}{p_{\tilde{\kappa}}(\reducedMaterialParams)}
\newcommand{\gpposteriordensitytestwise}{p_{\mathrm{GP}}^{(\indTests)}(\func^{(\indTests)})}

\newcommand{\condresponsedensitytestwise}{p\!\left(\func^{(\indTests)}\mid\dataSet^{(\indTests)}\right)}

\newcommand{\parametersToStateMap}{\vec{T}_{\mathrm{M}}}
\newcommand{\parametersToStateMapPush}{(\vec{T}_{\mathrm{M}})_{\sharp p_{\kappa}}(\func)}
\newcommand{\parametersToStateMapPushnof}{(\vec{T}_{\mathrm{M}})_{\sharp p_{\kappa}}}

\newcommand{\nfTransform}{\vec{T}}
\newcommand{\nfNumTransforms}{n_{\mathrm{T}}}
\newcommand{\nfIntermediateSamples}{\vec{z}}
\newcommand{\nfBaseSamples}{\nfIntermediateSamples^{(0)}}

\newcommand{\totalSobolIndex}{\sca{S}_{\mathrm{T}}}

\newcommand{\totalSobolIndexAveraged}{\barsca{S}_{\mathrm{T}}}

\DeclareMathOperator*{\argmin}{arg\,min}
\DeclareMathOperator*{\argmax}{arg\,max}

\newcommand{\norm}[1]{\left\lVert#1\right\rVert_\mathrm{F}}
\newcommand{\dev}[1]{\operatorname{dev}\left(#1\right)}

\newcommand{\sca}[1]{ \ensuremath{#1} }
\newcommand{\barsca}[1]{ \ensuremath{ \bar{ \sca{#1} } } }

\renewcommand{\vec}[1]{ \ensuremath{ \mathbf{#1} } }

\newcommand{\ten}[1]{\ensuremath{ \boldsymbol{ \mathsf{#1} } } }

\newcommand{\tildeten}[1]{\ensuremath{ \tilde{ \ten{#1} } } }

\newcommand{\elm}[1]{{\, \in \mathbb{R}}^{#1}}

\newcommand{\transpose}{^{\top}}
\newcommand{\tr}[1]{\operatorname{tr}\left(#1\right)}

\begin{document}

\acrodef{MCMC}[MCMC]{Markov chain Monte Carlo}
\acrodef{NN}[NN]{neural network}
\acrodef{UQ}[UQ]{uncertainty quantification}
\acrodef{NF}[NF]{normalizing flow}
\acrodef{GP}[GP]{Gaussian process}
\acrodef{ARD}[ARD]{automatic relevance determination}
\acrodef{UT}[UT]{uniaxial tension}
\acrodef{PS}[PS]{pure shear}
\acrodef{MADE}[MADE]{masked autoencoder for distribution estimation}
\acrodef{RMSE}[RMSE]{root mean squared error}
\acrodef{R2}[$R^{2}$]{coefficient of determination}
\acrodef{GSM}[GSM]{generalized standard material}
\acrodef{CANN}[CANN]{constitutive artificial neural network}
\acrodef{EUCLID}[EUCLID]{efficient unsupervised constitutive law identification and discovery}
\acrodef{CKAN}[CKAN]{constitutive Kolmogorov-Arnold network}
\acrodef{KDE}[KDE]{kernel density estimation}
\acrodef{PANN}[PANN]{physics-augmented neural network}
\acrodef{KAN}[KAN]{Kolmogorov–Arnold network}
\acrodef{MLP}[MLP]{multilayer perceptrons}
\acrodef{IAF}[IAF]{inverse autoregressive flow}
\acrodef{PDF}[PDF]{probability density function}

\begin{frontmatter}

\title{Statistical model distillation for discovery of inelastic constitutive models with quantified uncertainty}
\author[1]{Atharva Potnis\corref{cor1}} \ead{a.potnis@tu-braunschweig.de}
\author[1]{Jorge-Humberto Urrea-Quintero} \ead{jorge.urrea-quintero@tu-braunschweig.de}
\author[1]{David Anton} \ead{d.anton@tu-braunschweig.de}
\author[1]{Henning Wessels} \ead{h.wessels@tu-braunschweig.de}
\cortext[cor1]{Corresponding author}

\affiliation[1]{organization={Technische Universität Braunschweig, Institute of Applied Mechanics}, addressline={Pockelsstraße 3}, postcode={38106}, city={Braunschweig}, country={Germany}}

\begin{abstract}

\noindent We present a probabilistic framework based on statistical model distillation to discover inelastic constitutive material models with quantified uncertainties. Noisy and finite stress-strain observations are subject to non-negligible uncertainty. As a consequence, relying on a deterministic point estimate of the material parameters can lead to overconfident constitutive model identification and predictions. The proposed framework infers a joint probability density over the parameters of a generalized standard material model by matching its history-dependent stress response density to a Gaussian process conditioned on noisy stress-strain observations. Neural network based normalizing flows represent expressive material parameter densities, which are determined by minimizing the Wasserstein-1 distance between the target and the response density induced by the constitutive model. This transfers the uncertainty from the stress-strain response level to the constitutive parameters without requiring an explicit prior density on material parameters. We subsequently sparsify the initially distilled model based on parameter sensitivities to remove unsupported mechanisms and discover the structure of the constitutive model supported by the data. We assess the framework on five incompressible benchmark models representing elastic, viscoelastic, viscoelastic-elastoplastic, elastic-viscoplastic, and viscoelastic-viscoplastic responses and analyze the results statistically.
\end{abstract}


\end{frontmatter}

\section{Introduction}
\label{sec:introduction}

Constitutive models describe the mechanical response of materials and provide the closure relations required to solve boundary-value problems in solid mechanics. Their predictive capability depends not only on the values of their material parameters, but also on whether the chosen constitutive structure includes the mechanisms needed to reproduce the observed material response. In conventional calibration, the model structure is prescribed and only its parameters are inferred \cite{LemaitreChaboche1994SolidMaterials}. Constitutive model discovery addresses the more general problem of identifying an appropriate model structure and its material parameters simultaneously \cite{flaschel_unsupervisedDiscoveryEUCLID_2021,flaschel_generalizedStandardMaterialModelsEUCLID_2023}. For a unified mathematical perspective on constitutive model calibration and discovery, the reader is referred to  \cite{roemer_modelCalibrationInSolidMechanics_2025,anton_phdThesis_2026}.\\

\noindent\textbf{Constitutive model discovery:} Various efforts have been made to increase the flexibility and expressivity of constitutive models; see \cite{fuhg_reviewDataDrivenConstitutiveLaws_2025} for a recent review. The \ac{EUCLID} framework pioneered this approach in the discovery of hyperelastic constitutive models \cite{flaschel_unsupervisedDiscoveryEUCLID_2021}. In its original formulation for hyperelasticity, \ac{EUCLID} represents the strain energy density as a linear combination of prescribed basis functions, whose coefficients are identified from data \cite{flaschel_unsupervisedDiscoveryEUCLID_2021}. Sparsity of the parameter vector can be enforced via $\ell_0$ or $\ell_1$ regularization \cite{urrea_automatedModelDiscovery_2025}, and this sparsification is what distinguishes {calibration} from {discovery}. Furthermore, inelastic problems have been considered in the context of linear viscoelastic materials \cite{marino_linearViscoelasticityEUCLID_2023}, plasticity \cite{flaschel_discoveringPlasticityModels_2022}, \acf{GSM} \cite{flaschel_generalizedStandardMaterialModelsEUCLID_2023}, and nonassociated pressure-sensitive plasticity models \cite{xu2025discovering} within the \ac{EUCLID} framework.

\Acp{NN} have also been used as constitutive models. Although \acp{NN} offer flexibility, standard architectures and training strategies can produce nonphysical and unstable material behavior \cite{fuhg_reviewDataDrivenConstitutiveLaws_2025,linden_NNHyperelasticityEnforcingPhysics_2023}. Recent developments therefore incorporate thermodynamic consistency, objectivity, and material symmetry into the constitutive architecture. Early work focused on hyperelasticity \cite{linden_NNHyperelasticityEnforcingPhysics_2023,linka_CANNs_2021,klein_polyconvexAnisotropicHyperelasticityWithNN_2022,tepole_polyconvexPANNs_2025}, with extensions to anisotropic models based on generalized structural tensors \cite{kalina_NNMeetsAnisotropicHyperelasticity_2025,riemer2026construction,klein2026advances}. Generalized dual potentials for inelastic \acp{CANN} are presented in \cite{holthusen2025generalized,boes2025Plasticity,van2026Plasticity}, convex \acp{NN} for \acp{GSM} in \cite{benady2024mCRE,flaschel_convexNN_2025}, and a \ac{PANN} for finite strain incompressible viscoelasticity in \cite{kalina2026physics}. In addition, \acp{KAN} provide an alternative to multilayer perceptrons \cite{liu2024kan}. Their activation functions are learnable univariate splines. Applications to constitutive modeling include hyperelasticity \cite{thakolkaran_inputConvexKANs_2025,abdolazizi_CKANs_2025} and inelasticity \cite{ji2026inelastic}. In another stream of research, spline-based formulations have been used to discover deterministic models \cite{wiesheier2023discrete,wiesheier2026data,wiesheier2026DAVIDS_GSM} for finite-strain viscoelastic material behavior and in the context of \acp{GSM}. In summary, constitutive model discovery requires the formulation of a expressive ansatz for the constitutive model. This ansatz constitutes a set of candidate functions, to which we refer here as a model library, a term initially introduced in \cite{flaschel_unsupervisedDiscoveryEUCLID_2021,flaschel_generalizedStandardMaterialModelsEUCLID_2023} in the context of solid materials.\\

\noindent\textbf{Generalized standard materials:}
Several thermodynamically structured frameworks are available for data-driven inelastic constitutive modeling, including internal variable models with dissipation potentials, \acp{GSM}, and metriplectic or GENERIC formulations. A recent comparative study \cite{jones2026hierarchythermodynamicslearningframeworks} shows that their predictive properties depend not only on the data and learning architecture, but also on the thermodynamic assumptions of the model class. In particular, \acp{GSM} describe reversible and irreversible behavior through a Helmholtz free energy density potential and a dissipation rate density potential, from which the stress response and evolution equations follow. Under the standard convexity and normalization requirements on these potentials, the dissipation inequality is satisfied by construction, while the class of admissible constitutive evolution laws is restricted \cite{HalphenNguyen1975,GermainNguyenSuquet1983}. The framework originates from Onsager's theory of irreversible processes \cite{onsager1931I,onsager1931II} and its extensions to continuum material modeling \cite{ziegler1957,ziegler1958,ziegler1972,HalphenNguyen1975}. By combining candidate contributions to the two potentials, a common model library can represent elasticity, viscoelasticity, rate-independent plasticity, and viscoplasticity. This structure has already been exploited for the automated discovery of interpretable inelastic constitutive models \cite{flaschel_generalizedStandardMaterialModelsEUCLID_2023}. The cited work, however, does not quantify how uncertainty due to measurement noise and data sparsity propagates to the discovered inelastic constitutive models.\\

\noindent\textbf{Uncertainty quantification in model discovery:} \Ac{UQ} is essential in model calibration and discovery because mechanical measurements are inevitably noisy and sparse \cite{ranftl2026UQUnificationMechs}. A single discovered model with its associated parameter vector can therefore give an unjustified impression of certainty, particularly when several constitutive mechanisms are only weakly distinguishable. Two lines of research can be identified for \ac{UQ} in model discovery. The first performs Bayesian inference directly in the parameter domain. A prior \acf{PDF} is specified over all material parameters in the model library and conditioned on the data through Bayes' theorem to obtain the posterior density \cite{gelman_bayesianDataAnalysis_2013}. Prescribing this prior is difficult because the relevance, scale, and dependence of the material parameters are not known before model discovery. The second is the model distillation approach recently proposed by some of the present authors in \cite{ANTON2026118979}, which determines a material parameter density without explicitly prescribing a prior density in the material parameter domain.

Bayesian \acp{CANN} are a Bayesian statistical variant of \acl{CANN} \cite{linka_BayesianCANNs_2025}. Here, the authors used variational Bayesian inference to learn the \ac{PDF} of the weights in the output layer. While this approach requires the formulation of a prior for the material parameters, which is difficult in a model discovery setting, another limitation is that the material parameters are considered to be independently distributed. Compared to Bayesian \acp{CANN}, Gaussian-\acp{CANN} \cite{mcculloch_GaussianCANNsCorrelatedWeights_2025} do not require the selection of a prior for the random material parameters. In addition, Gaussian-\acp{CANN} allow the weights to be correlated. However, the random weights, which again correspond to the material parameters, are restricted to be Gaussian distributed. Furthermore, only the linear material parameters of the model library are assumed to be random variables, while the nonlinear parameters are considered deterministic.

The statistical model distillation framework proposed in \cite{ANTON2026118979}, inspired by \cite{tran_functionalPriorForBNN_2022}, addresses uncertainty in constitutive model discovery without prescribing a prior density for the material parameters. It first represents the uncertainty in noisy stress-strain data by a \ac{GP}. A \ac{NF} then represents a expressive joint \ac{PDF} for the material parameters. The material parameter density is distilled by matching the constitutive stress response densities induced by the deterministic parameter-to-response map to the target densities represented by the \ac{GP} posteriors. The induced and target densities are matched by minimizing their Wasserstein-1 distance. Finally, global sensitivity analysis is used to identify a sparse constitutive representation, which is recalibrated in the reduced parameter space. The original formulation in \cite{ANTON2026118979} was developed for hyperelastic models.\\

\noindent\textbf{Contribution:} The central contribution of the present work is the extension of the distillation framework introduced in \cite{ANTON2026118979} to history-dependent inelastic constitutive behavior within the theory of \acp{GSM}. The proposed formulation retains the original steps of the distillation framework while introducing the changes required to account for the time and history dependence of inelastic responses. One required change concerns the \ac{GP} representation of response uncertainty. Inelastic stress responses may change rapidly during loading and loading reversals, but more slowly during hold periods. A stationary covariance function based only on time and strain may therefore smooth rapid changes or introduce unnecessary variation in slowly changing regions. Possible alternatives include nonstationary covariance functions \cite{paciorek_nonstationaryCovariance_2006}, mixtures of local \acp{GP} \cite{tresp_mixturesGP_2000}, deep kernel representations \cite{wilson_deepKernelLearning_2016}, and hybrid mechanistic \ac{GP} models \cite{alvarez_latentForceModels_2009}. To retain a simple covariance function, we use input features that are motivated by the input space augmentation approach in \cite{pfingsten2006nonstationary}. A squared exponential covariance function with \ac{ARD} assigns one length scale to each input feature.

To the best of the authors' knowledge, this is the first framework that combines interpretable model discovery with quantified uncertainty in the material parameters for inelastic constitutive models. To assess the proposed framework, we consider five incompressible benchmark models: elastic (E), viscoelastic (VE), viscoelastic-elastoplastic (VEEP), elastic-viscoplastic (EVP), and viscoelastic-viscoplastic (VEVP). The research code for our numerical tests is implemented in the Python programming language and published on GitHub and Zenodo \cite{potnis_UQInModelDiscoveryGSM_2026}. The numerical implementation is mainly based on \texttt{PyTorch} \cite{paszke_PyTorch_2019}. For the implementation of the \acp{GP}, we used \texttt{GPyTorch} \cite{gardner_gpytorch_2018}. In addition, we implemented the \ac{NF} and the Sobol' sensitivity analysis using the \texttt{normflows} \cite{stimper_normflows_2023} and \texttt{SALib} \cite{herman_SALib_2017,iwanaga_SALib2_2022} frameworks, respectively.

\section{Problem statement and solution approach}
\label{sec:problem_statement}

Given a dataset $\dataSet$ containing noisy stress measurements from mechanical tests, the objective is to discover a sparse and interpretable constitutive model from a predefined model library and to infer the joint density of its reduced material parameter vector $\reducedMaterialParams\in\mathbb R^{\numReducedMaterialParams}$. The vector $\materialParams\in\mathbb R^{\numMaterialParams}$ parameterizes the complete model library, whereas $\reducedMaterialParams$ contains the $\numReducedMaterialParams\leq\numMaterialParams$ material parameters retained in the discovered constitutive model. In the present work, the model library is formulated within the theory of \acp{GSM} \cite{jones2026hierarchythermodynamicslearningframeworks,HalphenNguyen1975, GermainNguyenSuquet1983}.

Direct Bayesian model discovery targets the posterior density $p(\materialParams\mid\dataSet)$. This density quantifies the uncertainty in the material parameters $\materialParams$ given the observation dataset $\dataSet$. Bayesian inference of this posterior in the parameter space requires a prior density for the material parameters $p(\materialParams)$. Such a prior is difficult to prescribe because the relevance of the material parameters are unknown before model discovery. Building upon the model distillation approach presented in \cite{ANTON2026118979}, we instead use a formulation based on model response matching to determine the material parameter density from the data $\dataSet$. For this purpose, an intermediate random response vector $\mathbf f$ is introduced. This vector represents the unknown true stresses corresponding to the measured noisy stress quantities. Its randomness represents the uncertainty in these underlying stresses. Let $\mathbf d_{\mathrm{f}}$ collect the measured stress values in $\dataSet$, we consider the data model
\begin{equation}
\label{eq:gsm_abstract_observation_model}
\mathbf d_{\mathrm{f}} = \mathbf f + \bm\epsilon, \qquad \bm{\epsilon} \sim \mathcal{N}(\bm{0},\errorCovariance).
\end{equation}
Here, $\bm\epsilon$ denotes normally distributed measurement error with zero mean and positive definite covariance matrix $\errorCovariance$. We assign a prior probability model to the response vector $\mathbf{f}$. Without excluding other options, in this work, the prior is specified by a \ac{GP} with hyperparameters $\gpParams$. Conditioning this prior on the observations $\mathbf d_{\mathrm f}$ contained in $\dataSet$ using Bayes' law yields the posterior density $p(\mathbf f\mid\dataSet)$, which quantifies the uncertainty in the stress response after observing the data. This density serves as the target response density for model distillation \cite{ANTON2026118979}. Placing probabilistic assumptions on $\mathbf f$ is generally more convenient than prescribing them for the material parameters, since properties such as the smoothness of the stress response can be specified without knowing beforehand which constitutive parameters are relevant.

We next relate the uncertainty in the response $\mathbf f$ to the uncertainty in the material parameters $\materialParams$. We assume that $\materialParams$ and $\dataSet$ are conditionally independent given $\mathbf f$. In other words, once the underlying response $\mathbf f$ is known, the measured data provide no additional information about the material parameters. Under this assumption, the Bayesian posterior density can be expressed as
\begin{equation}
\label{eq:gsm_abstract_two_step_posterior}
p(\materialParams\mid\dataSet) = \int p(\materialParams\mid\mathbf f)\, p(\mathbf f\mid\dataSet) \,\mathrm d\mathbf f.
\end{equation}
Model distillation does not evaluate \cref{eq:gsm_abstract_two_step_posterior} directly. It identifies a material parameter density whose induced response density matches $p(\mathbf f\mid\dataSet)$. For this purpose, let $\parametersToStateMap(\materialParams)$ denote the deterministic parameter-to-response map. It maps a material parameter vector $\materialParams$ to the corresponding stress response vector associated with the prescribed mechanical tests. If the material parameters are distributed according to a density $p_{\kappa}(\materialParams)$, propagation through $\parametersToStateMap$ induces a density in response space. We denote the PDF of the pushforward measure $\parametersToStateMapPushnof$ by $\parametersToStateMapPush$. The material parameter density is then determined from
\begin{equation}
\label{eq:gsm_distillation_variational_problem}
\materialParamsDensityOptimal = \argmin_{p_{\kappa}} \mathfrak D \bigl( \parametersToStateMapPush, p(\mathbf f\mid\dataSet) \bigr),
\end{equation}
where $\mathfrak D$ denotes a distance between the response density induced by the constitutive model and the target response density inferred from the data. Under idealized assumptions, the variational solution $\materialParamsDensityOptimal$ coincides with the Bayesian posterior density $p(\materialParams\mid\dataSet)$. In addition to the conditional independence assumed above, this equivalence requires a model library capable of reproducing every realization of the \ac{GP} that represents $p(\mathbf f\mid\dataSet)$, a bijective and sufficiently smooth parameter-to-response map $\parametersToStateMap$, a sufficiently expressive representation of $p_{\kappa}(\materialParams)$ capable of representing $p(\materialParams\mid\dataSet)$, and the Kullback-Leibler divergence as the distance measure. For more details, we refer to Appendix~A of \cite{ANTON2026118979}. In the present work, \cref{eq:gsm_distillation_variational_problem} is applied in the more general setting in which $\materialParamsDensityOptimal$ does not necessarily coincide with the Bayesian posterior $p(\materialParams\mid\dataSet)$. For instance, if the model library cannot reproduce all stress response realizations represented by $p(\mathbf f\mid\dataSet)$, or if the chosen representation of $p_{\kappa}(\materialParams)$ is not sufficiently expressive, the distance in \cref{eq:gsm_distillation_variational_problem} generally converges to a value  greater than zero. The resulting $\materialParamsDensityOptimal$ is therefore the solution of the response-matching problem and not, in general, equal to the Bayesian posterior.
\newcommand{\colorObservedVariables}{gray!20}
\newcommand{\colorInference}{red!50}
\newcommand{\colorDistillation}{blue!50}

\begin{figure}[tbp]
    \centering
    \begin{tikzpicture}
    
    \newcommand{\unitDistance}{1.5cm}

    \tikzset{
        font=\small,
        >=Latex,
        random_variable/.style = {
            circle,
            draw=black,
            minimum size=11mm,
            inner sep=1pt
        },
        observed_random_variable/.style = {
            random_variable,
            fill=\colorObservedVariables
        },
        parameter/.style = {
        },
        arrow/.style = {
            ->,
            semithick,
            >=stealth,
        },
        interface/.style = {
            ->,
            densely dashed,
            semithick
        },
        boxstyle_inference/.style = {
            shape=rectangle,
            inner xsep = 6mm,
            inner ysep = 6mm,
            line width=0.4mm,
            opacity = 0.4,
            draw=\colorInference, 
        },
        boxstyle_distillation/.style = {
            boxstyle_inference,
            inner xsep = 4mm,
            inner ysep = 3mm,
            draw=\colorDistillation, 
        },
}


    \node (stress_data) [
        observed_random_variable,
    ] {$\mathbf d_{\mathrm{f}}$};

    \node (stress_vector) [
        random_variable,
        right = 2*\unitDistance of stress_data.east
    ] {$\mathbf f$};

    \node (gp_hyperparameters) [
        parameter,
        right = \unitDistance of stress_vector.east
    ] {$\gpParams$};

    \node (measurement_error) [
        random_variable,
        left = \unitDistance of stress_data.west
    ] {$\bm\epsilon$};
    
    \node (measurement_covariance) [
        parameter,
        left = \unitDistance of measurement_error.west
    ] {$\errorCovariance$};

    \draw[arrow] (measurement_covariance) -- (measurement_error);
    \draw[arrow] (measurement_error) -- (stress_data);
    \draw[arrow] (stress_vector) -- (stress_data);
    \draw[arrow] (gp_hyperparameters) -- (stress_vector);


    \node (material_parameters) [
        random_variable,
        below = 1.1*\unitDistance of stress_vector.south
    ] {$\materialParams$};

    \node (distributional_parameters) [
        parameter,
        left = 0.5*\unitDistance of material_parameters.west
    ] {$\nfParams$};

    \draw[arrow] (distributional_parameters) -- (material_parameters);
    \draw[interface] (material_parameters) -- (stress_vector);


    \scoped[on background layer]
    \node (box_inference) [
       boxstyle_inference,
       fit=(stress_data)(stress_vector)(gp_hyperparameters)(measurement_error)(measurement_covariance),
    ]{};
    \node (label_inference) [
        below = 0.95*\unitDistance of box_inference.west,
        text = \colorInference,
        anchor = west,
    ] {inference};

    \scoped[on background layer]
    \node (box_distillation) [
       boxstyle_distillation,
       fit=(stress_vector)(material_parameters)(distributional_parameters),
    ]{};
    \node (label_distillation) [
        left = 0.0*\unitDistance of box_distillation.south west,
        yshift = 0.15*\unitDistance,
        text = \colorDistillation,
        anchor = east,
    ] {distillation};

    \end{tikzpicture}

    \caption{Graphical model of the proposed framework. The boundaries in colors \raisebox{-0.5pt}{\color{\colorInference}\normalsize$\blacksquare$} and \raisebox{-0.5pt}{\color{\colorDistillation}\normalsize$\blacksquare$} mark response inference and material parameter distillation, respectively, with the intermediate response vector $\mathbf f$ shared by both steps. The vector $\mathbf d_{\mathrm f}$ contains the measured stress data, $\mathbf f$ denotes the corresponding underlying true stress response, and $\bm\epsilon$ is the measurement error with covariance $\errorCovariance$. The parameters $\gpParams$ govern the probabilistic model used to infer the conditional response density $p(\mathbf f\mid\dataSet)$. The vector $\materialParams$ contains the random material parameters, while $\nfParams$ parameterizes their density. The shaded circle denotes the observed quantity, empty circles denote unobserved random quantities, and unframed symbols denote fixed or inferred model quantities. The dashed edge between $\materialParams$ and $\mathbf f$ represents the deterministic parameter-to-response relation used during distillation.}
    \label{fig:abstract_graphical_model}
\end{figure}
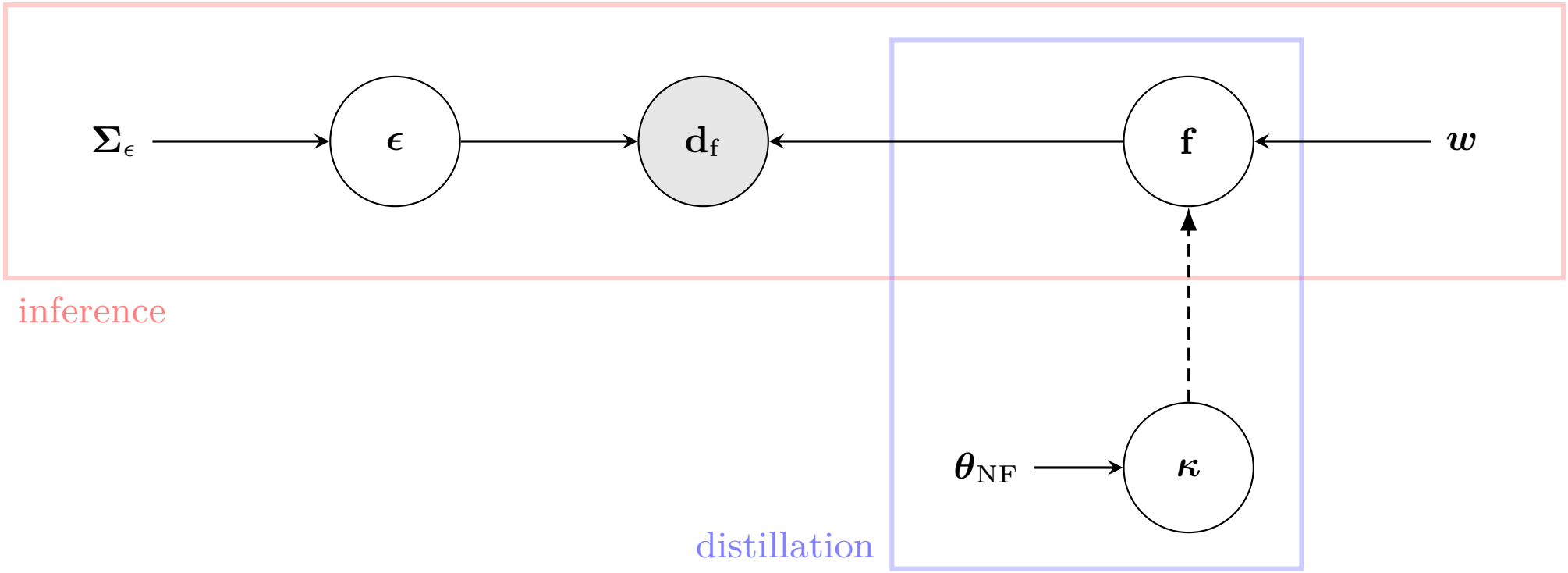

\begin{figure}[!htb]
    \centering
    \begin{tikzpicture}[
        >=Latex,
        font=\small,
        every node/.style={font=\small},
        annot/.style={
            fill=white,
            fill opacity=0.92,
            text opacity=1,
            inner sep=1.5pt,
            rounded corners=1pt,
            align=left
        }
    ]

    \colorlet{gpColor}{red!75!black}
    \colorlet{gpFill}{red!24}
    \colorlet{modelColor}{blue!75!black}
    \colorlet{modelFill}{blue!18}

    \begin{axis}[
        name=infaxis,
        at={(0,0)},
        anchor=south west,
        width=0.39\textwidth,
        height=5.4cm,
        xmin=0, xmax=4.0,
        ymin=0.0, ymax=1.22,
        axis lines=left,
        xlabel={time},
        ylabel={stress},
        xtick={0,1,2,3,4},
        ytick={0,0.5,1.0},
        tick align=outside,
        tick style={black},
        enlargelimits=false,
        clip=false,
        title={response inference},
        title style={font=\small\bfseries, yshift=1mm},
        every axis/.append style={
            line width=0.8pt,
            xlabel style={yshift=1mm},
            ylabel style={yshift=-1mm}
        }
    ]

    \addplot[name path=gpU, draw=none, domain=0:4, samples=200]
        {0.72*(1-exp(-2.7*x)) + 1.48*x*exp(-1.62*x) + 0.055};
    \addplot[name path=gpL, draw=none, domain=0:4, samples=200]
        {0.72*(1-exp(-2.7*x)) + 1.48*x*exp(-1.62*x) - 0.055};
    \addplot[gpFill, opacity=0.68]
        fill between[of=gpU and gpL];

    \addplot[
        gpColor,
        very thick,
        domain=0:4,
        samples=200
    ]
        {0.72*(1-exp(-2.7*x)) + 1.48*x*exp(-1.62*x)};

    \addplot[
        only marks,
        mark=*,
        mark size=1.8pt,
        black
    ] coordinates {
        (0.00,0.02)
        (0.20,0.44)
        (0.45,0.77)
        (0.70,0.95)
        (0.95,0.99)
        (1.20,0.93)
        (1.55,0.86)
        (1.95,0.81)
        (2.45,0.77)
        (3.00,0.74)
        (3.75,0.72)
    };

    \node[annot, text=gpColor, anchor=south west]
        at (axis cs:1.55,0.92)
        {$p(\mathbf f\mid\dataSet)$};

    \node[annot, text=black, anchor=north east]
        at (axis cs:3.85,0.52)
        {\footnotesize measured stresses $\mathbf d_{\mathrm f}$};

    \draw[-{Latex[length=1.8mm]}, black!70, thin]
        (axis cs:2.95,0.54) -- (axis cs:2.52,0.73);

    \end{axis}

    \node[
        font=\bfseries,
        anchor=south east
    ]
        at ($(infaxis.north west)+(-0.18cm,0.12cm)$)
        {(a)};

    \begin{axis}[
        name=respaxis,
        at={($(infaxis.south east)+(3.8cm,0)$)},
        anchor=south west,
        width=0.39\textwidth,
        height=5.4cm,
        xmin=0, xmax=4.0,
        ymin=0.0, ymax=1.22,
        axis lines=left,
        xlabel={time},
        ylabel={stress},
        xtick={0,1,2,3,4},
        ytick={0,0.5,1.0},
        tick align=outside,
        tick style={black},
        enlargelimits=false,
        clip=false,
        title={model distillation},
        title style={font=\small\bfseries, yshift=1mm},
        every axis/.append style={
            line width=0.8pt,
            xlabel style={yshift=1mm},
            ylabel style={yshift=-1mm}
        }
    ]

    \addplot[name path=tU, draw=none, domain=0:4, samples=200]
        {0.72*(1-exp(-2.7*x)) + 1.48*x*exp(-1.62*x) + 0.055};
    \addplot[name path=tL, draw=none, domain=0:4, samples=200]
        {0.72*(1-exp(-2.7*x)) + 1.48*x*exp(-1.62*x) - 0.055};
    \addplot[gpFill, opacity=0.58]
        fill between[of=tU and tL];

    \addplot[
        gpColor,
        semithick,
        densely dashed,
        domain=0:4,
        samples=200
    ]
        {0.72*(1-exp(-2.7*x)) + 1.48*x*exp(-1.62*x)};

    \addplot[name path=mU, draw=none, domain=0:4, samples=200]
        {0.76*(1-exp(-2.35*x)) + 1.38*x*exp(-1.50*x) + 0.088};
    \addplot[name path=mL, draw=none, domain=0:4, samples=200]
        {0.76*(1-exp(-2.35*x)) + 1.38*x*exp(-1.50*x) - 0.088};
    \addplot[modelFill, opacity=0.52]
        fill between[of=mU and mL];

    \addplot[
        modelColor,
        semithick,
        dashdotted,
        domain=0:4,
        samples=200
    ]
        {0.76*(1-exp(-2.35*x)) + 1.38*x*exp(-1.50*x)};

    \node[annot, text=modelColor, anchor=south west]
        at (axis cs:1.35,1.03)
        {$\parametersToStateMapPush$};

    \node[
        annot,
        text=black,
        anchor=north,
        font=\scriptsize
    ]
        at (axis cs:2.45,0.34)
        {$\displaystyle
        \textcolor{modelColor}{\materialParamsDensityOptimal}
        =
        \argmin_{p_{\kappa}}
        \mathfrak D\!\bigl(
            \textcolor{modelColor}{\parametersToStateMapPush},\,
            \textcolor{gpColor}{p(\mathbf f\mid\dataSet)}
        \bigr)$};

    \end{axis}

    \node[
        font=\bfseries,
        anchor=south east
    ]
        at ($(respaxis.north west)+(-0.18cm,0.12cm)$)
        {(c)};

    \begin{axis}[
        name=paramaxis,
        at={($(infaxis.south)!0.38!(respaxis.south)+(-1.0cm,-2.1cm)$)},
        anchor=north,
        width=0.32\textwidth,
        height=3.9cm,
        xmin=0, xmax=4.2,
        ymin=0, ymax=3.8,
        axis lines=left,
        xlabel={$\kappa_1$},
        ylabel={$\kappa_2$},
        xtick={0,2,4},
        ytick={0,2},
        tick align=outside,
        tick style={black},
        enlargelimits=false,
        clip=false,
        title={parameter space},
        title style={font=\small\bfseries, yshift=0.5mm},
        every axis/.append style={
            line width=0.8pt,
            xlabel style={yshift=1mm},
            ylabel style={yshift=-1mm}
        }
    ]

    \draw[
        modelColor,
        fill=modelColor,
        fill opacity=0.07,
        draw opacity=0.25
    ]
        (axis cs:0.55,0.55)
        .. controls (axis cs:0.80,0.20) and (axis cs:1.70,0.15) ..
        (axis cs:2.50,0.60)
        .. controls (axis cs:3.55,1.20) and (axis cs:3.90,2.20) ..
        (axis cs:3.35,3.05)
        .. controls (axis cs:2.80,3.65) and (axis cs:1.75,3.55) ..
        (axis cs:1.05,2.95)
        .. controls (axis cs:0.45,2.40) and (axis cs:0.25,1.30) ..
        (axis cs:0.55,0.55) -- cycle;

    \draw[
        modelColor,
        fill=modelColor,
        fill opacity=0.12,
        draw opacity=0.40
    ]
        (axis cs:0.90,0.85)
        .. controls (axis cs:1.20,0.55) and (axis cs:1.95,0.50) ..
        (axis cs:2.55,0.90)
        .. controls (axis cs:3.15,1.35) and (axis cs:3.35,2.05) ..
        (axis cs:2.95,2.65)
        .. controls (axis cs:2.45,3.10) and (axis cs:1.70,3.05) ..
        (axis cs:1.20,2.55)
        .. controls (axis cs:0.75,2.10) and (axis cs:0.65,1.40) ..
        (axis cs:0.90,0.85) -- cycle;

    \draw[
        modelColor,
        fill=modelColor,
        fill opacity=0.18,
        draw opacity=0.60
    ]
        (axis cs:1.25,1.15)
        .. controls (axis cs:1.50,0.95) and (axis cs:2.00,0.92) ..
        (axis cs:2.45,1.20)
        .. controls (axis cs:2.85,1.52) and (axis cs:2.98,1.95) ..
        (axis cs:2.80,2.30)
        .. controls (axis cs:2.50,2.68) and (axis cs:1.98,2.75) ..
        (axis cs:1.55,2.50)
        .. controls (axis cs:1.15,2.20) and (axis cs:1.05,1.60) ..
        (axis cs:1.25,1.15) -- cycle;

    \node[
        text=modelColor,
        anchor=north west,
        align=left
    ]
        at (axis cs:0.20,3.65)
        {$p_{\kappa}
        (\materialParams;\nfParams)$};

    \end{axis}

    \node[
        font=\bfseries,
        anchor=south east
    ]
        at ($(paramaxis.north west)+(-0.18cm,0.12cm)$)
        {(b)};

    \draw[
        gpColor,
        dashed,
        semithick,
        -{Latex[length=2.6mm]}
    ]
        ($(infaxis.east)+(0.20cm,0.35cm)$)
        --
        node[
            above=1.5mm,
            text=gpColor,
            font=\footnotesize,
            align=center
        ]
            {target\\[-0.5mm]density}
        ($(respaxis.west)+(-1.35cm,0.35cm)$);

    \draw[
        modelColor,
        semithick,
        -{Latex[length=2.6mm]}
    ]
        ($(paramaxis.east)+(0.15cm,0.05cm)$)
        ..
        controls
        ($(paramaxis.east)+(1.65cm,0.15cm)$)
        and
        ($(respaxis.south west)+(0.45cm,-1.05cm)$)
        ..
        node[
            pos=0.50,
            above left=8pt,
            text=modelColor,
            align=right,
            fill=white,
            fill opacity=0.92,
            text opacity=1,
            inner sep=1.5pt
        ]
            {$\materialParams
              \mapsto
              \parametersToStateMap(\materialParams)$\\[-0.5mm]
             \footnotesize pushforward}
        ($(respaxis.south west)+(0.55cm,-0.36cm)$);

    \draw[
        modelColor,
        semithick,
        -{Latex[length=2.6mm]}
    ]
        ($(respaxis.south west)+(0.75cm,-0.58cm)$)
        ..
        controls
        ($(respaxis.south west)+(0.55cm,-1.35cm)$)
        and
        ($(paramaxis.east)+(1.65cm,-0.35cm)$)
        ..
        node[
            pos=0.50,
            below right=1pt,
            text=modelColor,
            align=center
        ]
            {$\nfParams$ update}
        ($(paramaxis.east)+(0.15cm,-0.25cm)$);

    \end{tikzpicture}

    \caption{
    Visualization of model distillation in response space. Panel (a) shows the noisy measured stress data $\mathbf d_{\mathrm f}$ and the corresponding conditional response density $p(\mathbf f\mid\dataSet)$ inferred from the data, shown by its mean and uncertainty band. Panel (b) shows a schematic representation of the multidimensional material parameter density $p_{\kappa}(\materialParams;\nfParams)$ through a representative two-dimensional projection. In panel (c), propagation of the material parameter density through the deterministic parameter-to-response map $\parametersToStateMap$ induces the response density $\parametersToStateMapPush$. The distance $\mathfrak D$ between this induced density and the target response density is minimized by updating $\nfParams$, as indicated by the feedback arrow.}
    \label{fig:abstract_two_stage_distillation}
\end{figure}
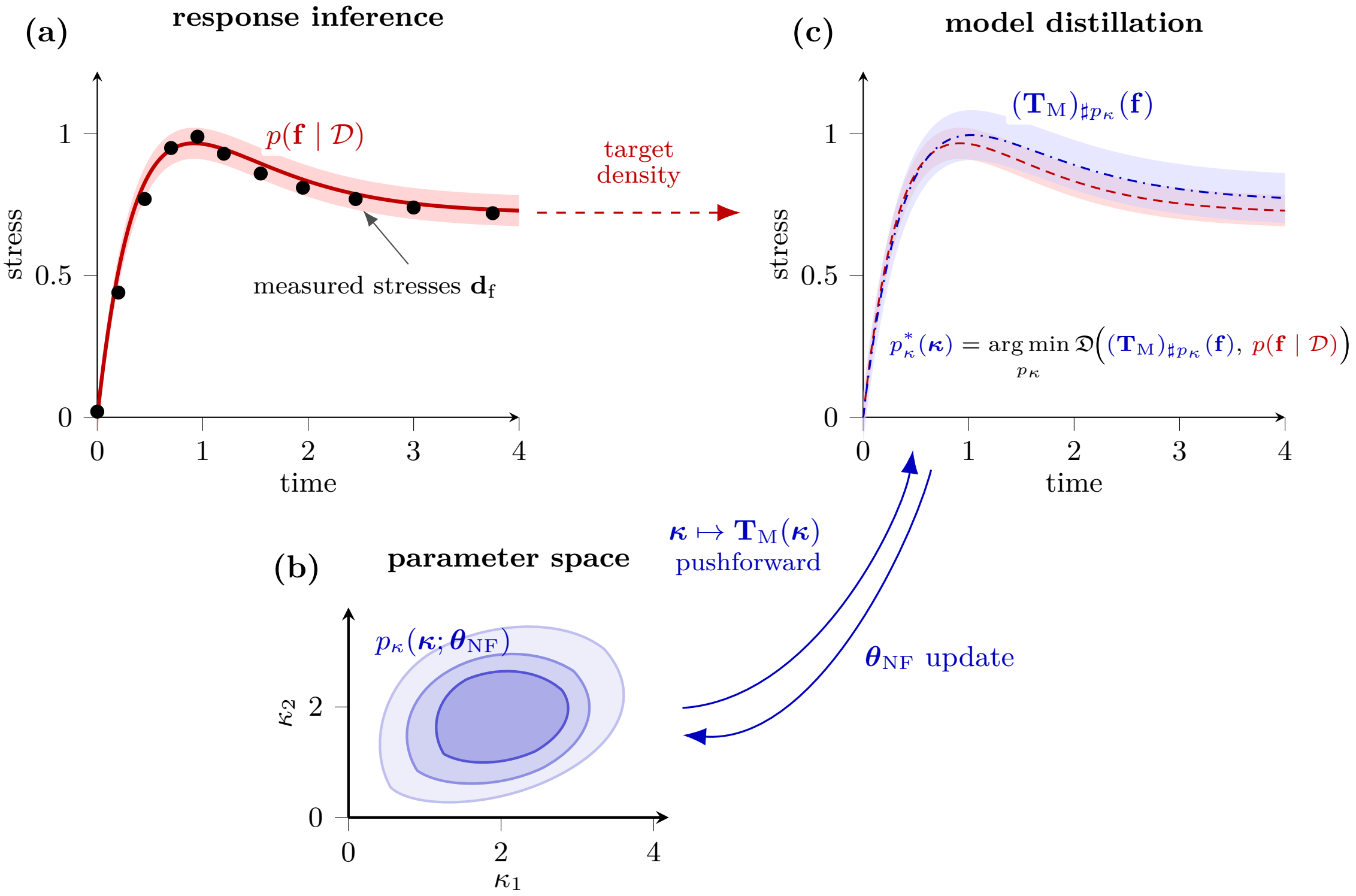
The graphical model associated with this formulation is summarized in \cref{fig:abstract_graphical_model}, while \cref{fig:abstract_two_stage_distillation} visualizes model distillation in response space. A sparse constitutive model is identified in a downstream step. Sensitivity analysis identifies material parameters with negligible influence on the model response. These results are then translated into a mechanically admissible reduced model with material parameters $\reducedMaterialParams$. Model distillation is then repeated to infer their joint density $\reducedMaterialParamsDensity$, completing the model discovery objective.

The abstract quantities introduced above are specified in the subsequent sections. In particular, \cref{sec:gsm} constructs the deterministic parameter-to-response map from the constitutive equations, while \cref{sec:model_distillation} represents the conditional response density $p(\mathbf f\mid\dataSet)$ by a \ac{GP}, the material parameter density $p_{\kappa}(\materialParams)$ by a \ac{NF} parametrized in $\nfParams$, so that $\materialParamsDensity \approx \materialParamsDensityNF$, and the distance $\mathfrak D$ by Wasserstein-1 distances. The measurement error covariance used in the data model \cref{eq:gsm_abstract_observation_model} is defined in \cref{eq:gp_error_model_covariance}.

\section{Generalized standard materials}
\label{sec:gsm}

This section introduces the formulation within the theory of \acp{GSM} in the infinitesimal-strain setting used to construct the constitutive model library, i.e., the deterministic parameter-to-response map $\parametersToStateMap$. The latter provides the link required to solve the model-distillation problem in \cref{eq:gsm_distillation_variational_problem}. Throughout this section, a superposed dot $\dot{\bullet}$ denotes the time derivative of $\bullet$, $\identityTensor$ is the second-order identity tensor, $\tr{\bullet}$ is the trace operator, $\dev{\bullet}=\bullet-\frac{1}{3}\tr{\bullet}\identityTensor$ is the deviatoric projection, $:$ denotes double contraction, and $\norm{\bullet}$ is the Frobenius norm of a matrix $\bullet$.

\subsection{Thermodynamic structure}
\label{subsec:gsm_thermodynamic_structure}

A \ac{GSM} is characterized by a Helmholtz free energy density potential $\freeEnergy$ (or free energy potential in short) and a convex dissipation rate density potential $\pi$ (or dissipation potential in short), from which the state laws and evolution equations follow \cite{jones2026hierarchythermodynamicslearningframeworks,HalphenNguyen1975, GermainNguyenSuquet1983}. For the constitutive library considered in this work, these potentials take the form
\begin{equation}
\label{eq:gsm_general_potentials_main}
    \freeEnergy
    =
    \freeEnergy
    \left(
        \strainTensor,
        \internalVars;
        \materialParams
    \right),
    \qquad
    \pi
    =
    \pi
    \left(
        \dot{\internalVars};
        \materialParams
    \right).
\end{equation}
Here, $\strainTensor$ denotes a prescribed history of the infinitesimal strain tensor, \(\internalVars\) collects the internal variables describing the history-dependent material state, \(\dot{\internalVars}\) denotes their rates, and \(\materialParams\) is the material parameter vector. In the general \ac{GSM} formulation, the dissipation potential may depend on both the total strain rate $\dot{\strainTensor}$ and the internal variable rates $\dot{\internalVars}$. In the present constitutive library, $\pi$ is assumed to be independent of $\dot{\strainTensor}$. 

For fixed material parameters $\materialParams$, the free energy
potential $\freeEnergy$ is assumed to be continuously differentiable,
nonnegative, and convex in $(\strainTensor,\internalVars)$.
The dissipation potential $\pi$ is assumed to be proper, lower semicontinuous, convex, nonnegative, and possibly non-smooth. The undeformed reference state is normalized according to
\begin{equation}
\label{eq:gsm_reference_conditions_main}
\begin{gathered}
    \freeEnergy
    \left(
        \ten{0},
        \vec{0};
        \materialParams
    \right)
    =
    0,
    \qquad
    \frac{\partial\freeEnergy}{\partial\strainTensor}
    \left(
        \ten{0},
        \vec{0};
        \materialParams
    \right)
    =
    \ten{0},
    \\
    \frac{\partial\freeEnergy}{\partial\internalVars_i}
    \left(
        \ten{0},
        \vec{0};
        \materialParams
    \right)
    =
    0,
    \qquad
    \pi
    \left(
        \vec{0};
        \materialParams
    \right)
    =
    0.
\end{gathered}
\end{equation}
These conditions define a zero-energy, stress-free reference state for which zero internal variable evolution is admissible at zero thermodynamic force. Note that $\internalVars_i$ may be a scalar or a second-order tensor. For notational simplicity, it is denoted by a boldface symbol in the following derivations.

Let $\stressTensor$ denote the Cauchy stress tensor and $\dissipation$ the local mechanical dissipation. The isothermal dissipation inequality \cite{GermainNguyenSuquet1983} reads
\begin{equation}
\label{eq:gsm_dissipation_inequality_main}
    \dissipation
    =
    \stressTensor:\dot{\strainTensor}
    -
    \dot{\freeEnergy}
    \geq
    0,
\end{equation}
where
\begin{equation}
\label{eq:gsm_free_energy_rate_main}
    \dot{\freeEnergy}
    =
    \frac{\partial\freeEnergy}{\partial\strainTensor}
    :
    \dot{\strainTensor}
    +
    \left\langle
        \frac{\partial\freeEnergy}{\partial\internalVars_i},
        \dot{\internalVars}_i
    \right\rangle.
\end{equation}
Here and in the following, whenever an internal variable index appears twice in a term, such as in the second term on the right-hand side of \cref{eq:gsm_free_energy_rate_main}, summation over all internal variables is implied. The symbol $\langle\bullet,\bullet\rangle$ denotes multiplication for scalars, and double contraction for second-order tensors.

Because the dissipation potential in \cref{eq:gsm_general_potentials_main} is independent of $\dot{\strainTensor}$, the dissipative contribution to the stress vanishes. The stress is therefore energetic. Introducing the dissipative thermodynamic forces $\drivingForceDis_i$ conjugate to the internal variables, the state laws are
\begin{equation}
\label{eq:gsm_state_laws_main}
    \stressTensor
    =
    \frac{\partial\freeEnergy}{\partial\strainTensor},
    \qquad
    \drivingForceDis_i
    =
    -
    \frac{\partial\freeEnergy}{\partial\internalVars_i}.
\end{equation}
Substitution into \cref{eq:gsm_dissipation_inequality_main,eq:gsm_free_energy_rate_main} reduces the mechanical dissipation to
\begin{equation}
\label{eq:gsm_reduced_dissipation_main}
    \dissipation
    =
    \left\langle
        \drivingForceDis_i,
        \dot{\internalVars}_i
    \right\rangle
    \geq
    0.
\end{equation}
The rate-based evolution law is defined by the subdifferential relation
\begin{equation}
\label{eq:gsm_primal_evolution_main}
    \drivingForceDis
    \in
    \partial_{\dot{\internalVars}}
    \pi
    \left(
        \dot{\internalVars};
        \materialParams
    \right).
\end{equation}
For smooth viscous evolution, the subdifferential reduces to the ordinary gradient. For non-smooth rate-independent evolution, \cref{eq:gsm_primal_evolution_main} is understood as a differential inclusion.

For the subsequent constitutive update, it is convenient to introduce the force-based dissipation potential as the Legendre-Fenchel conjugate of $\pi$ \cite{HalphenNguyen1975,GermainNguyenSuquet1983},
\begin{equation}
\label{eq:gsm_dual_potential_main}
    \dualDissipation
    \left(
        \drivingForceDis;
        \materialParams
    \right)
    =
    \sup_{\dot{\internalVars}}
    \left\{
        \left\langle
            \drivingForceDis_i,
            \dot{\internalVars}_i
        \right\rangle
        -
        \pi
        \left(
            \dot{\internalVars};
            \materialParams
        \right)
    \right\}.
\end{equation}
Using this conjugacy relation between the subdifferentials of $\pi$ and $\dualDissipation$, the equivalent force-based evolution law is \cite{HalphenNguyen1975,rockafellar1970conjugate},
\begin{equation}
\label{eq:gsm_dual_evolution_main}
    \dot{\internalVars}
    \in
    \partial_{\drivingForceDis}
    \dualDissipation
    \left(
        \drivingForceDis;
        \materialParams
    \right).
\end{equation}
Because $\pi$ is nonnegative and normalized at the origin, its Legendre-Fenchel conjugate is also nonnegative. For every force-rate pair satisfying the evolution law, the Fenchel equality gives
\begin{equation}
\label{eq:gsm_fenchel_dissipation_main}
\begin{aligned}
    \dissipation
    &=
    \left\langle
        \drivingForceDis_i,
        \dot{\internalVars}_i
    \right\rangle
    \\
    &=
    \pi
    \left(
        \dot{\internalVars};
        \materialParams
    \right)
    +
    \dualDissipation
    \left(
        \drivingForceDis;
        \materialParams
    \right)
    \geq
    0.
\end{aligned}
\end{equation}
Thus, the state laws in \cref{eq:gsm_state_laws_main} and the evolution law in \cref{eq:gsm_dual_evolution_main} define the constitutive response underlying the parameter-to-response map $\parametersToStateMap$. Convexity, normalization of the dissipation potential, and Legendre-Fenchel duality ensure nonnegative mechanical dissipation.

In this paper, we focus on incompressible materials, which satisfy
\begin{equation}
\label{eq:small_strain_incompressibility_main}
    \tr{\strainTensor}=0.
\end{equation}
For exact incompressibility, the free energy is expressed as
\begin{equation}
\label{eq:inc_free_energy_split_main}
    \freeEnergy
    \left(
        \strainTensor,
        \internalVars;
        \materialParams
    \right)
    =
    \freeEnergyInc
    \left(
        \strainTensor,
        \internalVars;
        \materialParams
    \right)
    -
    \pressure\tr{\strainTensor},
\end{equation}
where $\freeEnergyInc$ depends on the strain only through its deviatoric part, and $\pressure$ is the Lagrange multiplier enforcing the incompressibility constraint in \cref{eq:small_strain_incompressibility_main}. For the incompressible formulation, the dual dissipation potential is restricted to deviatoric dissipative mechanisms,
\begin{equation}
\label{eq:inc_dual_dissipation_split_main}
    \dualDissipation
    \left(
        \drivingForceDis;
        \materialParams
    \right)
    =
    \dualDissipationInc
    \left(
        \drivingForceDis;
        \materialParams
    \right)
    +
    \pi_{\mathrm{vol}}^{*},
    \qquad
    \pi_{\mathrm{vol}}^{*}=0.
\end{equation}
Using the decomposition of the Cauchy stress into deviatoric and volumetric contributions, the state laws in \cref{eq:gsm_state_laws_main} and the evolution law in \cref{eq:gsm_dual_evolution_main} give the following constitutive equations for incompressible materials:
\begin{equation}
\label{eq:inc_constitutive_equations_abstract_main}
    \stressTensor
    =
    \frac{\partial\freeEnergyInc}{\partial\strainTensor}
    -
    \pressure\identityTensor
    =
    \deviatoricStress-\pressure\identityTensor,
    \qquad
    \drivingForceDis_i
    =
    -
    \frac{\partial\freeEnergyInc}{\partial\internalVars_i},
    \qquad
    \dot{\internalVars}
    \in
    \partial_{\drivingForceDis}
    \dualDissipationInc
    \left(
        \drivingForceDis;
        \materialParams
    \right),
\end{equation}
where $\deviatoricStress$ is the deviatoric Cauchy stress and $\identityTensor$ is the second-order identity tensor. The pressure constraint term $-\pressure\tr{\strainTensor}$ is independent of the internal variables and therefore does not contribute to their thermodynamic driving forces. Thus, $\drivingForceDis_i$ defined in \cref{eq:gsm_state_laws_main} remain unchanged.

\subsection{Constitutive model library}
\label{subsec:gsm_model_library_benchmarks}

The constitutive equations \cref{eq:inc_constitutive_equations_abstract_main} are now specialized to define the constitutive model library used for model discovery.  The library combines equilibrium elasticity, Maxwell viscoelasticity as well as rate-dependent and rate-independent plasticity with isotropic and kinematic hardening. 
\begin{figure}[!b]
\centering
\begin{tikzpicture}[
  x=1cm,
  y=1cm,
  line width=0.9pt,
  >=Latex,
  incRheoLine/.style={draw=black!88, line width=0.9pt},
  incRheoSpring/.style={decorate, decoration={zigzag, segment length=5.4pt, amplitude=1.9pt}},
  incRheoNode/.style={circle, draw=black!88, fill=white, inner sep=1.8pt},
  incRheoGroupLabel/.style={
    font=\small\bfseries,
    align=center
  },
  incRheoElement/.style={font=\normalsize},
  incRheoAnnotation/.style={font=\scriptsize, text=black!70, align=center},
]

\def\incRheoVEL{1.15}
\def\incRheoVER{4.55}
\def\incRheoVPL{5.85}
\def\incRheoVPR{8.75}
\def\incRheoEqY{4.75}
\def\incRheoMxY{3.55}
\def\incRheoIsoY{4.75}
\def\incRheoKinY{3.85}
\def\incRheoYieldY{2.95}
\def\incRheoEtaY{2.05}
\def\incRheoJoinY{3.55}

\newcommand{\IncRheoOpenNode}[2]{\node[incRheoNode] at (#1,#2) {};}
\newcommand{\IncRheoDashpot}[3]{%
  \pgfmathsetmacro{\incRheoMidX}{0.5*(#1+#2)}
  \draw[incRheoLine] (#1,#3) -- (\incRheoMidX-0.38,#3);
  \draw[incRheoLine] (\incRheoMidX-0.38,#3) -- ++(0.16,0);
  \draw[incRheoLine] (\incRheoMidX-0.22,#3+0.17) -- ++(0,-0.34);
  \draw[incRheoLine] (\incRheoMidX-0.22,#3) -- ++(0.18,0);
  \draw[incRheoLine] (\incRheoMidX-0.04,#3+0.17) rectangle ++(0.36,-0.34);
  \draw[incRheoLine] (\incRheoMidX+0.12,#3+0.13) -- ++(0,-0.26);
  \draw[incRheoLine] (\incRheoMidX+0.32,#3) -- (#2,#3);
}

\filldraw[green!3, draw=green!45!black, rounded corners=1.5pt, line width=0.75pt]
  (0.72,2.72) rectangle (4.98,5.98);

\filldraw[
  orange!3,
  draw=orange!75!red,
  rounded corners=1.5pt,
  line width=0.75pt
]
  (5.42,1.42) rectangle (9.88,5.98);

\node[incRheoGroupLabel, text=green!35!black] at (2.85,5.70)
  {Viscoelastic};

\node[incRheoGroupLabel, text=orange!75!red] at (7.30,5.70)
  {Viscoplastic};

\draw[incRheoLine]
  (\incRheoVEL,\incRheoMxY) --
  (\incRheoVEL,\incRheoEqY);

\draw[incRheoLine]
  (\incRheoVER,\incRheoMxY) --
  (\incRheoVER,\incRheoEqY);

\IncRheoOpenNode{\incRheoVEL}{\incRheoEqY}
\IncRheoOpenNode{\incRheoVER}{\incRheoEqY}

\draw[incRheoLine]
  (\incRheoVEL,\incRheoEqY) --
  ++(0.25,0);

\draw[incRheoLine,incRheoSpring]
  ($(\incRheoVEL,\incRheoEqY)+(0.25,0)$) --
  ($(\incRheoVER,\incRheoEqY)+(-0.25,0)$);

\draw[incRheoLine]
  ($(\incRheoVER,\incRheoEqY)+(-0.25,0)$) --
  (\incRheoVER,\incRheoEqY);

\node[incRheoElement] at (2.85,5.05)
  {$\shearModulus$};

\IncRheoOpenNode{\incRheoVEL}{\incRheoMxY}
\IncRheoOpenNode{\incRheoVER}{\incRheoMxY}

\draw[incRheoLine]
  (\incRheoVEL,\incRheoMxY) --
  ++(0.22,0);

\draw[incRheoLine,incRheoSpring]
  ($(\incRheoVEL,\incRheoMxY)+(0.22,0)$) --
  (2.75,\incRheoMxY);

\draw[incRheoLine]
  (2.75,\incRheoMxY) --
  (2.95,\incRheoMxY);

\IncRheoDashpot{2.95}{\incRheoVER}{\incRheoMxY}

\node[incRheoElement] at (2.18,3.88)
  {$\maxwellShearModulus$};

\node[incRheoElement] at (3.82,3.88)
  {$\maxwellRelaxationTime$};

\node[incRheoAnnotation] at (3.66,3.05)
  {relaxation time};

\draw[incRheoLine]
  (\incRheoVER,\incRheoJoinY) --
  (\incRheoVPL,\incRheoJoinY);

\draw[incRheoLine]
  (\incRheoVPL,\incRheoEtaY) --
  (\incRheoVPL,\incRheoIsoY);

\draw[incRheoLine]
  (\incRheoVPR,\incRheoEtaY) --
  (\incRheoVPR,\incRheoIsoY);

\IncRheoOpenNode{\incRheoVPL}{\incRheoIsoY}
\IncRheoOpenNode{\incRheoVPR}{\incRheoIsoY}

\draw[incRheoLine]
  (6.08,4.52) rectangle (8.52,4.98);

\draw[incRheoLine]
  (\incRheoVPL,\incRheoIsoY) --
  (6.08,\incRheoIsoY);

\draw[incRheoLine]
  (6.08,\incRheoIsoY) --
  (6.22,\incRheoIsoY);

\draw[incRheoLine,incRheoSpring]
  (6.22,\incRheoIsoY) --
  (8.38,\incRheoIsoY);

\draw[incRheoLine]
  (8.38,\incRheoIsoY) --
  (8.52,\incRheoIsoY);

\draw[incRheoLine]
  (8.52,\incRheoIsoY) --
  (\incRheoVPR,\incRheoIsoY);

\node[incRheoElement] at (7.30,5.18)
  {$\isoHardeningModulus$};

\IncRheoOpenNode{\incRheoVPL}{\incRheoKinY}
\IncRheoOpenNode{\incRheoVPR}{\incRheoKinY}

\draw[incRheoLine]
  (\incRheoVPL,\incRheoKinY) --
  ++(0.24,0);

\draw[incRheoLine,incRheoSpring]
  ($(\incRheoVPL,\incRheoKinY)+(0.24,0)$) --
  ($(\incRheoVPR,\incRheoKinY)+(-0.24,0)$);

\draw[incRheoLine]
  ($(\incRheoVPR,\incRheoKinY)+(-0.24,0)$) --
  (\incRheoVPR,\incRheoKinY);

\node[incRheoElement] at (7.30,4.15)
  {$\kinHardeningModulus$};

\IncRheoOpenNode{\incRheoVPL}{\incRheoYieldY}
\IncRheoOpenNode{\incRheoVPR}{\incRheoYieldY}

\draw[incRheoLine]
  (\incRheoVPL,\incRheoYieldY) --
  (6.58,\incRheoYieldY);

\begin{scope}[
  shift={(6.58,\incRheoYieldY)},
  line width=0.75pt,
  draw=black!88
]
  \draw (0,0) -- (0.62,0);
  \draw (0.92,0) -- (0.82,0.19);
  \draw (0.82,0.19) -- (0.44,0.19);
  \draw (0.92,0) -- (1.54,0);
  \draw (0.44,0.19) -- (0.54,0) -- (0.64,0.19) -- cycle;
\end{scope}

\draw[incRheoLine]
  (8.12,\incRheoYieldY) --
  (\incRheoVPR,\incRheoYieldY);

\node[incRheoElement] at (7.30,3.26)
  {$\yieldStress$};

\IncRheoOpenNode{\incRheoVPL}{\incRheoEtaY}
\IncRheoOpenNode{\incRheoVPR}{\incRheoEtaY}

\IncRheoDashpot{\incRheoVPL}{\incRheoVPR}{\incRheoEtaY}

\node[incRheoElement] at (7.30,1.68)
  {$\vpViscosity$};

\coordinate (incRheoDeviatoricOutput)
  at (9.75,\incRheoJoinY);

\draw[incRheoLine,-Latex]
  (\incRheoVPR,\incRheoJoinY) --
  node[above,incRheoElement] {$\deviatoricStress$}
  (incRheoDeviatoricOutput);
\end{tikzpicture}

\caption{
Schematic rheological representation of the constitutive model library. The viscoelastic part consists of an equilibrium spring with shear modulus $\shearModulus$ and one Maxwell element characterized by the shear modulus $\maxwellShearModulus$ and relaxation time $\maxwellRelaxationTime$. The viscoplastic part contains isotropic and kinematic hardening with hardening moduli $\isoHardeningModulus$ and $\kinHardeningModulus$, respectively, the initial yield threshold $\yieldStress$, and the viscoplastic viscosity $\vpViscosity$. A positive $\vpViscosity$ gives a rate-dependent viscoplastic response, whereas $\vpViscosity=0$ denotes the rate-independent limit in the implemented return mapping. Springs represent elastic or hardening contributions, the dashpots represent rate-dependent contributions, and the yield element represents the plastic yield threshold. The rheological network determines the deviatoric Cauchy stress $\deviatoricStress$. Cauchy stress $\stressTensor$ follows from \cref{eq:inc_constitutive_equations_abstract_main}.}
\label{fig:inc_single_branch_rheology}
\end{figure}
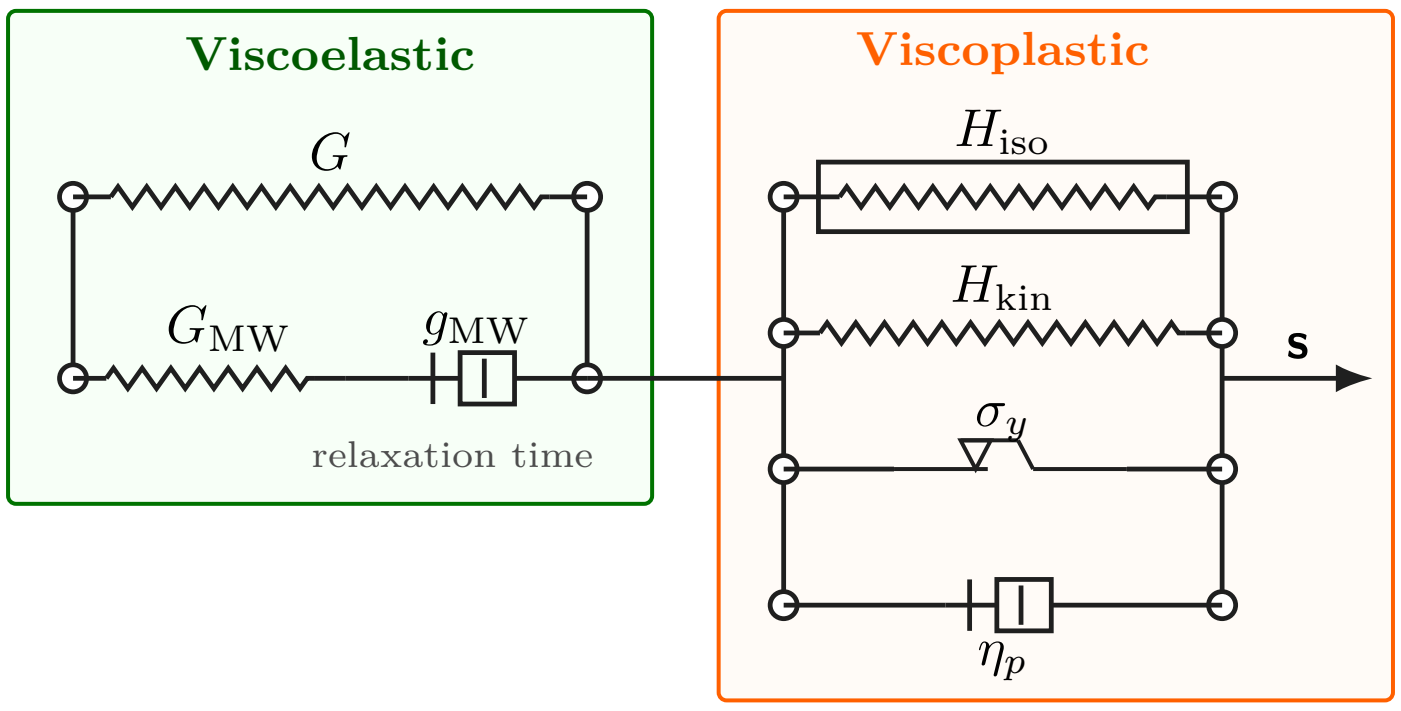
The rheological structure of the model library is shown in \cref{fig:inc_single_branch_rheology} and the constitutive model construction follows the lines of \cite{flaschel_generalizedStandardMaterialModelsEUCLID_2023}. In this work, the free energy potential is modeled as a function of the prescribed infinitesimal strain $\strainTensor$ and the internal variables
\begin{equation}
\label{eq:gsm_internal_variables_main}
    \internalVars
    =
    \left\{\maxwellStrain_{\indMaxwell},
        \viscoplasticStrain,
        \isoHardeningVar,
        \kinHardeningVar\right\}.
\end{equation}
Here and in the following, curly braces denote sets, whereas square brackets carrying an index range denote ordered collections or block vectors, with entries arranged in increasing index order. $\maxwellStrain_{\indMaxwell}$ is the viscous strain in the Maxwell element, $\viscoplasticStrain$ is the plastic strain tensor, $\isoHardeningVar$ is the scalar isotropic hardening variable, and $\kinHardeningVar$ is the tensor-valued kinematic hardening variable. The variable $\viscoplasticStrain$ represents the plastic strain for $\vpViscosity>0$ and the plastic strain in the rate-independent specialization. Consistent with material incompressibility, all tensor-valued internal variables are restricted to the deviatoric subspace,
\begin{equation}
\label{eq:internal_trace_constraints_main}
    \tr{\maxwellStrain_{\indMaxwell}}
    =
    0,
    \qquad
    \tr{\viscoplasticStrain}
    =
    0,
    \qquad
    \tr{\kinHardeningVar}
    =
    0.
\end{equation}
Adopting \cite{flaschel_generalizedStandardMaterialModelsEUCLID_2023}, the free energy potential of the constitutive library is
\begin{equation}
\label{eq:inc_free_energy_main}
\begin{aligned}
    \freeEnergyInc
    \left(
        \strainTensor,
        \internalVars;
        \materialParams
    \right)
    =\;&
    \frac{1}{2}
    \left[
        2\shearModulus\,
        \dev{
            \strainTensor-\viscoplasticStrain
        }
        :
        \dev{
            \strainTensor-\viscoplasticStrain
        }
    \right]
    \\
    &+
    \frac{1}{2}
    \isoHardeningModulus
    \isoHardeningVar^{2}
    +
    \frac{1}{2}
    \kinHardeningModulus
    \kinHardeningVar:\kinHardeningVar
    \\
    &+
    \frac{1}{2}
    \left[
        2\maxwellShearModulus\,
        \dev{
            \strainTensor
            -
            \maxwellStrain_{\indMaxwell}
            -
            \viscoplasticStrain
        }
        :
        \dev{
            \strainTensor
            -
            \maxwellStrain_{\indMaxwell}
            -
            \viscoplasticStrain
        }
    \right].
\end{aligned}
\end{equation}
Here, $\shearModulus$ is the equilibrium shear modulus, $\maxwellShearModulus$ is the shear modulus of the Maxwell branch, and $\isoHardeningModulus$ and $\kinHardeningModulus$ are the isotropic and kinematic hardening moduli, respectively. For positive active moduli, this free energy potential satisfies the requirements stated in \cref{subsec:gsm_thermodynamic_structure}. 

The dissipative thermodynamic forces follow from the constitutive equations \cref{eq:inc_constitutive_equations_abstract_main}. For the present library, the dissipative thermodynamic forces conjugate to the viscous strain in the Maxwell element, the plastic strain, the isotropic hardening variable, and the kinematic hardening variable are
\begin{equation}
\label{eq:inc_dissipative_forces_main}
\begin{aligned}
    \drivingForceDis_{\indMaxwell}
    &=
    -\frac{\partial\freeEnergyInc}
          {\partial\maxwellStrain_{\indMaxwell}}
    =
    2\maxwellShearModulus\,
    \dev{
        \strainTensor
        -\maxwellStrain_{\indMaxwell}
        -\viscoplasticStrain
    },
    &\qquad
    \drivingForceDis_{\mathrm{I}}
    &=
    -\frac{\partial\freeEnergyInc}
          {\partial\viscoplasticStrain}
    =
    \deviatoricStress,
    \\[0.6em]
    \drivingForceDisscalar_{\mathrm{II}}
    &=
    -\frac{\partial\freeEnergyInc}
          {\partial\isoHardeningVar}
    =
    -\isoHardeningModulus\isoHardeningVar,
    &\qquad
    \drivingForceDis_{\mathrm{III}}
    &=
    -\frac{\partial\freeEnergyInc}
          {\partial\kinHardeningVar}
    =
    -\kinHardeningModulus\kinHardeningVar,
\end{aligned}
\end{equation}
respectively.
The force-based dual dissipation potential is decomposed additively into viscoelastic and viscoplastic contributions,
\begin{equation}
\label{eq:inc_dual_potential_split_main}
    \dualDissipationInc
    \left(
        \drivingForceDis;
        \materialParams
    \right)
    =
    \dualdissipationVEInc
    \left(
        \drivingForceDis_{\indMaxwell};
        \materialParams
    \right)
    +
    \dualdissipationVPInc
    \left(
        \drivingForceDis_\mathrm{I},
        \drivingForceDisscalar_{\mathrm{II}},
        \drivingForceDis_\mathrm{III};
        \materialParams
    \right),
\end{equation}
with the viscoelastic contribution
\begin{equation}
\label{eq:inc_ve_dual_main}
    \dualdissipationVEInc
    \left(
        \drivingForceDis_{\indMaxwell};
        \materialParams
    \right)
    =
    \frac{1}{
        4\maxwellShearModulus
        \maxwellRelaxationTime
    }
    \drivingForceDis_{\indMaxwell}
    :
    \drivingForceDis_{\indMaxwell},
\end{equation}
where $\maxwellRelaxationTime$ denotes the relaxation time of the Maxwell branch. The plastic branch is characterized by the scalar yield function
\begin{equation}
\label{eq:inc_overstress_force_main}
\begin{aligned}
    \phi_{\mathrm y}
    \left(
        \drivingForceDis_\mathrm{I},
        \drivingForceDisscalar_{\mathrm{II}},
        \drivingForceDis_{\mathrm{III}};
        \materialParams
    \right)
    ={}&
    \sqrt{\frac{3}{2}}
    \norm{
        \drivingForceDis_\mathrm{I}
        +
        \drivingForceDis_{\mathrm{III}}
    }
    +
    \drivingForceDisscalar_{\mathrm{II}}
    -
    \yieldStress
    \\
    ={}&
    \sqrt{\frac{3}{2}}
    \norm{
        \deviatoricStress
        -
        \kinHardeningModulus
        \kinHardeningVar
    }
    -
    \yieldStress
    -
    \isoHardeningModulus
    \isoHardeningVar,
\end{aligned}
\end{equation}
where $\yieldStress$ denotes the initial yield stress and the second line follows from \cref{eq:inc_dissipative_forces_main}. With \eqref{eq:inc_overstress_force_main} and $\vpViscosity>0$ a viscoplastic viscosity, the viscoplastic contribution $\dualdissipationVPInc$ from \eqref{eq:inc_dual_potential_split_main} specifies to the Perzyna-type dual dissipation potential \cite{Perzyna1966Viscoplasticity} as follows
\begin{equation}
\label{eq:inc_vp_dual_main}
\begin{aligned}
    &\dualdissipationVPInc
    \left(
        \drivingForceDis_\mathrm{I},
        \drivingForceDisscalar_{\mathrm{II}},
        \drivingForceDis_{\mathrm{III}};
        \materialParams
    \right)
    =
    \frac{1}{2\vpViscosity}
    \left\langle
        \phi_{\mathrm y}
        \left(
            \drivingForceDis_\mathrm{I},
            \drivingForceDisscalar_{\mathrm{II}},
            \drivingForceDis_{\mathrm{III}};
            \materialParams
        \right)
    \right\rangle_{+}^{2}, \quad
    \vpViscosity>0.
\end{aligned}
\end{equation}
Here, $\langle \phi_{\mathrm y} \rangle_{+}$ denotes the Macaulay bracket, that is, the positive-part operator $\left\langle \phi_{\mathrm y}\right\rangle_{+} = \max\{\phi_{\mathrm y},0\}$. This potential is proper, convex, nonnegative, and normalized at the undeformed reference state. Its subdifferential with respect to $\drivingForceDis_\mathrm{I}$, $\drivingForceDisscalar_{\mathrm{II}}$, and $\drivingForceDis_\mathrm{III}$ determines the evolution of the plastic strain and the two hardening variables. For $\vpViscosity>0$, the evolution vanishes for $\phi_{\mathrm y}\leq0$, whereas $\phi_{\mathrm y}>0$ activates associative viscoplastic flow. The rate-independent elastoplastic specialization is obtained in the limit $\vpViscosity\rightarrow0^{+}$. In force space, the corresponding dual dissipation potential is the indicator function of the elastic domain. We denote this indicator by $\operatorname{I}_{\mathbb{E}_{\mathrm{el}}}$,
\begin{equation}
\label{eq:inc_rate_independent_dual_main}
    \dualdissipationEPInc
    \left(
        \drivingForceDis_\mathrm{I},
        \drivingForceDisscalar_{\mathrm{II}},
        \drivingForceDis_{\mathrm{III}};
        \materialParams
    \right)
    =
    \operatorname{I}_{\mathbb{E}_{\mathrm{el}}}
    \left(
        \drivingForceDis_\mathrm{I},
        \drivingForceDisscalar_{\mathrm{II}},
        \drivingForceDis_{\mathrm{III}}
    \right),
\end{equation}
where
\begin{equation}
\label{eq:inc_indicator_potential_main}
    \operatorname{I}_{\mathbb{E}_{\mathrm{el}}}
    \left(
        \drivingForceDis_\mathrm{I},
        \drivingForceDisscalar_{\mathrm{II}},
        \drivingForceDis_\mathrm{III}
    \right)
    =
    \begin{cases}
        0,
        &
        \left(
            \drivingForceDis_\mathrm{I},
            \drivingForceDisscalar_{\mathrm{II}},
            \drivingForceDis_\mathrm{III}
        \right)
        \in
        \mathbb{E}_{\mathrm{el}},
        \\[0.4em]
        +\infty,
        &
        \text{otherwise},
    \end{cases}
\end{equation}
and
\begin{equation}
\label{eq:inc_elastic_domain_main}
    \mathbb{E}_{\mathrm{el}}
    =
    \left\{
        \left(
            \drivingForceDis_\mathrm{I},
            \drivingForceDisscalar_{\mathrm{II}},
            \drivingForceDis_{\mathrm{III}}
        \right)
        \;:\;
        \phi_{\mathrm y}
        \left(
            \drivingForceDis_\mathrm{I},
            \drivingForceDisscalar_{\mathrm{II}},
            \drivingForceDis_{\mathrm{III}};
            \materialParams
        \right)
        \leq
        0
    \right\}.
\end{equation}
The corresponding subdifferential evolution admits plastic flow on the yield surface $\phi_{\mathrm y}=0$. The rate-independent response is evaluated with the return-mapping procedure summarized in \ref{sec:appendix_inc_material_point_update}. Finally, the material parameters of the complete constitutive library are collected in
\begin{equation}
\label{eq:inc_parameter_vector_main}
    \materialParams
    =
    \left[
        \shearModulus,\;
        \maxwellShearModulus,\;
        \maxwellRelaxationTime,\;
        \yieldStress,\;
        \isoHardeningModulus,\;
        \kinHardeningModulus,\;
        \vpViscosity
    \right]\transpose
    \elm{7}.
\end{equation}
Thus, the constitutive library contains $\numMaterialParams=7$ material parameters.

\subsection{Numerical solution of the constitutive equations}
\label{subsec:gsm_incremental_response}

The constitutive equations are integrated incrementally at the material point level under prescribed loading. Let $\setTestIndices=\{1,\ldots,\numTests\}$ index a collection of mechanical tests $\setTests=\{T^{(1)},\ldots,T^{(\numTests)}\}$. Each test $T^{(\indTests)}$ is associated with a loading mode $\loadingMode^{(\indTests)}$, an integration-time vector $\bm t_{\mathrm{int}}^{(\indTests)}$ defining its temporal integration grid, and the corresponding time increments $\Delta t_n^{(\indTests)}$,
\begin{equation}
\label{eq:integration_grid_main}
    \bm t_{\mathrm{int}}^{(\indTests)}
    =
    \left[
        t_0^{(\indTests)}, \ldots, t_{N^{(\indTests)}}^{(\indTests)}
    \right]^{\mathsf T},
    \qquad
    \Delta t_n^{(\indTests)}
    =
    t_{n+1}^{(\indTests)}-t_n^{(\indTests)}>0,
\end{equation}
respectively. Let $\loadingProgram^{(\indTests)}$ denote the prescribed loading protocol for test $T^{(\indTests)}$. For a given loading mode $\loadingMode^{(\indTests)}$, the protocol is defined by the discrete scalar strain history
\begin{equation}
\label{eq:loading_protocol_definition_main}
    \loadingProgram^{(\indTests)}
    =
    \left[
        a_n^{(\indTests)}
    \right]_{n=0}^{N^{(\indTests)}},
    \qquad
    a_0^{(\indTests)}=0,
\end{equation}
where $a_n^{(\indTests)}$ is the prescribed scalar strain input at integration time $t_n^{(\indTests)}$. The corresponding strain tensor is obtained as
\begin{equation}
\label{eq:loading_protocol_strain_history_main}
    \strainTensor_n^{(\indTests)}
    =
    \strainTensor_{\loadingMode^{(\indTests)}}
    \left(a_n^{(\indTests)}\right),
    \qquad
    \tr{\strainTensor_n^{(\indTests)}}=0,
\end{equation}
where $\strainTensor_{\loadingMode^{(\indTests)}}: \mathbb{R}\rightarrow\mathbb{R}_{\mathrm{sym}}^{3\times3}$ defines the incompressible strain map associated with loading mode $\loadingMode^{(\indTests)}$. Different mechanical tests may employ the same loading mode with different prescribed strain histories.

Consider an arbitrary mechanical test $T^{(\indTests)}$. The constitutive state and stresses are initialized in the undeformed, stress-free reference state, 
\begin{equation}
\label{eq:initial_internal_state_main}
    \internalVars_0^{(\indTests)}
    =
    \vec{0},
    \qquad
    \deviatoricStress_0^{(\indTests)}
    =
    \ten{0},
    \qquad
    \pressure_0^{(\indTests)}
    =
    0,
    \qquad
    \stressTensor_0^{(\indTests)}
    =
    \ten{0}.
\end{equation}
At the beginning of increment $n\rightarrow n+1$, the internal variables $\internalVars_n^{(\indTests)}$ are known and the strain $\strainTensor_{n+1}^{(\indTests)}$ is prescribed. Using an implicit Euler discretization of \cref{eq:inc_constitutive_equations_abstract_main}, the updated internal variables and stresses must satisfy
\begin{subequations}
\label{eq:cauchy_stress_update}
\begin{align}
    \drivingForceDis_{n+1}^{(\indTests)}
    &=
    -
    \frac{
        \partial\freeEnergyInc
    }{
        \partial\internalVars
    }
    \left(
        \strainTensor_{n+1}^{(\indTests)},
        \internalVars_{n+1}^{(\indTests)};
        \materialParams
    \right),
    \\
    \frac{
        \internalVars_{n+1}^{(\indTests)}
        -
        \internalVars_n^{(\indTests)}
    }{
        \Delta t_n^{(\indTests)}
    }
    &\in
    \partial_{\drivingForceDis}
    \dualDissipationInc
    \left(
        \drivingForceDis_{n+1}^{(\indTests)};
        \materialParams
    \right),
    \label{eq:inc_discrete_evolution_main}
    \\
    \deviatoricStress_{n+1}^{(\indTests)}
    &=
    \frac{
        \partial\freeEnergyInc
    }{
        \partial\strainTensor
    }
    \left(
        \strainTensor_{n+1}^{(\indTests)},
        \internalVars_{n+1}^{(\indTests)};
        \materialParams
    \right),
    \label{eq:inc_discrete_stress_main}
    \\
    \closureOperator_{\loadingMode^{(\indTests)}}
    \left(
        \stressTensor_{n+1}^{(\indTests)}
    \right)
    &=
    0.
    \label{eq:pressure_closure_main}
\end{align}
\end{subequations}
Here, $\closureOperator_{\loadingMode^{(\indTests)}}$ represents the stress constraint associated with the prescribed loading mode $\loadingMode^{(\indTests)}$. This constraint determines the hydrostatic pressure $\pressure_{n+1}^{(\indTests)}$, which acts as the Lagrange multiplier enforcing incompressibility, and subsequently the Cauchy stress tensor $\stressTensor_{n+1}^{(\indTests)}$.

Assuming a unique incremental solution, \cref{eq:cauchy_stress_update} defines the constitutive update. Its repeated application over the integration grid determines the internal-variable and stress histories. The implicit constitutive update is solved by the predictor-corrector procedure described in \ref{sec:appendix_inc_material_point_update}. For rate-independent plasticity, an active plastic correction places the updated state on the yield surface, $\phi_{\mathrm y,n+1}=0$.

\subsection{Deterministic parameter-to-response map}
\label{subsec:gsm_response_map}

The Cauchy stress histories computed using \cref{eq:cauchy_stress_update} comprise the six independent components of the symmetric stress tensor, evaluated on integration grids. The model-distillation problem \cref{eq:gsm_distillation_variational_problem}, however, requires stress quantities on prescribed measurement grids. To this end, we construct the deterministic parameter-to-response map $\parametersToStateMap: \mathbb{R}^{\numMaterialParams} \rightarrow \mathbb{R}^{\numFuncPoints}$, where $\numFuncPoints$ is the total number of stress response entries across all observed stress quantities, measurement times, and tests.

For each test $T^{(\indTests)}$, let $\stressExtractionMapTest:\mathbb R_{\mathrm{sym}}^{3\times3}\rightarrow\mathbb R^{\numStressQuantitiesTesti}$ denote the stress quantity extraction map associated with its loading mode, where $\numStressQuantitiesTesti$ is the number of extracted stress quantities. Applying this map at all integration times gives their stress response histories, stacked with all quantities at one time followed by those at the next time,
\begin{equation}
\label{eq:inc_response_sampling_main}
    \left[
        \integrationResponseVectorTest
        \left(
            \materialParams;
            \loadingProgram^{(\indTests)}
        \right)
    \right]_n
    =
    \stressExtractionMapTest
    \left(
        \stressTensor_n^{(\indTests)}
        \left(
            \materialParams;
            \loadingProgram^{(\indTests)}
        \right)
    \right),
    \qquad
    n=0,\ldots,N^{(\indTests)}.
\end{equation}
Here, the subscript $n$ extracts the block of $\numStressQuantitiesTesti$ stress quantities at integration time $t_n^{(\indTests)}$. The vector $\integrationResponseVectorTest \in\mathbb{R}^{n_{C^{(\indTests)}}(N^{(\indTests)}+1)}$ collects the stress response on the integration grid, including all $n_{C^{(\indTests)}}$ extracted stress quantities per time step. In what follows, for the sake of simplicity, we present the formulation for one observed scalar stress quantity per mechanical test. Thus, $\numStressQuantitiesTesti=1$ and $\integrationResponseVectorTest \in\mathbb{R}^{(N^{(\indTests)}+1)}$. However, the formulation for multiple observed stress quantities is also possible by considering $\numStressQuantitiesTesti>1$.

\begin{figure}[!htbp]
\centering
\begin{tikzpicture}[
    x=1cm,
    y=1cm,
    font=\small,
    gridIntegration/.style={
        circle,
        draw=black!65,
        fill=gray!18,
        minimum size=3.6mm,
        inner sep=0pt
    },
    gridInterpolated/.style={
        circle,
        draw=blue!70!black,
        fill=blue!5,
        dashed,
        minimum size=3.6mm,
        inner sep=0pt
    },
    gridMeasurement/.style={
        circle,
        draw=blue!70!black,
        fill=blue!18,
        minimum size=3.6mm,
        inner sep=0pt
    },
    gridInterpolation/.style={
        -{Stealth[length=1.7mm,width=1.2mm]},
        draw=blue!70!black,
        dashed,
        line width=0.6pt
    },
    gridMapping/.style={
        -{Stealth[length=1.7mm,width=1.2mm]},
        draw=blue!70!black,
        line width=0.6pt
    },
    gridAxis/.style={
        -{Stealth[length=1.5mm,width=1.0mm]},
        draw=black!40,
        line width=0.4pt
    }
]

\node[anchor=west, inner sep=0pt] at (-0.15,2.4)
    {Integration grid};

\node[anchor=west, inner sep=0pt] at (-0.15,-0.6)
    {Measurement grid};

\draw[gridAxis] (-0.15,1.60) -- (8.65,1.60)
    node[right] {$t$};

\draw[gridAxis] (-0.15,0) -- (8.65,0)
    node[right] {$t$};

\foreach \n in {0,1,2,3,4,5,7} {
    \node[gridIntegration] (gi\n) at (1.15*\n,1.60) {};
}

\foreach \j/\x/\leftIndex/\rightIndex in {%
    0/0.50/0/1,%
    1/3.00/2/3,%
    2/5.05/4/5%
} {
    \node[gridInterpolated] (ip\j) at (\x,1.60) {};
    \node[gridMeasurement] (mp\j) at (\x,0) {};

    \draw[gridInterpolation]
        (gi\leftIndex.north east)
        to[out=65,in=115,looseness=1.6]
        (ip\j.north west);

    \draw[gridInterpolation]
        (gi\rightIndex.north west)
        to[out=115,in=65,looseness=1.6]
        (ip\j.north east);

    \draw[gridMapping]
        (ip\j.south) -- (mp\j.north);
}

\node[gridMeasurement] (mp3) at (gi7 |- 0,0) {};
\draw[gridMapping] (gi7.south) -- (mp3.north);

\node[text=blue!70!black] at (4.05,0.82)
    {$\measurementGridSelectionOperator^{(\indTests)}$};

\node at (4.5,-1.2) {
    $\measurementGridSelectionOperator^{(\indTests)}
    : \mathbb{R}^{N^{(\indTests)}+1}
    \rightarrow
    \mathbb{R}^{\numFuncPointsTesti}$
};

\node[gridIntegration] at (0.00,-1.95) {};
\node[anchor=west] at (0.28,-1.95)
    {Integration point};

\node[gridInterpolated] at (3.30,-1.95) {};
\node[anchor=west] at (3.58,-1.95)
    {Interpolated point};

\node[gridMeasurement] at (6.95,-1.95) {};
\node[anchor=west] at (7.23,-1.95)
    {Measurement point};

\end{tikzpicture}

\caption{Scalar mapping from the integration grid to the measurement grid for test $T^{(\indTests)}$. Dashed arrows indicate the interpolation of scalar quantities between neighbouring integration points. Solid arrows indicate the assignment of the interpolated or directly selected quantities to the corresponding measurement times.}
\label{fig:measurement_grid_selection_main}
\end{figure}
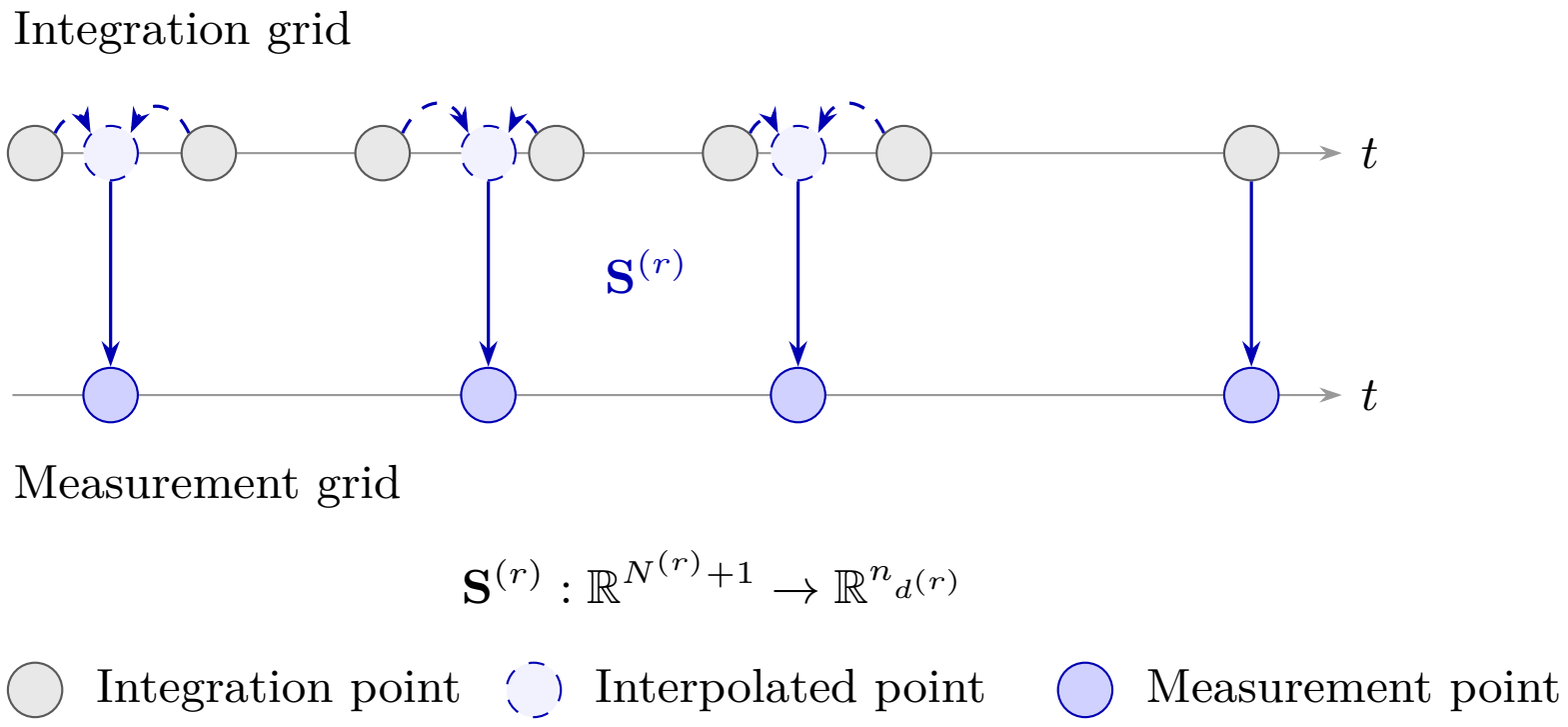

To relate the integration and measurement grids, we introduce the grid map
\begin{equation}
\label{eq:gsm_measurement_grid_mapping}
\begin{aligned}
    \measurementGridSelectionOperator^{(\indTests)}
    &: \mathbb{R}^{N^{(\indTests)}+1}
    \rightarrow
    \mathbb{R}^{\numFuncPointsTesti}.
\end{aligned}
\end{equation}
Let $\bm t^{(\indTests)} \in \mathbb{R}^{\numFuncPointsTesti}$ denote the measurement-time vector for test $T^{(\indTests)}$, where $\numFuncPointsTesti$ is the number of measurement times. The measurement-time vector satisfies
\begin{equation}
\label{eq:measurement_from_integration_grid_map_main}
    \bm t^{(\indTests)}
    =
    \measurementGridSelectionOperator^{(\indTests)}
    \left(\bm t_{\mathrm{int}}^{(\indTests)}\right).
\end{equation}
$\measurementGridSelectionOperator^{(\indTests)}$ is visualized in \cref{fig:measurement_grid_selection_main}.

\noindent Applying the grid map $\measurementGridSelectionOperator^{(\indTests)}$ to the stress response in \cref{eq:inc_response_sampling_main} gives the response vector on the measurement grid,
\begin{equation}
\label{eq:inc_response_block_vector_main}
    \func^{(\indTests)}
    \left(
        \materialParams;
        \loadingProgram^{(\indTests)}
    \right)
    =
    \measurementGridSelectionOperator^{(\indTests)}\left(
    \integrationResponseVectorTest
    \left(
        \materialParams;
        \loadingProgram^{(\indTests)}
    \right)\right)
    \in
    \mathbb{R}^{\numFuncPointsTesti}.
\end{equation}
The testwise parameter-to-response maps and their assembly over all
mechanical tests are defined by
\begin{equation}
\label{eq:inc_parameter_to_response_map_main}
\begin{aligned}
    \parametersToStateMap^{(\indTests)}
    \left(\materialParams;\loadingProgram^{(\indTests)}\right)
    &=
    \begin{bmatrix}
        \left[
            \func^{(\indTests)}
            \left(\materialParams;\loadingProgram^{(\indTests)}\right)
        \right]_{1}
        \\
        \vdots
        \\
        \left[
            \func^{(\indTests)}
            \left(\materialParams;\loadingProgram^{(\indTests)}\right)
        \right]_{\numFuncPointsTesti}
    \end{bmatrix},
    \qquad
    \parametersToStateMap
    \left(\materialParams;\loadingProgram\right)
    &=
    \begin{bmatrix}
        \parametersToStateMap^{(1)}
        \left(\materialParams;\loadingProgram^{(1)}\right)
        \\
        \vdots
        \\
        \parametersToStateMap^{(\numTests)}
        \left(\materialParams;\loadingProgram^{(\numTests)}\right)
    \end{bmatrix}.
\end{aligned}
\end{equation}
For the prescribed loading, the maps satisfy $\parametersToStateMap^{(\indTests)}: \mathbb  R^{\numMaterialParams}\rightarrow\mathbb R^{\numFuncPointsTesti}$ and $\parametersToStateMap: \mathbb  R^{\numMaterialParams}\rightarrow\mathbb R^{\numFuncPoints}$, where $ \numFuncPoints = \sum_{\indTests\in\setTestIndices}\numFuncPointsTesti$. Here, $\loadingProgram= \left[\loadingProgram^{(\indTests)}\right]_{\indTests\in\setTestIndices} \in\mathbb R^{n_{\varepsilon}}$ collects the prescribed scalar strain histories on the integration grids, with $n_{\varepsilon}= \sum_{\indTests\in\setTestIndices}\left(N^{(\indTests)}+1\right)$.
\begin{remark}
\label{subsec:gsm_mechanism_identifiability}
Within the model library, distinct material parameter vectors, and in some limiting cases distinct constitutive structures, can produce identical or nearly identical responses under a finite loading protocol, i.e.,
\begin{equation}
\label{eq:gsm_observational_indistinguishability}
    \parametersToStateMap\!
    \left(
        \materialParams^{(a)};
        \loadingProgram
    \right)
    \approx
    \parametersToStateMap\!
    \left(
        \materialParams^{(b)};
        \loadingProgram
    \right),
    \qquad
    \materialParams^{(a)}
    \neq
    \materialParams^{(b)}.
\end{equation}
For example, if the Maxwell relaxation time is much longer than the test duration, the Maxwell branch behaves approximately as an additional elastic spring. The response then depends primarily on the effective modulus $\shearModulus+\maxwellShearModulus$, rather than on $\shearModulus$ and $\maxwellShearModulus$ separately. Maxwell relaxation and rate-dependent viscoplastic flow can also produce similar transient responses over a limited range of loading rates and hold periods. Likewise, isotropic and kinematic hardening can produce similar post-yield responses under monotonic loading. The extent to which the candidate mechanisms can be distinguished depends on the amplitudes, rates, hold periods, unloading, and load reversals contained in the prescribed loading protocol. The program used in the numerical study is specified in \cref{subsec:data_loading_program}. Details on constitutive limits and parameter dependencies are given in \ref{sec:appendix_mechanism_indistinguishability}.
\end{remark}

\section{Model discovery with quantified uncertainty}
\label{sec:model_distillation}

Following \cite{ANTON2026118979}, the discovery of a sparse constitutive model with quantified uncertainty is carried out in four steps. Starting from the predefined material model library with corresponding material parameters $\materialParams\in\mathbb{R}^{n_{\materialParams}}$, the four step process determines the reduced material parameter vector $\reducedMaterialParams\in\mathbb{R}^{n_{\reducedMaterialParams}}, n_{\reducedMaterialParams}\leq n_{\materialParams}$ and its \ac{PDF}. The four steps are:
\begin{enumerate}[label=(\roman*)]
    \item \textbf{\ac{GP} posterior construction:}    
    For each mechanical test $T^{(\indTests)}$, one independent scalar-output \ac{GP} with posterior density $\gpposteriordensitytestwise\approx\condresponsedensitytestwise$ is inferred using the corresponding measurements from $\dataSet^{(\indTests)}$. Samples $\funcGP^{(\indTests)}\sim\gpposteriordensitytestwise$ from this posterior density provide the testwise target response samples used in the subsequent model distillation step formulated in \cref{eq:gsm_distillation_variational_problem}.
    
    \item \textbf{Model distillation:}
    The material parameter density $\materialParamsDensityNF$ induces the response density $\funcModelDensityNF$ through the deterministic parameter-to-response map $\parametersToStateMap$ by propagating the parameter density through the map, and thus corresponds to the PDF of the pushforward measure $\parametersToStateMapPushnof$. 
    For each test $T^{(\indTests)}$, $p_{\mathrm M}^{(\indTests)} (\functest;\nfParams)$ denotes the corresponding testwise induced response density.
    The abstract distance $\mathfrak D$ in \cref{eq:gsm_distillation_variational_problem} is realized by the testwise Wasserstein-1 distances $\testewiseWDiscrepancy$ between standardized target and induced response densities. Minimizing the testwise distances determines the \ac{NF} parameters $\nfParamsOptimal$.

    \item \textbf{Sensitivity analysis and model reduction:}
    Total-order Sobol' indices are computed for the material parameters $\materialParams\sim\materialParamsDensityNFoptimized$. Parameters with indices below a prescribed threshold are candidates for removal. Based on the sensitivities, mechanically admissible reduction rules then define the reduced constitutive model and the retained material parameter vector $\reducedMaterialParams$.
    
    \item \textbf{Recalibration:}
    The reduced constitutive model discovered in steps~(i)-(iii) is recalibrated by repeating step~(ii), now using only the retained material parameters $\reducedMaterialParams$. This yields their optimized joint density $\reducedMaterialParamsDensity$.
\end{enumerate}
The four steps are summarized in \cref{fig:workflow} and described in the following subsections. 

\newcommand{\WorkflowHeader}[3]{%
    \node[workflowHeader, draw=#3] at ([yshift=2.4mm]#1.north) {#2};%
}
\definecolor{workflowComponent}{HTML}{ECEFF1}
\definecolor{workflowDistribution}{HTML}{D5E5F0}
\definecolor{workflowProcess}{HTML}{E5DCEB}
\definecolor{workflowResult}{HTML}{F2D6B8}
\definecolor{workflowComponentBorder}{HTML}{78858D}
\definecolor{workflowDistributionBorder}{HTML}{6D8FA8}
\definecolor{workflowProcessBorder}{HTML}{947C9E}
\definecolor{workflowResultBorder}{HTML}{B78C65}
\newcommand{\colorWorkflowComponent}{workflowComponent}
\newcommand{\colorWorkflowDistribution}{workflowDistribution}
\newcommand{\colorWorkflowResult}{workflowResult}
\newcommand{\colorWorkflowProcess}{workflowProcess}

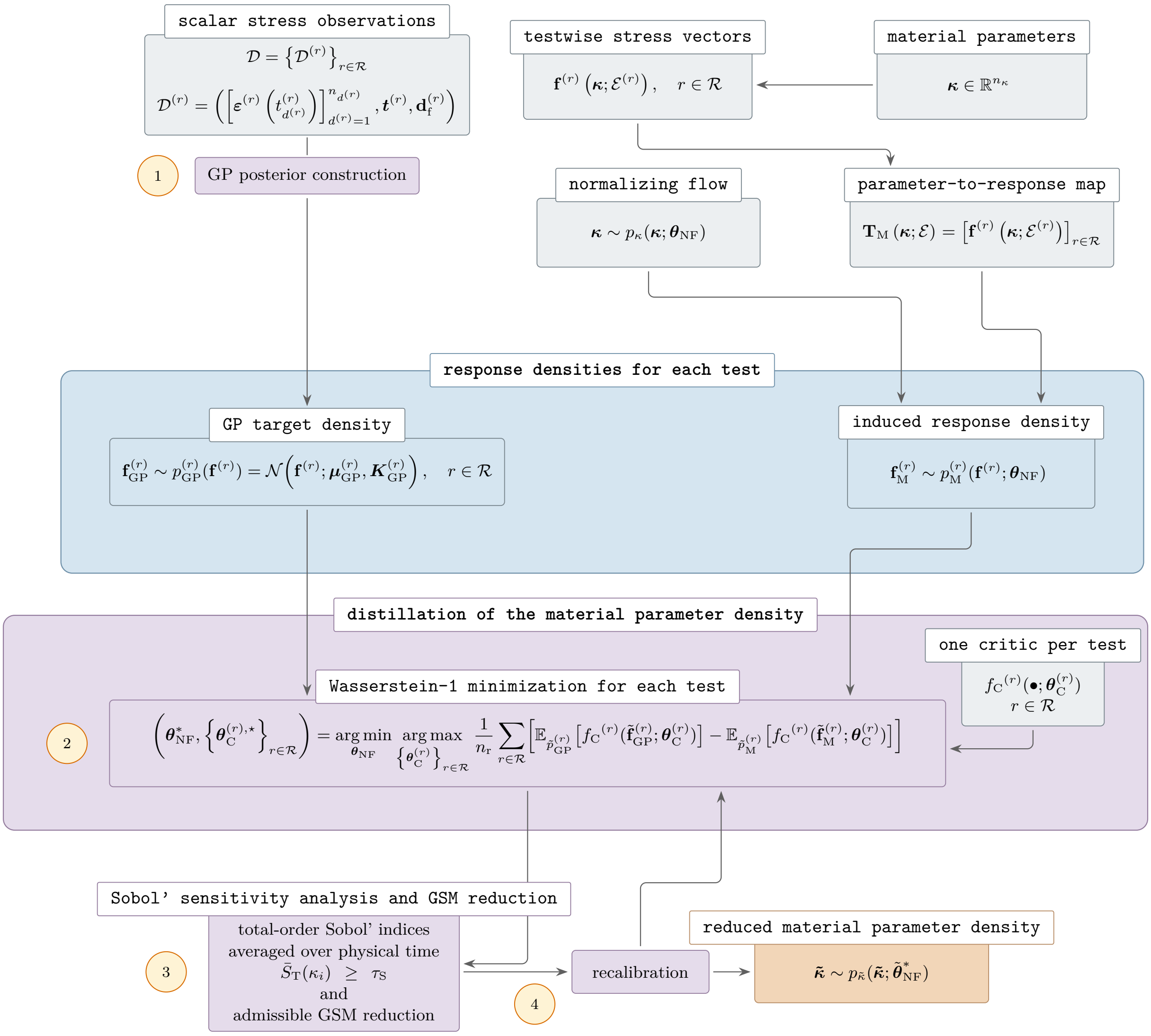
\begin{figure}[ht!]
\centering
\resizebox{1.0\textwidth}{!}{%
\begin{tikzpicture}[
    x=1cm, y=1cm,
    workflowBox/.style={rectangle, rounded corners=2pt, minimum width=3.0cm,
        minimum height=1.28cm, inner xsep=2.3mm, inner ysep=2.0mm,
        align=center, font=\small\linespread{1.05}\selectfont,
        draw=workflowComponentBorder, line width=0.45pt},
    component/.style={workflowBox, fill=\colorWorkflowComponent},
    distribution/.style={workflowBox, fill=\colorWorkflowDistribution},
    process/.style={workflowBox, fill=\colorWorkflowProcess, draw=workflowProcessBorder},
    result/.style={workflowBox, fill=\colorWorkflowResult, draw=workflowResultBorder},
    scopeBox/.style={rectangle, rounded corners=6pt, inner xsep=8mm,
        inner ysep=12mm, draw=gray!70!black, line width=0.55pt},
    distributionScope/.style={scopeBox, fill=\colorWorkflowDistribution, draw=workflowDistributionBorder},
    processScope/.style={scopeBox, fill=\colorWorkflowProcess, draw=workflowProcessBorder},
    workflowHeader/.style={rectangle, rounded corners=1pt, minimum height=6.2mm,
        inner xsep=2.5mm, inner ysep=1.0mm, align=center,
        font=\normalsize\strut\ttfamily, fill=white, text=black, line width=0.45pt},
    scopeHeader/.style={workflowHeader, font=\normalsize\strut\ttfamily\bfseries},
    stepNumber/.style={circle, minimum size=7.5mm, inner sep=0pt, align=center,
        font=\footnotesize, draw=orange!85!black, fill=yellow!55!orange!18,
        text=black, line width=0.5pt},
    flow/.style={-{Stealth[length=2.2mm,width=1.6mm]}, line width=0.55pt,
        draw=gray!75!black, rounded corners=3pt, shorten >=2pt, shorten <=2pt},
    flowNoArrow/.style={line width=0.55pt, draw=gray!75!black,
        rounded corners=3pt, shorten >=1pt, shorten <=1pt}
]

\node[component, minimum width=4.45cm] (dataset) at (-5.35,0) {%
$\displaystyle
    \dataSet=\left\{\dataSet^{(\indTests)}\right\}_{\indTests\in\setTestIndices}$\\[3.0mm]
    {$\displaystyle
    \dataSet^{(\indTests)}=\left(
    \left[
        \strainTensor^{(\indTests)}
        \left(t_{\indFuncPointsTesti}^{(\indTests)}\right)
    \right]_{\indFuncPointsTesti=1}^{\numFuncPointsTesti},
    \bm{t}^{(\indTests)},\observedDataVectorTest\right)$}%
};
\node[process, below=4mm of dataset, minimum width=2.7cm, minimum height=5mm]
    (trainGP) {GP posterior construction};
\node[stepNumber, left=3mm of trainGP] (step1) {1};

\node[component, minimum width=4.25cm] (mechanics) at (0.80,0) {%
    $\func^{(\indTests)}
    \left(
        \materialParams;
        \loadingProgram^{(\indTests)}
    \right),
    \quad
    \indTests\in\setTestIndices$%
};
\node[component, minimum width=3.9cm] (parameters) at (7.20,0) {%
    $\materialParams\in\mathbb{R}^{\numMaterialParams}$
};
\node[component, minimum width=4.15cm] (nf) at (1.00,-2.75) {%
    $\materialParams\sim\materialParamsDensityNF$%
};
\node[component, minimum width=4.90cm] (mechmod) at (7.20,-2.75) {%
    $\parametersToStateMap
    \left(
        \materialParams;
        \loadingProgram
    \right)$
    $\displaystyle
    =
    \left[
        \func^{(\indTests)}
        \left(
            \materialParams;
            \loadingProgram^{(\indTests)}
        \right)
    \right]_{\indTests\in\setTestIndices}$%
};

\node[distribution, minimum width=4.2cm, minimum height=1.25cm] (gppost) at (-5.35,-7.2) {%
    $\func^{(\indTests)}_{\mathrm{GP}} \sim
    \gpposteriordensitytestwise
    =\gp\!\left(\func^{(\indTests)};
    \bm{\mu}_{\mathrm{GP}}^{(\indTests)},
    \bm{K}_{\mathrm{GP}}^{(\indTests)}\right),\quad
    \indTests\in\setTestIndices$%
};
\node[distribution, minimum width=4.6cm, minimum height=1.35cm] (statmodel) at (7.00,-7.2) {%
    $\funcModel^{(\indTests)}\sim\funcModelDensityTest$
};

\node[
    process,
    minimum width=15.55cm,
    minimum height=1.55cm,
    align=center,
    inner xsep=3mm,
    inner ysep=2.5mm
] (wasserstein) at (-1.25,-12.25) {%
\makebox[14.8cm][c]{%
    $\displaystyle
      \left(
        \nfParamsOptimal,
        \left\{
        \criticParams^{(\indTests),\star}
        \right\}_{\indTests\in\setTestIndices}
        \right)
      =
      \argmin_{\nfParams}
      \argmax_{
            \left\{
                \criticParams^{(\indTests)}
            \right\}_{\indTests\in\setTestIndices}
        }
      \frac{1}{\numTests}
      \sum_{\indTests\in\setTestIndices}
      \Bigl[
      \mathbb{E}_{\tilde p_{\mathrm{GP}}^{(\indTests)}}
      \bigl[
          {\criticFunction}^{(\indTests)}
          (\tilde{\func}_{\mathrm{GP}}^{(\indTests)};
          \criticParams^{(\indTests)})
      \bigr]
      -
      \mathbb{E}_{\tilde p_{\mathrm M}^{(\indTests)}}
      \bigl[
          {\criticFunction}^{(\indTests)}
          (\tilde{\func}_{\mathrm M}^{(\indTests)};
          \criticParams^{(\indTests)})
      \bigr]
      \Bigr]$%
     }%
};
\node[stepNumber, left=4mm of wasserstein] (step2) {2};
\node[component, minimum width=2.65cm, minimum height=1.25cm] (lipnet) at (8.15,-11.3) {%
    ${\criticFunction}^{(\indTests)}(\bullet;\criticParams^{(\indTests)})$\\[-0.2mm]
    $\indTests\in\setTestIndices$%
};

\node[process, minimum width=4.55cm, minimum height=1.05cm, text width=4.2cm]
    (sensitivity) at (-4.85,-16.5) {%
    total-order Sobol' indices averaged over physical time\\[-0.1mm]
    $\totalSobolIndexAveraged(\kappa_i)\geq\tau_{\mathrm S}$\\[-0.1mm]
    and \\[-0.1mm]
    admissible GSM reduction%
};
\node[stepNumber, left=4mm of sensitivity] (step3) {3};
\node[process, minimum width=2.55cm, minimum height=8mm] (refine) at (0.85,-16.5) {%
    recalibration%
};
\node[stepNumber, left=3mm of refine, yshift=-6mm] (step4) {4};
\node[result, minimum width=4.35cm, minimum height=1.15cm] (finaldist) at (5.15,-16.5) {%
    $\reducedMaterialParams\sim\reducedMaterialParamsDensityNFOptimized$%
};

\begin{pgfonlayer}{background}
  \node[distributionScope, fit=(gppost)(statmodel), inner xsep=9mm, inner ysep=12mm] (distScope) {};
  \node[processScope, fit=(step2)(wasserstein)(lipnet), inner xsep=8mm, inner ysep=8mm] (distillScope) {};
\end{pgfonlayer}

\draw[flowNoArrow] (dataset.south) -- (trainGP.north);
\draw[flow] (trainGP.south) -- ([yshift=5.2mm]gppost.north);
\draw[flow] (mechanics.south) -- ++(0,-0.55) -| ([xshift=-17mm, yshift=5.2mm]mechmod.north);
\draw[flow] (parameters.west) -- (mechanics.east);
\draw[flow] (nf.south) -- ++(0,-0.55) -| ([xshift=-13mm, yshift=5.2mm]statmodel.north);
\draw[flow] (mechmod.south) -- ++(0,-1.15) -| ([xshift=13mm, yshift=5.2mm]statmodel.north);
\draw[flow] (gppost.south) -- (gppost.south |- wasserstein.north);

\draw[flow] (statmodel.south) -- ++(0,-0.75)-| ([xshift=60mm]wasserstein.north);
\draw[flow] (lipnet.south) |- ([yshift=-1mm]wasserstein.east);
\draw[flow](wasserstein.south)-- ++(0,-2.4)|- ([yshift=1.5mm]sensitivity.east);
\draw[flow] (sensitivity.east) -- (refine.west);
\draw[flow] (refine.east) -- (finaldist.west);
\draw[flow] (refine.north) -- ++(0,1.25) -| ([xshift=36mm]wasserstein.south);

\WorkflowHeader{dataset}{scalar stress observations}{workflowComponentBorder}
\WorkflowHeader{mechanics}{{testwise stress vectors}}{workflowComponentBorder}
\WorkflowHeader{parameters}{material parameters}{workflowComponentBorder}
\WorkflowHeader{nf}{normalizing flow}{workflowComponentBorder}
\WorkflowHeader{mechmod}{parameter-to-response map}{workflowComponentBorder}
\WorkflowHeader{gppost}{GP target density}{workflowComponentBorder}
\WorkflowHeader{statmodel}{induced response density}{workflowComponentBorder}
\node[scopeHeader, draw=workflowDistributionBorder] at (distScope.north) {response densities for each test};
\WorkflowHeader{wasserstein}{Wasserstein-1 minimization for each test}{workflowProcessBorder}
\WorkflowHeader{lipnet}{one critic per test}{workflowComponentBorder}
\node[scopeHeader, draw=workflowProcessBorder] at (distillScope.north) {distillation of the material parameter density};
\WorkflowHeader{sensitivity}{Sobol' sensitivity analysis and GSM reduction}{workflowProcessBorder}
\WorkflowHeader{finaldist}{reduced material parameter density}{workflowResultBorder}
\end{tikzpicture}%
}
\caption{Workflow for model discovery with quantified uncertainty in the inelastic \ac{GSM} setting. The color \raisebox{-0.5pt}{\color{\colorWorkflowComponent}\normalsize $\blacksquare$} identifies components, such as the data or the model library; \raisebox{-0.5pt}{\color{\colorWorkflowDistribution}\normalsize $\blacksquare$} identifies probability densities in response space; \raisebox{-0.5pt}{\color{\colorWorkflowProcess}\normalsize $\blacksquare$} identifies processes, such as sensitivity analysis, model reduction, and recalibration operations; and \raisebox{-0.5pt}{\color{\colorWorkflowResult}\normalsize $\blacksquare$} identifies the final reduced material parameter density. The numbered stages are: (\num{1}) conditioning of independent \ac{GP} priors on the measured stress observations to obtain the testwise \ac{GP} posteriors; (\num{2}) propagation of the \ac{NF} material parameter density through the deterministic parameter-to-response map and matching of the standardized marginal response densities for each test. Note that $\tilde{\func}_{\mathrm{GP}}^{(\indTests)}$ and $\tilde{\func}_{\mathrm M}^{(\indTests)}$ are obtained by applying the standardization map $\responseStandardization^{(\indTests)}$ to $\funcGP^{(\indTests)}$ and $\funcModel^{(\indTests)}$, respectively; (\num{3}) Sobol' sensitivity analysis using total-order indices averaged over physical time, followed by application of the mechanically admissible reduction rules of the \ac{GSM}; and (\num{4}) repetition of the distillation problem in the reduced parameter space. One critic is used for each of the mechanical test responses, and the corresponding Wasserstein-1 estimates are averaged equally.}
\label{fig:workflow}
\end{figure}
\subsection{Gaussian process model}
\label{subsec:model_distillation_gp}

The \ac{GP} posterior is inferred in three steps. We first construct the \ac{GP} input features following the input space augmentation approach \cite{pfingsten2006nonstationary}, then estimate the covariance function hyperparameters by maximizing the log marginal likelihood, and finally infer the \ac{GP} posterior for the complete measurement grid.\\

\noindent\textbf{GP input feature construction:} The \ac{GP} uses input features with a squared exponential covariance function and \acf{ARD}. These \ac{GP} input features are constructed based on a deterministic calibration of the model library. Therefore, the parameter vector $\materialParams$ defined in \cref{eq:inc_parameter_vector_main} is calibrated deterministically across all mechanical tests by nonlinear least squares, using the same noisy stress measurements that later enter the \ac{GP} likelihood. All seven material parameters are constrained to be positive, with no additional lower or upper bounds imposed. The deterministic point estimate of ${\materialParams}$ is denoted by ${\materialParams}_{\mathrm{det}}^{*}$. The calibrated model is then evaluated on the complete measurement grid to obtain the stress vector ${\mathbf f}_{\mathrm{det}}^{(\indTests)}$ for each test, with
\begin{equation}
\label{eq:gsm_gp_auxiliary_response}
    {\mathbf f}_{\mathrm{det}}^{(\indTests)}
    =
    \func^{(\indTests)}
    \left(
        {\materialParams}_{\mathrm{det}}^{*};
        \loadingProgram^{(\indTests)}
    \right),
    \qquad
    \indTests\in\setTestIndices.
\end{equation}
As \ac{GP} input features, we use the relative time $\bar t_{\indFuncPointsTesti}^{(\indTests)}$ within the test, the calibrated stress state $ f_{\mathrm{det},\indFuncPointsTesti}^{(\indTests)}$, the discrete stress rate ${\dot f}_{\mathrm{det},\indFuncPointsTesti}^{(\indTests)}$, and the cumulative absolute stress variation $ v_{\mathrm{det},\indFuncPointsTesti}^{(\indTests)}$, which are specified in more detail below. For compactness, let
\begin{equation}
\label{eq:gsm_gp_discrete_deterministic_response}
    t_{\indFuncPointsTesti}^{(\indTests)}
    =
    [\bm t^{(\indTests)}]_{\indFuncPointsTesti},
    \qquad
     f_{\mathrm{det},\indFuncPointsTesti}^{(\indTests)}
    =
    [{\mathbf f}_{\mathrm{det}}^{(\indTests)}]_{\indFuncPointsTesti}.
\end{equation}
The relative time $\bar t_{\indFuncPointsTesti}^{(\indTests)}$ is defined as
\begin{equation}
    \bar t_{\indFuncPointsTesti}^{(\indTests)}
    =
    \frac{
        t_{\indFuncPointsTesti}^{(\indTests)}-t_0^{(\indTests)}
    }{
        t_{\mathrm{f}}^{(\indTests)}-t_0^{(\indTests)}
    }
    \in[0,1].
\end{equation}
Here, $t_0^{(\indTests)}=0$ and $t_{\mathrm f}^{(\indTests)}=t_{N^{(\indTests)}}^{(\indTests)}$ denote the initial and final times of test $T^{(\indTests)}$, respectively. The discrete stress rates ${\dot f}_{\mathrm{det},\indFuncPointsTesti}^{(\indTests)}$ are computed with respect to the measurement grid times by central finite differences at interior points, a forward difference at the first point, and a backward difference at the final point. The cumulative absolute stress variation
$v_{\mathrm{det},\indFuncPointsTesti}^{(\indTests)}$ is defined as
\begin{equation}
v_{\mathrm{det},\indFuncPointsTesti}^{(\indTests)}=
\int_{t_0^{(\indTests)}}^{t_{\indFuncPointsTesti}^{(\indTests)}}
|\dot f_{\mathrm{det}}^{(\indTests)}(t)|\,\mathrm dt,
\end{equation}
and is approximated using the trapezoidal rule. Ultimately, for each measurement grid point of test $T^{(\indTests)}$, the \ac{GP} input feature vector is
\begin{equation}
\label{eq:gsm_gp_input_vector}
    \gpInput_{\indFuncPointsTesti}^{(\indTests)}
    =
    \begin{bmatrix}
        \bar t_{\indFuncPointsTesti}^{(\indTests)}
        \\
         f_{\mathrm{det},\indFuncPointsTesti}^{(\indTests)}
        \\
        {\dot f}_{\mathrm{det},\indFuncPointsTesti}^{(\indTests)}
        \\
         v_{\mathrm{det},\indFuncPointsTesti}^{(\indTests)}
    \end{bmatrix}.
\end{equation}
Each feature is standardized separately for each test $T^{(\indTests)}$ using its mean and standard deviation at the inputs entering the \ac{GP} likelihood, forming standardized input feature vector $\tilde{\gpInput}_{\indFuncPointsTesti}^{(\indTests)}$.\\

\noindent\textbf{\ac{GP} prior and hyperparameter estimation:} 
From the vector $\observedDataVectorTest$ comprising all measured stresses, $n_{\mathrm{fit}}^{(\indTests)}$ data points are selected for optimizing the \ac{GP} hyperparameters. The remaining data points are kept as validation data and used to assess the interpolation performance and coverage of the \ac{GP}. For test $T^{(\indTests)}$, let $\bm X^{(\indTests)} \in\mathbb R^{4\times n_{\mathrm{fit}}^{(\indTests)}}$ collect the $n_{\mathrm{fit}}^{(\indTests)}$ input feature vectors $\tilde{\gpInput}_{\indFuncPointsTesti}^{(\indTests)}$ at the corresponding measurement grid coordinates as columns, and let $\mathbf d_{{\mathrm{f}, \mathrm{fit}}}^{(\indTests)} \in \mathbb R^{n_{\mathrm{fit}}^{(\indTests)}}$ collect the $n_{\mathrm{fit}}^{(\indTests)}$ corresponding measured stresses. 

A zero-mean \ac{GP} is assigned to the prior of the intermediate stress response of each test. For compactness, $\gpInput$ and $\gpInputDifferent$ denote two arbitrary standardized \ac{GP} input feature vectors of the form introduced in \cref{eq:gsm_gp_input_vector}, with components $x_j$ and $x'_j$, respectively. The scaled \ac{ARD} squared exponential covariance function is defined as
\begin{equation}
\label{eq:gsm_gp_ard_rbf_kernel}
    k^{(\indTests)}
    \left(
        \gpInput,
        \gpInputDifferent;
        \gpParams^{(\indTests)}
    \right)
    =
    \left(\gpKernelOutputScale^{(\indTests)}\right)^{2}
    \exp
    \left[
        -\frac{1}{2}
        \sum_{j=1}^{4}
        \frac{
            \left(
                x_j-x'_j
            \right)^2
        }{
            \left(\ell_j^{(\indTests)}\right)^{2}
        }
    \right],
\end{equation}
and is chosen since its sample paths and mean function are smooth \cite{rasmussen_gaussianProcesses_2006}.
Here, $\gpKernelOutputScale^{(\indTests)}>0$ is the output scale, while $\ell_j^{(\indTests)}>0$ is the length scale associated with the $j$th standardized input feature. The \ac{GP} hyperparameter vector $\gpParams^{(\indTests)}=(\gpKernelOutputScale^{(\indTests)},\ell_1^{(\indTests)},\ldots, \ell_4^{(\indTests)})^{\mathsf T}$ thus collects the covariance function output scale and the four length scales.

The \ac{GP} likelihood arises from the data model in \cref{eq:gsm_abstract_observation_model} and accounts for measurement noise through the corresponding heteroscedastic variances. The diagonal measurement error covariance is defined later together with the measurement noise model. Its restriction to test $T^{(\indTests)}$ and the coordinates used for hyperparameter optimization is denoted by $\errorCovarianceFit^{(\indTests)}$. Measurement errors are assumed mutually independent between tests and between measurement grid points within each test. For numerical stability, the observed stresses entering the \ac{GP} likelihood are divided by their testwise standard deviation. The noise standard deviations are divided by the same value. No response mean is subtracted, and posterior quantities are transformed back to physical stress units after inference. 

The covariance matrix $\gpCovarianceMatrix^{(\indTests)}$ is assembled by evaluating the covariance function in \cref{eq:gsm_gp_ard_rbf_kernel} for every pair of input columns. For column indices $a$ and $b$,
\begin{equation}
     \left[
    \gpCovarianceMatrix^{(\indTests)}\!\left(
    \bm X^{(\indTests)},\bm X^{(\indTests)};
    \gpParams^{(\indTests)}
    \right)
    \right]_{ab}
    =
    k^{(\indTests)}\!\left(
    \gpInput_a^{(\indTests)},
    \gpInput_b^{(\indTests)};
    \gpParams^{(\indTests)}
    \right).   
\end{equation}
For the zero mean \ac{GP}, the corresponding log marginal likelihood is
\begin{equation}
\label{eq:gsm_gp_log_marginal_likelihood}
    \log p\!\left(
        \mathbf d_{{\mathrm{f}, \mathrm{fit}}}^{(\indTests)}
        \mid
        \bm X^{(\indTests)};
        \gpParams^{(\indTests)}
    \right)
    =
    -\frac{1}{2}
    \left(\mathbf d_{{\mathrm{f}, \mathrm{fit}}}^{(\indTests)}\right)^{\mathsf T}
    \left[
        \left(\gpCovarianceMatrixNoise\right)^{(\indTests)}
    \right]^{-1}
    \mathbf d_{{\mathrm{f}, \mathrm{fit}}}^{(\indTests)}
    -\frac{1}{2}
    \log\det\!\left[
        \left(\gpCovarianceMatrixNoise\right)^{(\indTests)}
    \right]
    -\frac{n_{\mathrm{fit}}^{(\indTests)}}{2}\log(2\pi),
\end{equation}
where $\left(\gpCovarianceMatrixNoise\right)^{(\indTests)}$ is defined as
\begin{equation}
\label{eq:gsm_gp_fitting_covariance}
    \left(\gpCovarianceMatrixNoise\right)^{(\indTests)}
    =
    \gpCovarianceMatrix^{(\indTests)}\!\left(
        \bm X^{(\indTests)},
        \bm X^{(\indTests)};
        \gpParams^{(\indTests)}
    \right)
    +
    \errorCovarianceFit^{(\indTests)}.
\end{equation}
Thus, the prescribed measurement noise enters the log marginal likelihood through $\left(\gpCovarianceMatrixNoise\right)^{(\indTests)}$. A suitable point estimate for the hyperparameters $\gpParams$ is estimated by solving the optimization problem
\begin{equation}
\label{eq:gsm_gp_hyperparameter_optimization}
    \left(\gpParamsOptimal\right)^{(\indTests)}
    =
    \argmax_{\gpParams^{(\indTests)}}
    \log p\!\left(
        \mathbf d_{{\mathrm{f}, \mathrm{fit}}}^{(\indTests)}
        \mid
        \bm X^{(\indTests)};
        \gpParams^{(\indTests)}
    \right).
\end{equation}
The optimization is performed using the Adam algorithm \cite{kingma_ADAM_2015}.\\

\noindent\textbf{\ac{GP} posterior:} With the optimized hyperparameters $\left(\gpParamsOptimal\right)^{(\indTests)}$ at hand, the prior is conditioned on the measured stresses $\mathbf d_{\mathrm{f},\mathrm{fit}}^{(\indTests)}$ at the inputs $\bm X^{(\indTests)}$. Note that the \ac{GP} is conditioned only on the measurement points $\bm X^{(\indTests)}$ also used for hyperparameter optimization. During distillation, the resulting \ac{GP} posterior is then evaluated on the complete measurement grid. 

The input matrix for all points on the measurement grid denoted by $\bm X_{*}^{(\indTests)}$ is
\begin{equation}
\label{eq:gsm_gp_query_input_matrix}
    \bm X_{*}^{(\indTests)}
    =
    \left[
        \tilde\gpInput_{\indFuncPointsTesti}^{(\indTests)}
    \right]_{\indFuncPointsTesti=1}^{\numFuncPointsTesti}
    \in
    \mathbb{R}^{4\times\numFuncPointsTesti}.
\end{equation}
Each column of $\bm X_{*}^{(\indTests)}$ contains the four \ac{GP} input features at one measurement grid point. The cross-covariance between $\bm X_{*}^{(\indTests)}$ and $\bm X^{(\indTests)}$, together with the covariance at the inputs $\bm X_{*}^{(\indTests)}$, are
\begin{equation}
\label{eq:gsm_gp_query_covariances}
\begin{aligned}
    \bm K_{*}^{(\indTests)}
    &:=
    \gpCovarianceMatrix^{(\indTests)}\!\left(
        \bm X_{*}^{(\indTests)},
        \bm X^{(\indTests)};
        \left(\gpParamsOptimal\right)^{(\indTests)}
    \right),
    \\
    \bm K_{**}^{(\indTests)}
    &:=
    \gpCovarianceMatrix^{(\indTests)}\!\left(
        \bm X_{*}^{(\indTests)},
        \bm X_{*}^{(\indTests)};
        \left(\gpParamsOptimal\right)^{(\indTests)}
    \right).
\end{aligned}
\end{equation}
The posterior mean and covariance are therefore
\begin{equation}
\label{eq:gsm_gp_posterior_mean_covariance}
\begin{aligned}
    \vec{\mu}_{\mathrm{GP}}^{(\indTests)}
    &=
    \bm K_{*}^{(\indTests)}
    \left[
        \left(\gpCovarianceMatrixNoise\right)^{(\indTests)}
    \right]^{-1}
    \mathbf d_{{\mathrm{f}, \mathrm{fit}}}^{(\indTests)},
    \\
    \bm K_{\mathrm{GP}}^{(\indTests)}
    &=
    \bm K_{**}^{(\indTests)}
    -
    \bm K_{*}^{(\indTests)}
    \left[
        \left(\gpCovarianceMatrixNoise\right)^{(\indTests)}
    \right]^{-1}
    \left(\bm K_{*}^{(\indTests)}\right)^{\mathsf T}.
\end{aligned}
\end{equation}
The observation noise covariance enters through $\left(\gpCovarianceMatrixNoise\right)^{(\indTests)}$. Accordingly, $\vec{\mu}_{\mathrm{GP}}^{(\indTests)} \in\mathbb{R}^{\numFuncPointsTesti}$ and $\bm{K}_{\mathrm{GP}}^{(\indTests)} \in\mathbb{R}^{\numFuncPointsTesti\times\numFuncPointsTesti}$ define the Gaussian posterior density on the same test specific response space as the constitutive response vector in \cref{eq:inc_response_block_vector_main}. The resulting testwise \ac{GP} posterior density is 
\begin{equation}
\label{eq:gsm_testwise_gp_posterior}
    \gpposteriordensitytestwise
    =
    \gp\!\left(
        \func^{(\indTests)};
        \vec{\mu}_{\mathrm{GP}}^{(\indTests)},
        \bm{K}_{\mathrm{GP}}^{(\indTests)}
    \right),
    \qquad
    \funcGP^{(\indTests)}\sim\gpposteriordensitytestwise.
\end{equation}
Since an independent \ac{GP} is fitted to each mechanical test, each $\gpposteriordensitytestwise$ retains the posterior correlation between measurement grid points within that test. Consequently, the statistical target consists only of testwise posterior densities, which are matched separately during model distillation. Cross-test dependence is not modeled because it cannot be estimated from one observed response history per test without additional assumptions or repeated paired observations. Such paired data are generally difficult to obtain experimentally because different loading protocols typically must be applied to different specimens.

\subsection{Model distillation}
\label{subsec:model_distillation_nf}

This subsection is presented in three parts. We first introduce the \ac{NF} representation of the material parameter density, then define the testwise Wasserstein-1 distance, and finally describe the solution to the resulting minimax problem.\\

\noindent\textbf{\ac{NF} representation of the material parameter density:} We approximate the joint distribution $\materialParamsDensity$ using a \ac{NF} which enables modeling of complex, high-dimensional and multi-modal distributions and potential dependencies between material parameters \cite{papamakarios_normalizingFlows_2021}. Specifically,
\begin{equation}
\label{eq:gsm_nf_parameterization}
    \materialParams
    =
    \nfTransform
    \left(
        \nfBaseSamples;
        \nfParams
    \right),
    \qquad
    \nfBaseSamples
    \sim
    \gp
    \left(
        \vec{0},
        \ten{I}
    \right),
\end{equation}
where $\nfParams$ denotes the trainable parameters of the \ac{NF}, $\vec{0} \in \mathbb R^{\numMaterialParams}, \ten{I}\in \mathbb R^{\numMaterialParams \times \numMaterialParams }$ denote vector of zeros and identity matrix, respectively. Given that $\nfTransform(\bullet;\nfParams)$ is a diffeomorphism, i.e., that the transformation has an inverse $\nfTransform^{-1}$ and both $\nfTransform$ and $\nfTransform^{-1}$ are differentiable, the material parameter density $\materialParamsDensityNF$ can be obtained by a change of variables \cite{rudin_realAndComplexAnalysis_1987,bogachev_measureTheory_2006} as follows
\begin{equation}
\label{eq:gsm_nf_probability_density}
    \materialParamsDensityNF
    =
    p_{\mathrm{z}^{(0)}}
    \left(
        \nfTransform^{-1}(\materialParams;\nfParams)
    \right)
    \left|
        \det
        \frac{
            \partial\nfTransform^{-1}(\materialParams;\nfParams)
        }{
            \partial\materialParams
        }
    \right|.
\end{equation}
Following \cite{ANTON2026118979}, we construct $\nfTransform(\bullet;\nfParams)$ as a finite sequence of \ac{IAF} transformations \cite{kingma_inverseAutoregressiveFlow_2016}. The mean and covariance of the Gaussian base density are fixed because any parameterization can generally be absorbed by the trainable transformation $\nfTransform(\bullet;\nfParams)$. The autoregressive structure allows $\materialParamsDensityNF$ to represent dependencies between the material parameters. It also gives a triangular Jacobian, which allows the determinant in \cref{eq:gsm_nf_probability_density} to be computed efficiently. In addition, \acp{IAF} generate samples efficiently, which is important because the Wasserstein-1 distance is estimated using Monte Carlo integration based on samples from $\materialParamsDensityNF$. Under mild assumptions, autoregressive flows can approximate a broad class of joint densities \cite{bogachev_triangularTransformationsOfMeasures_2005}. A detailed description of the transformation sequence, its parameterization using masked autoencoder for distribution estimation networks, and the corresponding masks is provided in \cite{ANTON2026118979}. A more general review of \acp{NF} is given in \cite{papamakarios_normalizingFlows_2021}.

The overall transformation $\nfTransform(\bullet;\nfParams)$ in \cref{eq:gsm_nf_parameterization} consists of a sequence of \ac{IAF} transformations followed by a final component-wise map to the physical material parameters. Starting from the Gaussian base sample $\nfBaseSamples$, the sequence of $\nfNumTransforms$ \ac{IAF} transformations produces $\nfIntermediateSamples^{(\nfNumTransforms)} \in\mathbb R^{\numMaterialParams}$. Its components $z_i^{(\nfNumTransforms)}$ are unconstrained. To restrict all material parameters in strictly positive real space $\mathbb R_{>0}^{\numMaterialParams}$, the final component-wise map in the overall transformation $\nfTransform$ is defined by
\begin{equation}
\label{eq:gsm_nf_physical_parameter_map}
    \kappa_i
    =
    e^{z_i^{(\nfNumTransforms)}},
    \qquad i=1,\ldots,\numMaterialParams,
\end{equation}
where $e^\bullet$ denotes the natural exponential function, which ensures strictly positive material parameters. This map is a differentiable bijection from $\mathbb R$ onto $(0,\infty)$, with differentiable inverse $z_i^{(\nfNumTransforms)}=\ln\kappa_i$. Therefore, the overall transformation $\nfTransform$ remains bijective.

The pushforward of $\materialParamsDensityNF$ through the deterministic parameter-to-response map $\parametersToStateMap(\materialParams;\loadingProgram)$ induces the response density
\begin{equation}
\label{eq:gsm_pushforward_response_distribution}
    \funcModelDensityNF
    =
    \int_{\mathbb R_{>0}^{\numMaterialParams}}
    \delta\!\left(
        \mathbf f-
        \parametersToStateMap(\materialParams;\loadingProgram)
    \right)
    \materialParamsDensityNF\,\mathrm d\materialParams,
\end{equation}
which, in turn, is parameterized in $\nfParams$. Here, $\delta$ denotes the Dirac delta. In the numerical implementation, samples from $\materialParamsDensityNF$ are propagated through $\parametersToStateMap(\materialParams;\loadingProgram)$ as defined in \cref{eq:inc_parameter_to_response_map_main}, thereby generating samples from $\funcModelDensityNF$ without evaluating the integral in \cref{eq:gsm_pushforward_response_distribution}. For test $T^{(\indTests)}$, $\funcModelDensityTest$ denotes the corresponding testwise induced response density and $\funcModel^{(\indTests)}\sim\funcModelDensityTest$ denotes induced response samples.\\

\noindent\textbf{Testwise Wasserstein-1 distance:} Before comparing the target and induced response densities for test $T^{(\indTests)}$, the corresponding response samples $\funcGP^{(\indTests)}$ and $\funcModel^{(\indTests)}$ are standardized coordinatewise. The same fixed standardization map is applied to both:
\begin{equation}
\label{eq:gsm_response_standardization_map}
    \left[
        \responseStandardization^{(\indTests)}(\bullet)
    \right]_{\indFuncPointsTesti}
    =
    \frac{
        [\bullet]_{\indFuncPointsTesti}
        -
        \mu_{\mathrm{GP},\indFuncPointsTesti}^{(\indTests)}
    }{
        \widehat{\sigma}_{\mathrm{GP},\indFuncPointsTesti}^{(\indTests)}
    },
    \qquad
    \indFuncPointsTesti=1,\ldots,\numFuncPointsTesti.
\end{equation}
Here, $\bullet\in\mathbb R^{\numFuncPointsTesti}$ is a placeholder and is replaced by either $\funcGP^{(\indTests)}$ or $\funcModel^{(\indTests)}$. $\mu_{\mathrm{GP},\indFuncPointsTesti}^{(\indTests)}$ and $\sigma_{\mathrm{GP},\indFuncPointsTesti}^{(\indTests)}$ are the coordinatewise mean and standard deviation of the target response samples $\funcGP^{(\indTests)}\sim\gpposteriordensitytestwise$, respectively. For numerical stability, the standard deviation is bounded below by
$\num{1e-12}$ in the stress units used in the implementation, giving
$\widehat{\sigma}_{\mathrm{GP},\indFuncPointsTesti}^{(\indTests)} = \operatorname{max}\{\sigma_{\mathrm{GP},\indFuncPointsTesti}^{(\indTests)}, \num{1e-12}\}$. Therefore, the standardized target and induced response samples are
\begin{equation}
    \tilde{\func}_{\mathrm{GP}}^{(\indTests)}
    =
    \responseStandardization^{(\indTests)}
    \left(
        \funcGP^{(\indTests)}
    \right),
    \qquad
    \tilde{\func}_{\mathrm{M}}^{(\indTests)}
    =
    \responseStandardization^{(\indTests)}
    \left(
       \funcModel^{(\indTests)}
    \right).
\end{equation}
The corresponding standardized testwise response densities are $\tilde p_{\mathrm{GP}}^{(\indTests)}=    (\responseStandardization^{(\indTests)})_{\sharp} p_{\mathrm{GP}}^{(\indTests)}$ and $\tilde p_{\mathrm M}^{(\indTests)}= (\responseStandardization^{(\indTests)})_{\sharp} p_{\mathrm M}^{(\indTests)}$. 

Further, the abstract distance $\mathfrak D$ in \cref{eq:gsm_distillation_variational_problem} is numerically realized as the arithmetic mean of the testwise Wasserstein-1 distances $\testewiseWDiscrepancy$ evaluated in the corresponding standardized response spaces, as follows
\begin{equation}
\label{eq:gsm_curvewise_law_discrepancy}
\begin{aligned}
    \mathfrak D\left(
        \left\{
            \left(
                \tilde p_{\mathrm M}^{(\indTests)},
                \tilde p_{\mathrm{GP}}^{(\indTests)}
            \right)
        \right\}_{\indTests\in\setTestIndices}
    \right)
    &:=
    \frac{1}{\numTests}
    \sum_{\indTests\in\setTestIndices}
    \testewiseWDiscrepancy\!\left(
        \tilde p_{\mathrm M}^{(\indTests)},
        \tilde p_{\mathrm{GP}}^{(\indTests)}
    \right).
\end{aligned}
\end{equation}
The standardization, as stated in \cref{eq:gsm_response_standardization_map}, places the response coordinates on comparable scales before the distances are evaluated. Since the induced response densities depend on the \ac{NF} parameters $\nfParams$, model distillation optimizes $\nfParamsOptimal$ by minimizing this averaged distance, as described next.

\begin{remark}
    $\testewiseWDiscrepancy$ compares the target and induced response densities separately for each test and is therefore not the Wasserstein-1 distance between the corresponding joint response densities over all tests. Analogous weighted combinations of Wasserstein distances between marginal distributions have been used in \cite{sambridge_geophysicalInversionOptimalTransport_2022}, while related information loss associated with marginalization is discussed in \cite{okazaki_commentGeophysicalInversion_2023}. The choice of the Wasserstein-1 distance, its Kantorovich-Rubinstein dual representation using 1-Lipschitz functions, and its suitability for model distillation are discussed in detail in \cite{ANTON2026118979}.\\
\end{remark}

\noindent\textbf{Solution approach of the model distillation problem:} Following \cite{ANTON2026118979}, we employ the dual form of the testwise Wasserstein-1 distance according to the Kantorovich-Rubinstein theorem, which reads
\begin{equation}
\label{eq:gsm_testwise_wasserstein_dual}
\begin{aligned}
    \testewiseWDiscrepancy\!\left(
        \tilde p_{\mathrm M}^{(\indTests)},
        \tilde p_{\mathrm{GP}}^{(\indTests)}
    \right)
    =
    \sup_{\left\lVert\phi^{(\indTests)}\right\rVert_{\mathrm L}\leq 1}
        &\mathbb{E}_{\tilde p_{\mathrm{GP}}^{(\indTests)}}
        \left[
            \phi^{(\indTests)}
            \left(\tilde{\func}_{\mathrm{GP}}^{(\indTests)}\right)
        \right]
        -
        \mathbb{E}_{\tilde p_{\mathrm M}^{(\indTests)}}
        \left[
            \phi^{(\indTests)}
            \left(\tilde{\func}_{\mathrm M}^{(\indTests)}\right)
        \right].
\end{aligned}
\end{equation}
For a density $p$ on $\mathbb R^{\numFuncPointsTesti}$, the expectation operator is defined as 
\begin{equation}
    \mathbb E_p[\phi(\mathbf f)] =
                                \int_{\mathbb R^{\numFuncPointsTesti}} \phi(\mathbf f)p(\mathbf f)\,\mathrm d\mathbf f. 
\end{equation}
The supremum in \cref{eq:gsm_testwise_wasserstein_dual} is taken over the Lipschitz-1 function $\phi^{(\indTests)}$. For a derivation of the above dual form of the Wasserstein-1 distance, the reader is referred to \cite{villani_optimalTransport_2009}. In order to optimize the \ac{NF} parameters $\nfParams$, we therefore consider the optimization problem
\begin{equation}
\label{eq:gsm_curvewise_wasserstein_objective}
\begin{aligned}
    \left(
        \nfParamsOptimal,
        \left\{
            \criticParams^{*(\indTests)}
        \right\}_{\indTests\in\setTestIndices}
    \right)
    &=
    \argmin_{\nfParams}
    \argmax_{
        \left\{
            \criticParams^{(\indTests)}
        \right\}_{\indTests\in\setTestIndices}
    }
    \frac{1}{\numTests}
    \sum_{\indTests\in\setTestIndices}
    \biggl(
        \mathbb{E}_{\tilde p_{\mathrm{GP}}^{(\indTests)}}
        \left[
            {\criticFunction}^{(\indTests)}
            \left(
                \tilde{\func}_{\mathrm{GP}}^{(\indTests)};
                \criticParams^{(\indTests)}
            \right)
        \right]
        -
        \mathbb{E}_{\tilde p_{\mathrm M}^{(\indTests)}}
        \left[
            {\criticFunction}^{(\indTests)}
            \left(
                \tilde{\func}_{\mathrm M}^{(\indTests)};
                \criticParams^{(\indTests)}
            \right)
        \right]
    \biggr),
\end{aligned}
\end{equation}
where ${\criticFunction}^{(\indTests)}(\bullet;\criticParams^{(\indTests)}): \mathbb{R}^{\numFuncPointsTesti} \rightarrow \mathbb{R}$ denotes a Lipschitz-1 continuous function (or in short critic)  associated with test $T^{(\indTests)}$ and implemented as a feedforward \ac{NN} parameterized in $\criticParams^{(\indTests)}$ \cite{goodfellow_GANs_2014,arjovsky_wassersteinGANs_2017}. The Lipschitz-1 continuity constraint is enforced by a gradient penalty as proposed by \cite{gulrajani_improvedWassersteinGANs_2017}.  The minimax problem in \cref{eq:gsm_curvewise_wasserstein_objective} is solved by alternating between the critic and \ac{NF} updates. With the \ac{NF} parameters fixed, the critic parameters are updated to maximize the testwise Wasserstein-1 estimates. Likewise, the \ac{NF} parameters are optimized to minimize the testwise Wasserstein-1 estimates while the critic parameters are kept fix. Therefore, the expectations $\mathbb{E}_\bullet$ are estimated by Monte Carlo sampling. At every critic and \ac{NF} update, a new batch of target response samples is drawn from each testwise \ac{GP} posterior in \cref{eq:gsm_testwise_gp_posterior}. Likewise, new induced response samples are generated for every critic and \ac{NF} update by propagating samples from $\materialParamsDensityNF$ through the deterministic parameter-to-response map $\parametersToStateMap$. Furthermore, we use the spectral norm \cite{miyato_spectralNorm_2018} for the hidden layers of the critic \ac{NN}, as we observed that it accelerates convergence and stabilizes the training dynamics.

\begin{remark}
Compared to the hyperelastic dataset considered in \cite{ANTON2026118979}, the mechanical tests considered here form a larger dataset. A single critic acting on $\mathbb{R}^{\numFuncPoints}$ would consequently have a high-dimensional input and require a substantially larger dense network. We therefore use a divide-and-conquer strategy, employing one critic for each test to keep the critic input dimension and the number of trainable parameters $\criticParams$ manageable. The prefactor $1/\numTests$ assigns equal weight to each test. The optimization schedule, batch size, gradient penalty coefficient, and remaining numerical settings are reported in \cref{tab:appendix_hyperparameters_distillation}.
\end{remark}

\subsection{Sensitivity analysis and model reduction}
\label{subsec:model_distillation_sobol}

We analyze the sensitivity of the output density of the parameter-to-response map $\parametersToStateMap$ with respect to the inferred material parameter \ac{PDF}  $\materialParamsDensityNFoptimized$  for the loading protocol $\loadingProgram$. Averaged total-order Sobol' indices \cite{sobol_globalSensitivityIndices_2001} identify parameters with negligible influence on the output density of $\parametersToStateMap$. These results are combined with the mechanically admissible reduction rules to define the reduced constitutive model and its material parameter vector $\reducedMaterialParams$.

The sensitivity analysis domain is the hyperrectangle formed by the centered empirical marginal intervals $[Q_{0.1}(\kappa_i),Q_{0.9}(\kappa_i)]$ of the optimized \ac{NF}. Each interval contains the centered \SI{80}{\percent} of the corresponding marginal density, with \SI{10}{\percent} of its probability mass below the lower bound and \SI{10}{\percent} above the upper bound. This choice limits the influence of sparsely sampled tails. Saltelli sampling \cite{saltelli_sensitivityAnalysis_2010} is used to generate samples from the hyperrectangle parameter domain.

The quantities of interest are the scalar entries $\left[\func^{(\indTests)}\right]_{\indFuncPointsTesti}$ of the testwise response vectors defined in \cref{eq:inc_response_block_vector_main}. For parameter $\kappa_i$, the corresponding total-order Sobol' index is
\begin{equation}
\label{eq:gsm_total_sobol_index}
\totalSobolIndex^{(\indTests,\indFuncPointsTesti)}(\kappa_i)
=
1-
\frac{
    \mathbb{V}_{\materialParams_{\sim i}}
    \left(
        \mathbb{E}_{\kappa_i}
        \left[
            \left.
            \left[
                \func^{(\indTests)}
                \left(
                    \materialParams;
                    \loadingProgram^{(\indTests)}
                \right)
            \right]_{\indFuncPointsTesti}
            \,\right|\,
            \materialParams_{\sim i}
        \right]
    \right)
}{
    \mathbb{V}
    \left(
        \left[
            \func^{(\indTests)}
            \left(
                \materialParams;
                \loadingProgram^{(\indTests)}
            \right)
        \right]_{\indFuncPointsTesti}
    \right)
}.
\end{equation}
Here, $\materialParams_{\sim i}$ contains all material parameters except $\kappa_i$.

A global sensitivity measure should not depend on the measurement grid resolution. The point-wise indices are therefore first averaged over the physical duration of each test and subsequently averaged equally over all tests,
\begin{equation}
\label{eq:gsm_averaged_total_sobol_index}
    \totalSobolIndexAveraged^{\,t}(\kappa_i)
    =
    \frac{1}{\numTests}
    \sum_{\indTests\in\setTestIndices}
    \frac{1}{
        t_{\mathrm{f}}^{(\indTests)}-t_0^{(\indTests)}
    }
    \int_{t_0^{(\indTests)}}^{t_{\mathrm{f}}^{(\indTests)}}
    \totalSobolIndex^{(\indTests,t)}(\kappa_i)
    \,\mathrm{d}t.
\end{equation}
The time integral is evaluated by trapezoidal rule on the physical measurement grid of each test introduced in \cref{eq:measurement_from_integration_grid_map_main}. At measurement coordinates with zero variance, such as at time step $t_0^{(\indTests)}$, the Sobol' indices are undefined. The resulting non-finite values are assigned zero before time integration. Equal weighting gives every mechanical test the same influence on the sensitivity analysis result.  The stress response is considered sensitive with respect to the parameter under consideration if
\begin{equation}
    \totalSobolIndexAveraged^{\,t}(\kappa_i)
    \geq
    \tau_{\mathrm S},
\end{equation}
with $\tau_{\mathrm S}=\num{0.002}$ in the reported numerical studies. This value is a problem specific choice rather than a universal criterion. The threshold should be selected according to the loading protocol, parameter ranges, the averaging of the Sobol' indices over the measurement grid and mechanical tests, and the desired balance between model reduction and the ability of the reduced model to reproduce the target response density and its uncertainty.

\begin{remark}
    For the model library considered here, when different mechanisms compensate for one another, sensitivity analysis alone does not identify a unique reduction.  The limitations of Sobol' sensitivity analysis at the parameter level are further examined in \ref{sec:appendix_mechanism_indistinguishability}. All sensitivity results reported in this work are interpreted together with the mechanically admissible reduction rules discussed in \cref{subsec:gsm_mechanism_identifiability} and  \ref{sec:appendix_admissible_reduction_rules}.
\end{remark}

\subsection{Recalibration}
\label{subsec:recalibration}
After model reduction, the model distillation in step~(ii) is repeated using the reduced constitutive model and the corresponding material parameters in $\reducedMaterialParams$. We refer to this second model distillation as recalibration. The deterministic parameter-to-response map in \cref{eq:inc_parameter_to_response_map_main} and the Wasserstein-1 minimization problem in \cref{eq:gsm_curvewise_wasserstein_objective} retain the same form, with $\materialParams$ replaced by $\reducedMaterialParams$. A new \ac{NF}, parameterized by $\reducedNFParams$, is defined on the reduced parameter space. After optimization, the final joint density of the retained material parameters is
\begin{equation}
\label{eq:gsm_reduced_parameter_density}
    \reducedMaterialParams
    \sim
    \reducedMaterialParamsDensityNFOptimized.
\end{equation}

\section{Synthetic data generation}
\label{sec:data}

For each mechanical test $T^{(\indTests)}$, the data required for statistical inference consist of the strain tensors and scalar stress observations at the measurement times defined in \cref{eq:measurement_from_integration_grid_map_main}. These quantities are collected in the testwise dataset
\begin{equation}
\label{eq:dataset_definition}
    \dataSet^{(\indTests)}
    =
    \left(
        \left[\strainTensor^{(\indTests)}\left(t_{\indFuncPointsTesti}^{(\indTests)}\right)\right]_{\indFuncPointsTesti=1}^{\numFuncPointsTesti},
        \bm t^{(\indTests)},
        \observedDataVectorTest
    \right),
\end{equation}
where, $\bm t^{(\indTests)}\in\mathbb{R}^{\numFuncPointsTesti}$ contains the measurement times $t_{\indFuncPointsTesti}^{(\indTests)}$, and $\left[\strainTensor^{(\indTests)}\left(t_{\indFuncPointsTesti}^{(\indTests)}\right)\right]_{\indFuncPointsTesti=1}^{\numFuncPointsTesti}$ collects the strain tensors at these times. The vector $\observedDataVectorTest\in\mathbb R^{\numFuncPointsTesti}$ contains the measured stresses at the $\numFuncPointsTesti$ measurement grid points. The measured scalar stress vectors $\observedDataVectorTest$ are assembled in the same test order as the model-predicted responses in \cref{eq:inc_parameter_to_response_map_main}. This gives the observed response vector $\mathbf d_{\mathrm f}\in\mathbb{R}^{\numFuncPoints}$. The observed and model-predicted response vectors thus represent the same stress quantities at the same measurement times.

To assess the proposed statistical model discovery framework under controlled conditions, we generate synthetic datasets according to \cref{eq:dataset_definition}. The following subsections describe the benchmark material models, the mechanical test program, and the generation and selection of the synthetic stress observations.

\subsection{Benchmark material models}
\label{subsec:data_benchmark_models}

We consider five incompressible benchmark models: E (elastic), VE (viscoelastic), VEEP (viscoelastic-elastoplastic), EVP (elastic-viscoplastic), and VEVP (viscoelastic-viscoplastic). The reference material parameter values used to generate the synthetic data for these five benchmarks are reported in \cref{tab:results_true_parameters}. A separate dataset $\dataSet$ is generated for each benchmark. 

\begin{table}[!b]
    \centering
    \caption{
        Material parameter values used to generate the synthetic stress histories for the five benchmark models. The parameters $\shearModulus$, $\maxwellShearModulus$, $\yieldStress$, $\isoHardeningModulus$, and $\kinHardeningModulus$ are given in $\si{\kilo\newton\per\square\milli\metre}$, $\maxwellRelaxationTime$ in $\si{\second}$, and $\vpViscosity$ in $\si{\kilo\newton\second\per\square\milli\metre}$. A dash indicates that the corresponding constitutive mechanism is absent from the benchmark.
    }
    \label{tab:results_true_parameters}
    \small
    \begin{tabular}{lccccccc}
        \toprule
        Class
        & $\shearModulus$
        & $\maxwellShearModulus$
        & $\maxwellRelaxationTime$
        & $\yieldStress$
        & $\isoHardeningModulus$
        & $\kinHardeningModulus$
        & $\vpViscosity$ \\
        \midrule
        E
        & \num{0.70}
        & -
        & -
        & -
        & -
        & -
        & - \\

        VE
        & \num{0.70}
        & \num{0.28}
        & \num{80}
        & -
        & -
        & -
        & - \\

        VEEP
        & \num{0.70}
        & \num{0.28}
        & \num{80}
        & \num{0.035}
        & \num{0.10}
        & -
        & - \\

        EVP
        & \num{0.70}
        & -
        & -
        & \num{0.035}
        & -
        & \num{0.16}
        & \num{0.30} \\

        VEVP
        & \num{0.70}
        & \num{0.28}
        & \num{80}
        & \num{0.035}
        & \num{0.10}
        & \num{0.16}
        & \num{0.30} \\
        \bottomrule
    \end{tabular}
\end{table}

\begin{table}[!htb]
\centering
\caption{Loading modes, pressure conditions, and scalar stress extraction maps.}
\label{tab:inc_loading_operators_main}
\small
\renewcommand{\arraystretch}{1.15}
\begin{tabularx}{\textwidth}{
>{\centering\arraybackslash}m{0.15\textwidth}
>{\centering\arraybackslash}m{0.20\textwidth}
>{\centering\arraybackslash}m{0.22\textwidth}
>{\centering\arraybackslash}m{0.22\textwidth}
}
\toprule
\shortstack[c]{Loading mode\\$\loadingMode$}
& \shortstack[c]{Strain tensor map\\$\strainTensor_{\loadingMode}(a)$}
& \shortstack[c]{Pressure condition\\$\closureOperator_{\loadingMode}(\stressTensor)$}
& \shortstack[c]{Stress quantity extraction map\\$\stressExtractionMap(\stressTensor)$}
\\
\midrule
\acs{UT}
&
$\begin{bmatrix}
a & 0 & 0\\
0 & -a/2 & 0\\
0 & 0 & -a/2
\end{bmatrix}$
&
$\closureOperator_{\mathrm{UT}}(\stressTensor)=\sigma_{yy}=0$

$\left(\sigma_{zz}=\sigma_{yy}\text{ by symmetry}\right)$
&
$\stressExtractionMapSpecific{UT}(\stressTensor)=\sigma_{xx}$
\\
\addlinespace
\acs{PS}
&
$\begin{bmatrix}
a & 0 & 0\\
0 & -a & 0\\
0 & 0 & 0
\end{bmatrix}$
&
$\closureOperator_{\mathrm{PS}}(\stressTensor)=\sigma_{zz}=0$
&
$\stressExtractionMapSpecific{PS}(\stressTensor)
=\sigma_{xx}-\sigma_{yy}$
\\
\bottomrule
\end{tabularx}
\end{table}

\subsection{Mechanical test program}
\label{subsec:data_loading_program}

A single loading protocol generally does not separate the signatures of equilibrium stiffness, viscous relaxation, yielding, hardening, directional memory, and rate dependence. We therefore consider $\numTests = 9$ different mechanical tests, $T^{(1)}$--$T^{(9)}$, under strain control to generate the synthetic data. The same prescribed loading is applied to all five benchmark material models. Each test employs either \acf{UT} or \acf{PS}. The corresponding strain maps, pressure conditions, and scalar stress extraction maps are given in \cref{tab:inc_loading_operators_main}.

The qualitative loading histories and their primary mechanical roles are summarized in \cref{tab:loading_program_overview_main}. The complete amplitudes and segment durations are reported in \ref{sec:appendix_inc_strain_loading_program}, and the prescribed strain histories are shown in \cref{fig:appendix_inc_strain_loading_program}.

\begin{table}[!b]
\centering
\caption{The nine mechanical tests $T^{(1)}$--$T^{(9)}$
used jointly to generate the synthetic scalar stress histories.}
\label{tab:loading_program_overview_main}
\small
\renewcommand{\arraystretch}{1.3}
\begin{tabularx}{\textwidth}{
l
l
>{\raggedright\arraybackslash}p{0.20\textwidth}
>{\raggedright\arraybackslash}X
>{\raggedright\arraybackslash}X
}
\toprule
Test & Mode & Stress quantity & Prescribed history
& Primary mechanical information \\
\midrule
$T^{(1)}$
&
\acs{PS}
&
$\sigma_{xx}-\sigma_{yy}$
&
small-amplitude loading-unloading blocks
&
small-strain deviatoric stiffness
\\

$T^{(2)}$
&
\acs{PS}
&
$\sigma_{xx}-\sigma_{yy}$
&
subyield ramps, holds, unloading, and recovery
&
Maxwell shear modulus and relaxation time
\\

$T^{(3)}$
&
\acs{UT}
&
$\sigma_{xx}$
&
monotone loading blocks extending beyond yield
&
yield onset and isotropic hardening
\\

$T^{(4)}$
&
\acs{PS}
&
$\sigma_{xx}-\sigma_{yy}$
&
cyclic loading with repeated reversals
&
directional memory and kinematic hardening
\\

$T^{(5)}$--$T^{(9)}$
&
\acs{UT}
&
$\sigma_{xx}$
&
five independent ramp and hold tests that reach the same maximum strain at different loading rates; each test starts from the undeformed state
&
viscoplastic rate dependence
\\
\bottomrule
\end{tabularx}
\end{table}

Tests $T^{(1)}$--$T^{(4)}$ are designed to probe distinct constitutive mechanisms, whereas $T^{(5)}$--$T^{(9)}$ form a five-member rate test family. All tests start from the undeformed, stress-free reference state defined in \cref{eq:initial_internal_state_main}. Consequently, no material history is transferred between tests.

Test $T^{(1)}$ probes the response close to the undeformed state and primarily constrains the small-strain deviatoric stiffness. Test $T^{(2)}$ remains below yield and includes holding and recovery segments to characterize the amplitude and time scale of viscous relaxation. Test $T^{(3)}$ crosses the yield threshold through successive monotone loading blocks and probes yield onset and isotropic hardening. Test $T^{(4)}$ contains repeated reversals to probe directional memory associated with kinematic hardening. Tests $T^{(5)}$--$T^{(9)}$ reach the same maximum strain at different loading rates, allowing rate-dependent responses to be compared over the same strain range.

These tests are designed to activate the different constitutive mechanisms in the model library, but do not guarantee unique identification of individual material parameters. We assume that applying them together provides an informative loading program for distinguishing their effects on the stress response.

\subsection{Synthetic stress response histories and measurement grid selection}
\label{subsec:data_synthetic_observations}

For each benchmark, let $\materialParams^{\star}$ denote the corresponding reference material parameter vector from \cref{tab:results_true_parameters}. The noise-free scalar stress histories are computed using \cref{eq:cauchy_stress_update,eq:inc_response_sampling_main} under the prescribed loading. The integration grids in \cref{eq:integration_grid_main} are chosen to resolve the constitutive evolution. Finer time increments are used during changing-strain segments than during holds. For each test $T^{(\indTests)}$, the resulting noise-free scalar stress vector on the integration grid is denoted by $\referenceIntegrationResponseVectorTest$.

Synthetic observation noise is added to the scalar stress histories before measurement-grid selection. The noisy scalar stress vector on the integration grid is
\begin{equation}
\label{eq:gp_error_model_integration}
    \noisyIntegrationResponseVectorTest
    =
    \referenceIntegrationResponseVectorTest
    +
    \bm{\epsilon}_{\mathrm{int}}^{(\indTests)},
    \qquad
    \bm{\epsilon}_{\mathrm{int}}^{(\indTests)}
    \sim
    \gp
    \left(
        \vec{0},
        \bm{\Sigma}_{\epsilon,\mathrm{int}}^{(\indTests)}
    \right),
\end{equation}
where the integration grid noise covariance is
\begin{equation}
\label{eq:gp_error_model_covariance_integration}
\begin{aligned}
    \bm{\Sigma}_{\epsilon,\mathrm{int}}^{(\indTests)}
    &=
    \operatorname{diag}
    \left(
        \left(\sigma_{\mathrm{int},0}^{(\indTests)}\right)^2,
        \ldots,
        \left(\sigma_{\mathrm{int},N^{(\indTests)}}^{(\indTests)}\right)^2
    \right),
    \\
    \sigma_{\mathrm{int},n}^{(\indTests)}
    &=
    \max
    \left\{
        \relativeErrorStddev
        \left|
            \left[\referenceIntegrationResponseVectorTest\right]_n
        \right|,
        \minErrorStddev
        s_{f,\mathrm{int}}^{(\indTests)}
    \right\},
    \\
    s_{f,\mathrm{int}}^{(\indTests)}
    &=
    \max_{n=0,\ldots,N^{(\indTests)}}
    \left|
        \left[\referenceIntegrationResponseVectorTest\right]_n
    \right|.
\end{aligned}
\end{equation}
Here, $\relativeErrorStddev$ controls the point-wise relative standard deviation, and $\minErrorStddev$ defines a testwise relative floor. Their numerical values are reported in \ref{sec:appendix_hyperparameters}.

In this study, the measurement grid is considered as a subset of the integration grid based on the noisy scalar stress histories in \cref{eq:gp_error_model_integration}. Measurement times are selected more densely where the stress changes rapidly to capture the relevant constitutive response. Fewer points are retained in slowly varying regions to reduce redundancy and computational cost. The grid map $\measurementGridSelectionOperator$ in \cref{eq:gsm_measurement_grid_mapping} is therefore represented by a binary selection matrix,
\begin{equation}
\label{eq:gsm_measurement_grid_selection}
    \measurementGridSelectionOperator^{(\indTests)}
    \in
    \{0,1\}^{\numFuncPointsTesti\times(N^{(\indTests)}+1)}.
\end{equation}
Each row contains exactly one entry equal to one, and each column at most one. The rows follow the chronological order of the selected integration times. Using the binary selection matrix \cref{eq:gsm_measurement_grid_selection}, the measured scalar stress vector 
is obtained as 
\begin{equation}
\label{eq:integration_response_gp_partition_flow}
    \observedDataVectorTest
    =
    \measurementGridSelectionOperator^{(\indTests)}
    \noisyIntegrationResponseVectorTest
    \in
    \mathbb{R}^{\numFuncPointsTesti}. 
\end{equation}
Together with the selected measurement times and noisy scalar stresses, it forms the synthetic dataset \eqref{eq:dataset_definition} for each test.  The measurement error covariance used for statistical inference is obtained by restricting the integration grid covariance to the selected measurement times, 
\begin{equation}
\label{eq:gp_error_model_covariance}
    \errorCovariance^{(\indTests)}
    =
    \measurementGridSelectionOperator^{(\indTests)}
    \bm{\Sigma}_{\epsilon,\mathrm{int}}^{(\indTests)}
    \left(
        \measurementGridSelectionOperator^{(\indTests)}
    \right)^{\mathsf T}.
\end{equation}

\section{Numerical results}
\label{sec:results}

This section applies the model discovery workflow to the five synthetic benchmarks listed in \cref{tab:results_true_parameters}. For each benchmark, the synthetic dataset is generated using the corresponding reference material parameter vector reported in \cref{tab:results_true_parameters}, while model discovery starts from the complete model library defined in \cref{eq:inc_parameter_vector_main}. The VEVP and VEEP benchmarks first present cases in which the sensitivity results directly determine the reduced constitutive model. The E, VE, and EVP benchmarks then present cases in which the sensitivity results must be combined with the reduction rules.

To assess the robustness of the framework across the benchmark cases, the complete workflow is repeated with independently specified random seeds for observation noise, \ac{GP} training and posterior sampling, and \ac{NF} training, while keeping the reference material parameters and loading program fixed. The results and corresponding random seed configurations of all repeated runs are reported in \ref{sec:appendix_repeated_uq_validation}. In the following section, one run per benchmark is selected from these documented repetitions for detailed presentation and is referred to as the representative run.

For each reported result, the \ac{RMSE} and \ac{R2} compare the noise-free reference stress vector $\referenceResponseVectorTest$ with the mean stress response obtained by propagating the inferred material parameter density through the constitutive model. The definitions of the evaluation metrics are provided in \ref{sec:appendix_parameter_uq_diagnostics}. For each benchmark, the response uncertainty of the final result is assessed using centered \SI{95}{\percent} intervals on the complete measurement grid. The quantities $\coverageFor{\mathrm{GP}}$ and $\coverageFor{\mathrm{NF}}$ denote the percentage of measurement grid coordinates at which the noise-free reference stress lies within the corresponding centered \SI{95}{\percent} marginal interval obtained from the \ac{GP} posterior and the mechanically induced response density, respectively. A coverage of \SI{95}{\percent} therefore means that \SI{95}{\percent} of the reference stress values are contained in the corresponding point-wise intervals. The formal definition is provided in \ref{sec:appendix_parameter_uq_diagnostics}.

\subsection{VEVP and VEEP benchmark}
\label{subsec:results_vevp_calibration}

\begin{figure}[!b]
    \centering
    \begin{subfigure}{0.75\textwidth}
        \centering
        \includegraphics[width=\textwidth]
            {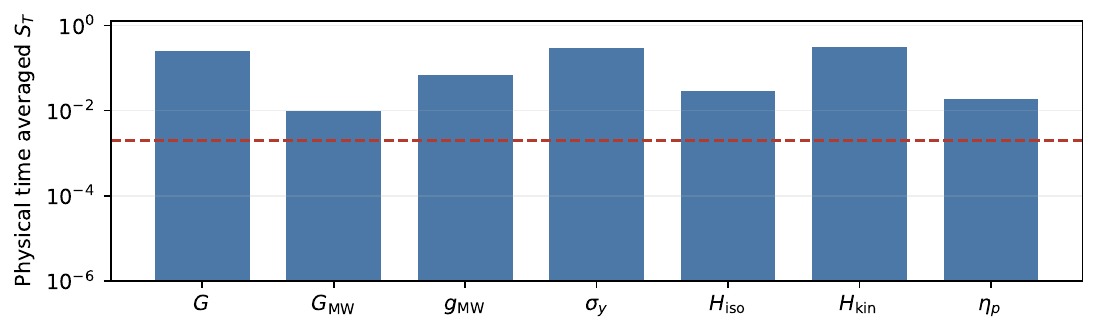}
        \caption{VEVP benchmark.}
        \label{fig:results_sobol_vevp}
    \end{subfigure}
    \medskip
    \begin{subfigure}{0.75\textwidth}
        \centering
        \includegraphics[width=\textwidth]
            {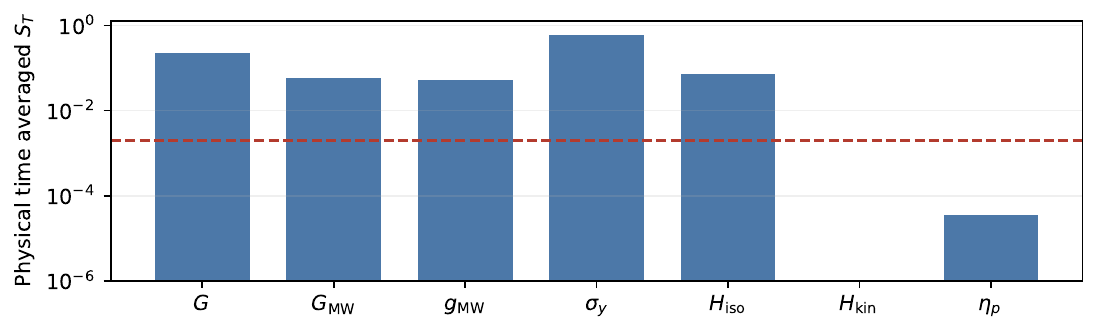}
        \caption{VEEP benchmark.}
        \label{fig:results_sobol_veep}
    \end{subfigure}
    \caption{Physical time averaged total-order Sobol' indices for the \textbf{VEVP and VEEP benchmarks}. The blue bars show the parameter sensitivities, and the dashed red line marks the sensitivity analysis threshold $\tau_{\mathrm S}=\num{0.002}$. The logarithmic ordinate displays sensitivities over several orders of magnitude, with values below $10^{-6}$ shown at the plotting floor.}
    \label{fig:results_sobol_vevp_veep}
\end{figure}

\begin{figure}[!htbp]
    \centering
    \includegraphics[width=0.90\textwidth]
        {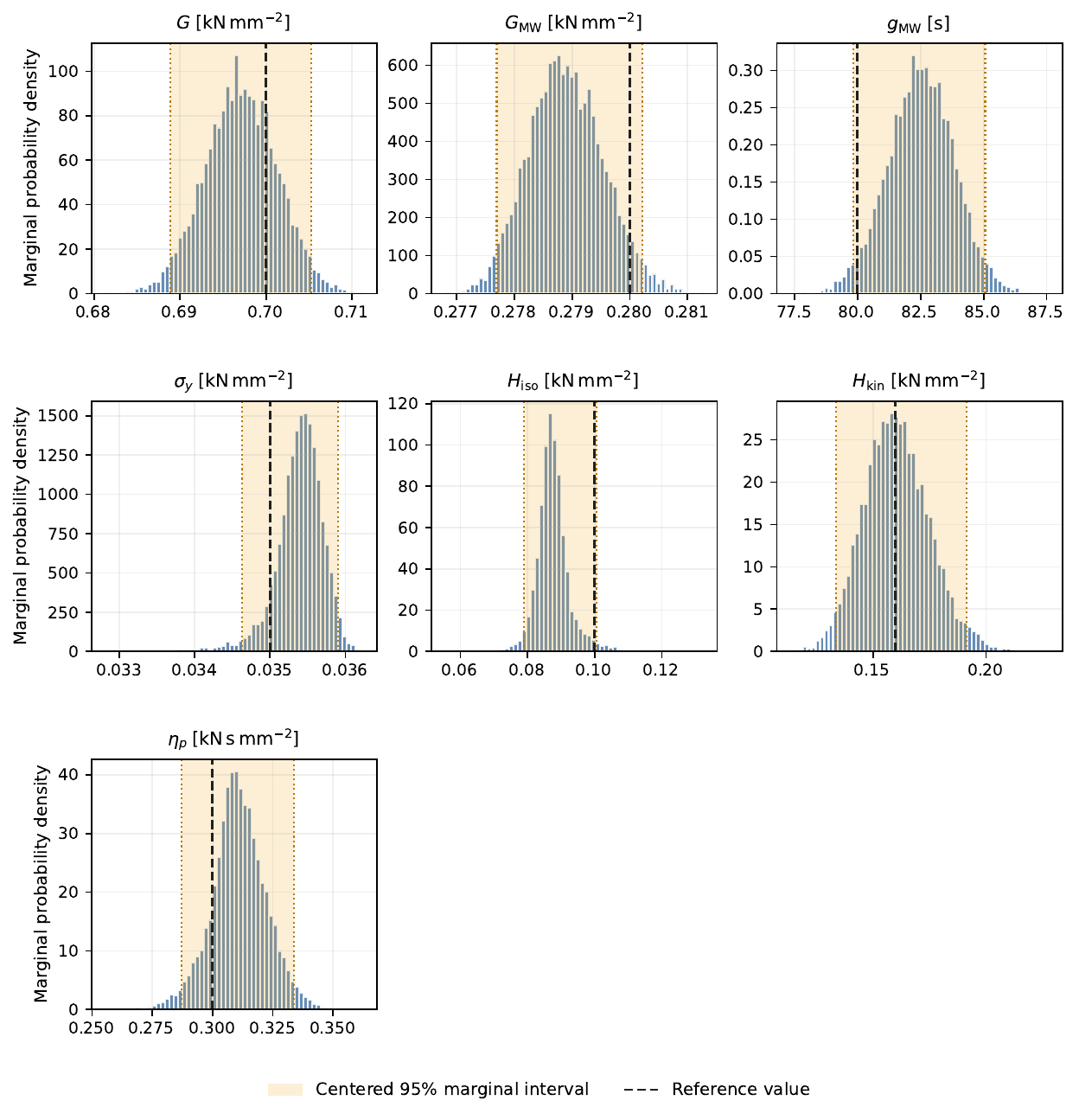}
    \caption{\textbf{VEVP benchmark:} Marginal probability densities obtained from samples of the inferred material parameter density after model discovery. The shaded regions indicate centered \SI{95}{\percent} marginal intervals, and the dashed black lines mark the reference values from
    \cref{tab:results_true_parameters}.}
    \label{fig:results_vevp_parameters}
\end{figure}

\noindent\textbf{VEVP benchmark:} For the VEVP benchmark, all seven material parameters have averaged total-order Sobol' indices above the prescribed sensitivity threshold $\tau_{\mathrm S}=\num{0.002}$, as shown in \cref{fig:results_sobol_vevp}. The sensitivity analysis therefore retains the complete model library, which defines the VEVP class. Therefore, recalibration is not required. The marginal probability densities of the identified joint material parameter density are shown in \cref{fig:results_vevp_parameters}.\\

\begin{table}[!p]
\centering
\caption{Representative runs of the model discovery workflow. For the VEVP benchmark, the complete model library is retained. For the remaining benchmarks, the rows labeled 'Initial' report the results obtained using the complete model library before constitutive model reduction, whereas the rows labeled 'Reduced' report the results after reduction and recalibration. For VEEP, the sensitivity analysis directly identifies the reduced class. For E, VE, and EVP, the sensitivity results must additionally be combined with the reduction rules. The \ac{RMSE} values have units of $\si{\kilo\newton\per\square\milli\metre}$ and \ac{R2} is unitless. Response coverage on the complete measurement grid is reported only for the final result of each benchmark in the order $\coverageFor{\mathrm{GP}}/\coverageFor{\mathrm{NF}}$, following \cref{eq:appendix_response_coverage}.}
\label{tab:results_evidence_summary}
\scriptsize
\setlength{\tabcolsep}{4pt}
\renewcommand{\arraystretch}{1.16}
\begin{tabularx}{\textwidth}{
>{\raggedright\arraybackslash}p{0.12\textwidth}
>{\raggedright\arraybackslash}p{0.14\textwidth}
>{\raggedright\arraybackslash}p{0.27\textwidth}
>{\centering\arraybackslash}p{0.11\textwidth}
>{\centering\arraybackslash}p{0.10\textwidth}
>{\centering\arraybackslash}p{0.13\textwidth}
}
\toprule
Benchmark
& Inference stage
& Material parameter vector
& \ac{RMSE}
& \ac{R2}
& \shortstack{$\coverageFor{\mathrm{GP}}$/\\$\coverageFor{\mathrm{NF}}$ (\%)} \\
\midrule
VEVP
& Initial
& $[\shearModulus,\maxwellShearModulus,\maxwellRelaxationTime,\yieldStress,
   \isoHardeningModulus,\kinHardeningModulus,\vpViscosity]\transpose$
& \num{3.306e-4}
& \num{0.9998}
& \num{91.3}/\num{88.1} \\
\addlinespace
\multirow{2}{*}{E}
& Initial
& $[\shearModulus,\maxwellShearModulus,\maxwellRelaxationTime,\yieldStress,    \isoHardeningModulus,\kinHardeningModulus,\vpViscosity]\transpose$
& \num{2.529e-4}
& \num{0.9999}
& - \\
& Reduced
& $[\shearModulus]\transpose$
& \num{1.605e-4}
& \num{0.9999}
& \num{96.1}/\num{100.0} \\
\addlinespace
\multirow{2}{*}{VE}
& Initial
& $[\shearModulus,\maxwellShearModulus,\maxwellRelaxationTime,\yieldStress,    \isoHardeningModulus,\kinHardeningModulus,\vpViscosity]\transpose$
& \num{3.673e-4}
& \num{0.9999}
& - \\
& Reduced
& $[\shearModulus,\maxwellShearModulus,\maxwellRelaxationTime]\transpose$
& \num{4.125e-4}
& \num{0.9998}
& \num{93.7}/\num{89.0} \\
\addlinespace
\multirow{2}{*}{VEEP}
& Initial
& $[\shearModulus,\maxwellShearModulus,\maxwellRelaxationTime,\yieldStress,    \isoHardeningModulus,\kinHardeningModulus,\vpViscosity]\transpose$
& \num{2.727e-4}
& \num{0.9998}
& - \\
& Reduced
& $[\shearModulus,\maxwellShearModulus,\maxwellRelaxationTime,\yieldStress,
   \isoHardeningModulus]\transpose$
& \num{2.585e-4}
& \num{0.9998}
& \num{94.3}/\num{85.0} \\
\addlinespace
\multirow{2}{*}{EVP}
& Initial
& $[\shearModulus,\maxwellShearModulus,\maxwellRelaxationTime,\yieldStress,    \isoHardeningModulus,\kinHardeningModulus,\vpViscosity]\transpose$
& \num{3.450e-4}
& \num{0.9997}
& - \\
& Reduced
& $[\shearModulus,\yieldStress,
   \kinHardeningModulus,\vpViscosity]\transpose$
& \num{3.443e-4}
& \num{0.9997}
& \num{93.9}/\num{91.0} \\
\bottomrule
\end{tabularx}
\end{table}

\begin{figure}[t]
    \centering
    \includegraphics[width=0.90\textwidth]
        {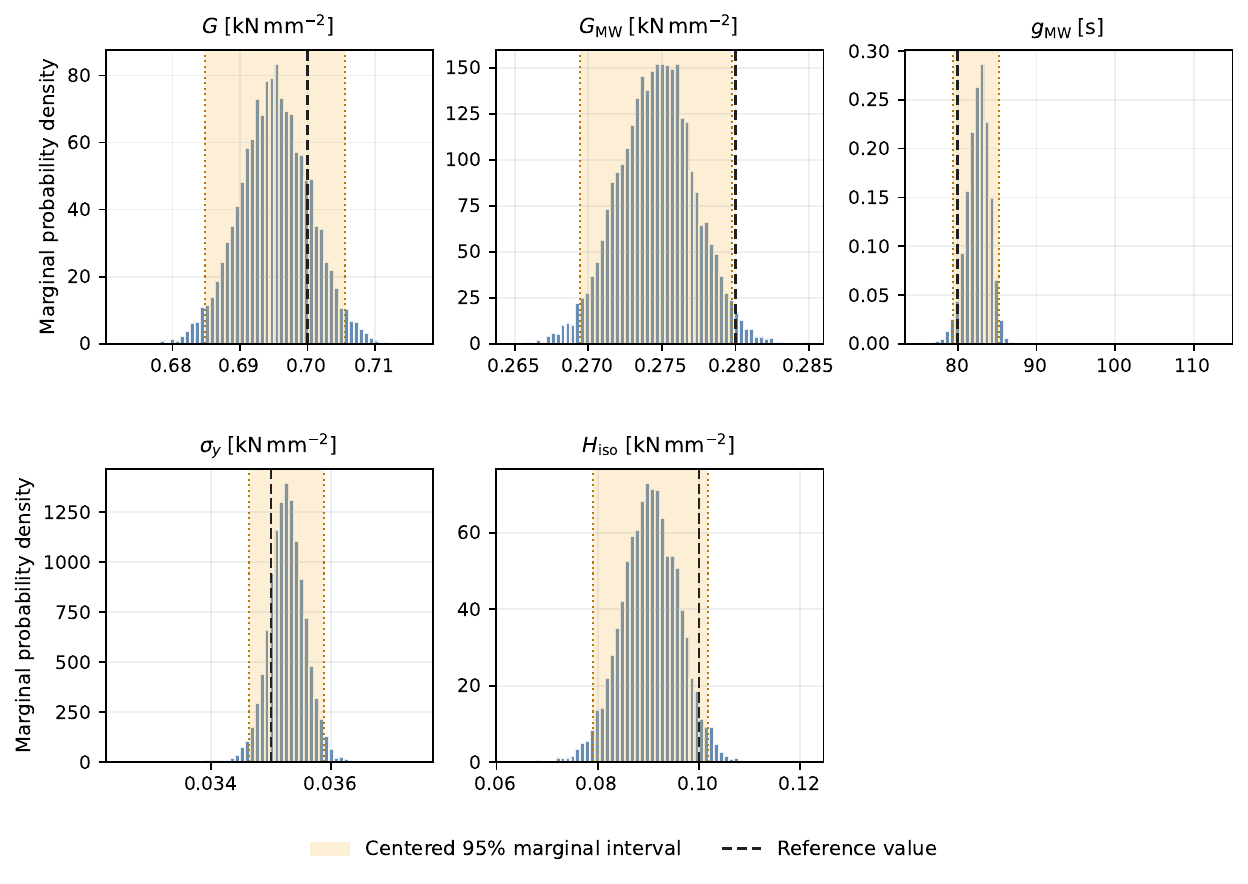}
    \caption{\textbf{VEEP benchmark:} Marginal probability densities obtained from samples of the inferred material parameter density after model discovery and recalibration. The shaded regions indicate centered \SI{95}{\percent} marginal intervals, and the dashed black lines mark the reference values.}
    \label{fig:results_veep_discovered_parameters}
\end{figure}

\noindent\textbf{VEEP benchmark:} For the VEEP benchmark, the averaged total-order Sobol' indices of $\kinHardeningModulus$ and $\vpViscosity$ lie below the sensitivity analysis threshold, whereas those of the other five parameters remain above it, as shown in \cref{fig:results_sobol_veep}. The retained material parameter vector \([\shearModulus,\maxwellShearModulus,\maxwellRelaxationTime,\yieldStress,\isoHardeningModulus]^{\mathsf T}\) defines the VEEP class. After recalibration in the reduced parameter space, the \ac{NF} represents the joint density of the five retained material parameters. Their marginal probability densities are shown in \cref{fig:results_veep_discovered_parameters}.\\ 

\noindent For the VEVP and VEEP benchmarks, no identifiability issues were encountered. Propagating the inferred material parameter densities through the reduced constitutive models gives the corresponding induced response density. Its response coverage and mean-response metrics are reported in \cref{tab:results_evidence_summary}, while the validation of the quantified response uncertainty is presented in \ref{sec:appendix_repeated_uq_validation}.

\subsection{EVP, VE, and E benchmarks}
\label{subsec:results_compensation}

The remaining benchmarks show the compensation between different mechanisms in the model library. A mechanism that is absent from the benchmark model may still receive a nonzero Sobol' index if it can compensate for another mechanism over the available loading protocols. A nonzero sensitivity therefore shows that a parameter influences the optimized model, but it does not by itself prove that the associated mechanism is uniquely required by the data. The constitutive origins of these indistinguishabilities are analyzed in \ref{sec:appendix_mechanism_indistinguishability}, while their translation into mechanically admissible reduced models is summarized in \ref{sec:appendix_admissible_reduction_rules}.\\

\begin{figure}[!htbp]
    \centering
    \includegraphics[width=0.85\textwidth]
        {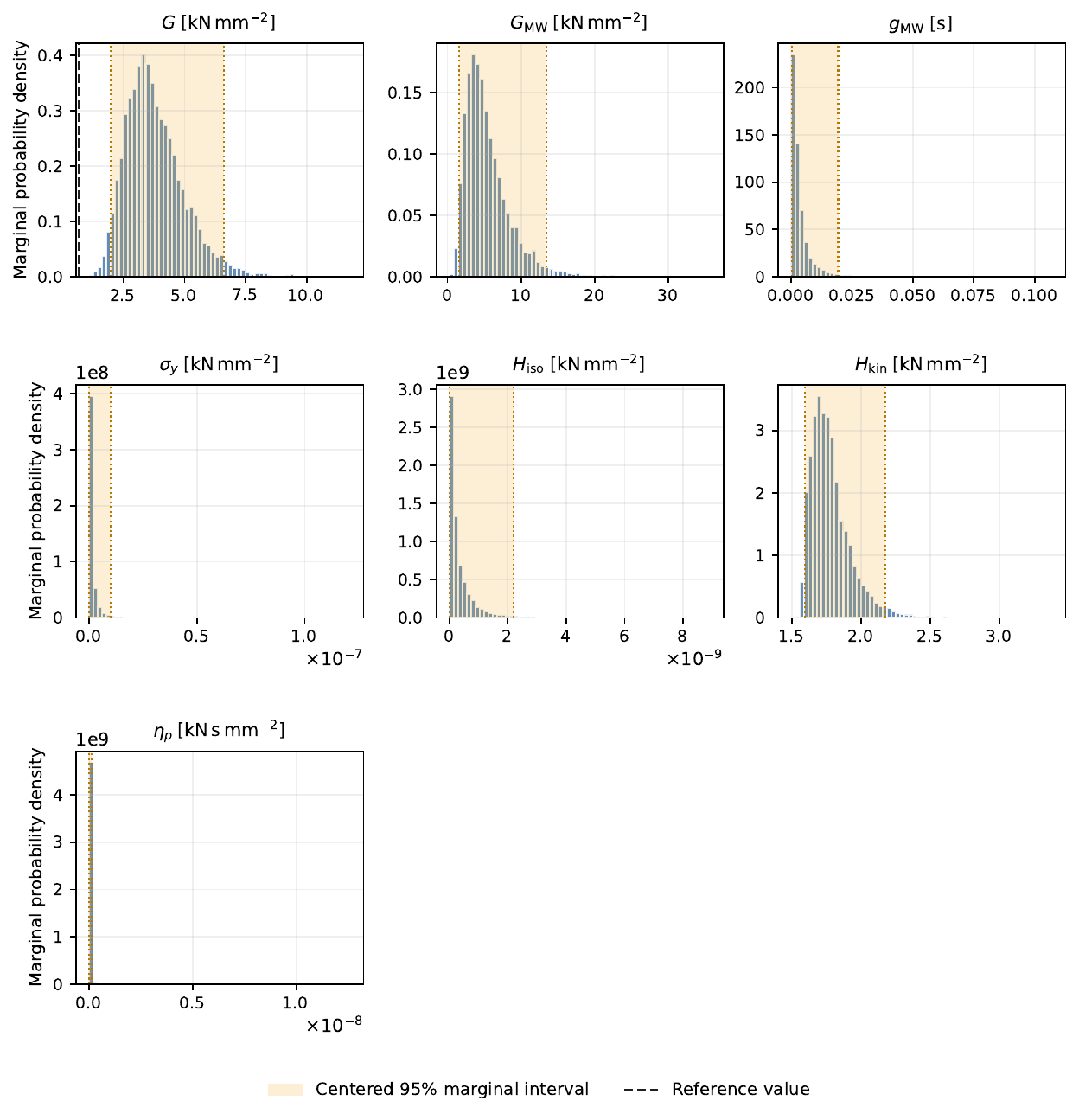}
    \caption{\textbf{E benchmark:} Marginal probability densities obtained from samples of the material parameter density inferred by fitting the model library to the E benchmark. The reference value of the equilibrium modulus lies far in the tail of the inferred marginal density and the Maxwell modulus exhibits a relatively low probability density around zero. The short Maxwell relaxation time and the near-zero yield stress and viscoplastic viscosity show that this representative fit does not correspond to a frozen Maxwell branch with an inactive inelastic mechanism. Instead, rapidly relaxing Maxwell behavior and an almost rate-independent kinematically hardened inelastic response compensate to reproduce the elastic benchmark histories. The shaded regions indicate centered \SI{95}{\percent} marginal intervals. The dashed black line marks the reference value of \(\shearModulus\), the only material parameter present in the E benchmark model; parameters belonging to absent mechanisms have no reference values.}
    \label{fig:results_e_full_candidate_parameters}
\medskip
    \includegraphics[width=0.40\textwidth]
        {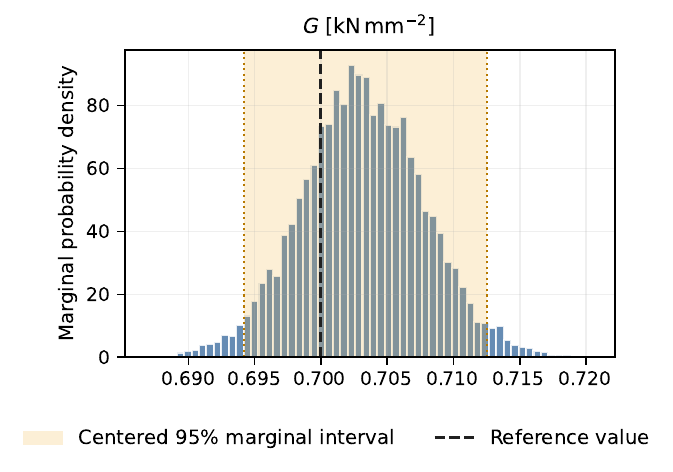}
    \caption{\textbf{E benchmark:} Marginal probability density obtained from samples of the inferred equilibrium modulus density after removal of the Maxwell and inelastic branches and recalibration of the E model. The shaded region indicates the centered \SI{95}{\percent} marginal interval, and the dashed black line marks the reference value from \cref{tab:results_true_parameters}. The reduced model represents the elastic stiffness through \(\shearModulus\) alone.}
    \label{fig:results_e_recalibrated_parameters}
\end{figure}

\noindent\textbf{E benchmark:} For the E benchmark, the model library reproduces the elastic stress response histories through compensation among mechanisms that are absent from the benchmark model. The corresponding marginal densities of the material parameters are shown in \cref{fig:results_e_full_candidate_parameters}.
The reference value of the equilibrium modulus lies far in the tail of the inferred marginal density and the Maxwell modulus exhibits a relatively low probability density around zero. The Maxwell relaxation time is short relative to the loading protocol, while the yield stress and viscoplastic viscosity are close to zero and the kinematic hardening modulus is nonzero. These inferred values are consistent with a rapidly relaxing Maxwell branch and an approximately rate-independent, kinematically hardened inelastic response. Their combined contributions may compensate for the additional stiffness and thereby reproduce an approximately elastic response. 

For this result, the averaged total-order Sobol' indices of $\yieldStress$, $\isoHardeningModulus$, and $\vpViscosity$ lie below the sensitivity analysis threshold, whereas those of $\maxwellShearModulus$, $\maxwellRelaxationTime$, and $\kinHardeningModulus$ remain above it. The sensitivity analysis therefore does not directly identify the E class. Motivated by the possible compensation described above, we consider a mechanics informed candidate reduction. Following the reduction rules detailed in \ref{sec:appendix_admissible_reduction_rules}, the Maxwell modulus, relaxation time, and Maxwell internal variable are removed together. Likewise, the complete inelastic branch is removed together with its yield, hardening, and viscosity parameters and the associated internal variables. The resulting reduced model contains only the equilibrium elastic modulus $\shearModulus$.

After recalibration, $\shearModulus$ alone represents the elastic stiffness. Its inferred marginal density is shown in \cref{fig:results_e_recalibrated_parameters}, and its reference value lies within the centered \SI{95}{\percent} marginal interval. The response metrics reported in \cref{tab:results_evidence_summary} show that the reduced E model reproduces the complete set of synthetic stress response histories. These results support the candidate reduction, while the non-uniqueness of the initial distillation of complete model library remains visible through the inferred parameter density and sensitivity results.\\

\noindent\textbf{VE benchmark:} For the representative VE benchmark, the averaged total-order Sobol' indices of $\yieldStress$, $\isoHardeningModulus$, and $\vpViscosity$ lie below the sensitivity analysis threshold, whereas those of $\shearModulus$, $\maxwellShearModulus$, $\maxwellRelaxationTime$, and $\kinHardeningModulus$ remain above it. The sensitivity analysis therefore does not directly identify the VE class. The distillation results in an inelastic branch that activates almost immediately and may reproduce part of the transient response. This suggests practical indistinguishability between recoverable Maxwell relaxation and rate-dependent viscoplastic flow, as discussed in \ref{sec:appendix_mechanism_indistinguishability}. Interpreting the sensitivity results together with the constitutive mechanics, we consider a reduction in which the complete inelastic branch is removed according to the admissible reduction rules in \ref{sec:appendix_admissible_reduction_rules}. Recalibration of the retained equilibrium and Maxwell parameters then produces the reduced VE model, whose response metrics in \cref{tab:results_evidence_summary} support this reduction.\\

\begin{figure}[!h]
    \centering
    \includegraphics[width=0.75\textwidth]
        {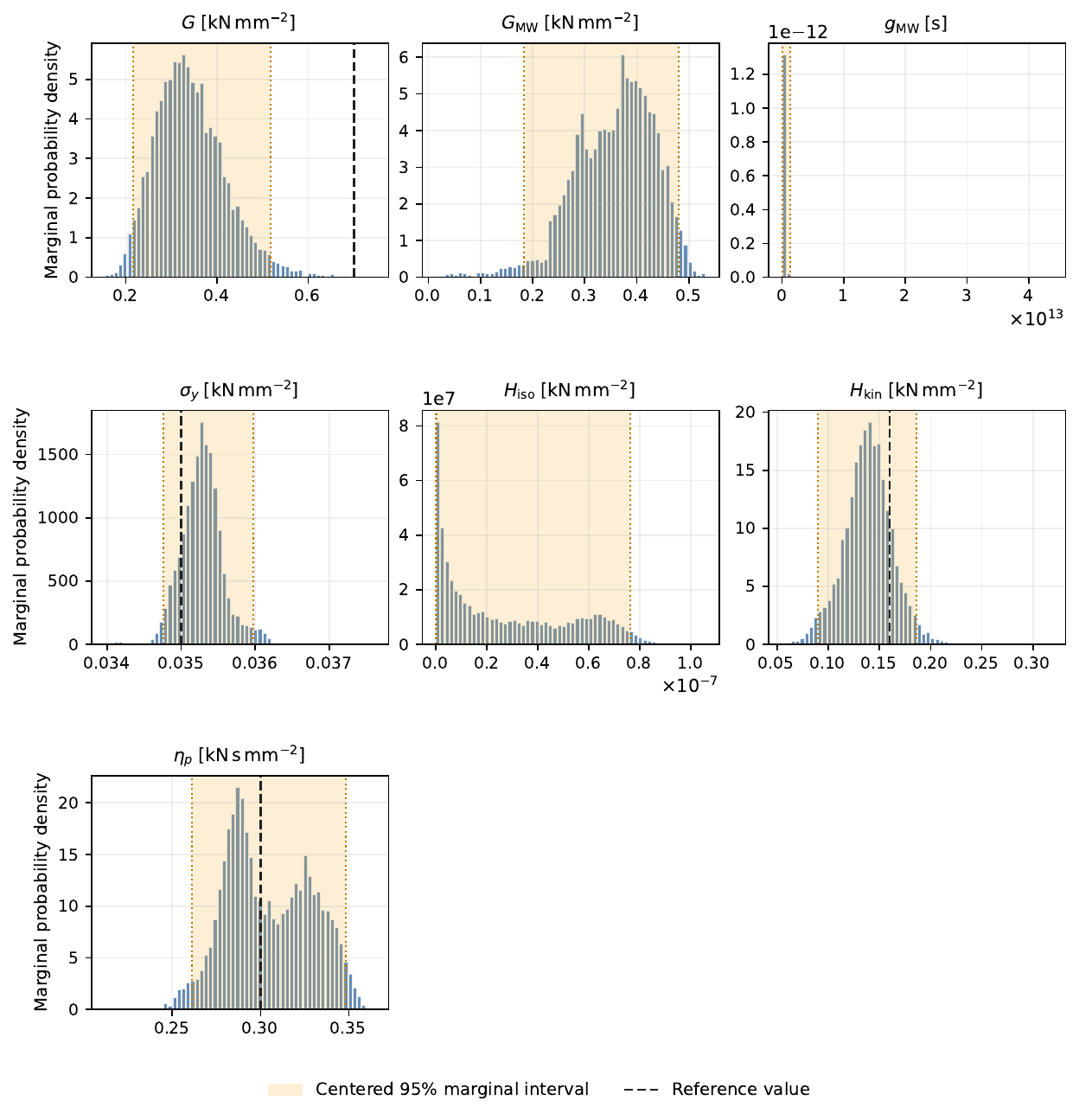}
    \caption{\textbf{EVP benchmark:} Marginal probability densities obtained from samples of the
    material parameter density inferred by fitting the model library to the EVP benchmark. The long relaxation time makes the
    Maxwell spring effectively elastic over the loading protocol. The reduced
    equilibrium modulus and nonzero Maxwell modulus consequently compensate
    through their combined elastic contribution. The shaded regions indicate
    centered \SI{95}{\percent} marginal intervals. Dashed black lines mark the
    reference values of the parameters present in the EVP benchmark model;
    $\maxwellShearModulus$, $\maxwellRelaxationTime$, and $H_{\mathrm{iso}}$ belong to absent mechanisms and have
    no reference values.}
    \label{fig:results_evp_full_candidate_parameters}
\end{figure}

\noindent\textbf{EVP benchmark:} For the EVP benchmark, only the averaged total-order Sobol' index of $\isoHardeningModulus$ lies below the sensitivity analysis threshold, whereas those of the Maxwell parameters remain above it. The sensitivity analysis therefore does not directly identify the EVP class. As shown in \cref{fig:results_evp_full_candidate_parameters}, the inferred Maxwell relaxation time is much longer than the time scale of the loading protocol, while the reference value of the equilibrium modulus lies far in the tail of the inferred marginal density and the Maxwell modulus exhibits a relatively low probability density around zero. These results are consistent with a nearly frozen Maxwell branch that acts as an additional elastic contribution. The equilibrium and Maxwell moduli may therefore compensate through the effective modulus $G_{\mathrm{eff}}=\shearModulus+\maxwellShearModulus$, as discussed in \ref{sec:appendix_mechanism_indistinguishability}.

Based on this mechanical interpretation, we consider a reduction in which the complete Maxwell branch and the unsupported isotropic hardening contribution are removed according to the reduction rules detailed in \ref{sec:appendix_admissible_reduction_rules}. Recalibration of the retained parameters then produces the reduced EVP model. Its response metrics in \cref{tab:results_evidence_summary} are comparable to those of the model library, supporting this reduction without implying that the compensating mechanisms are uniquely identified by the available data.\\

\noindent The reduced parameter marginal densities for the VE and EVP benchmarks are reported in \ref{sec:appendix_results_parameter_marginals}.

\section{Conclusions}
\label{sec:conclusions}

This work extends statistical model distillation from hyperelasticity to inelastic constitutive behavior within the theory of incompressible \acp{GSM}. To the best of our knowledge, this is the first framework for the discovery of inelastic constitutive models within the theory of \acp{GSM} with quantified uncertainty in the identified material parameters. Test-specific \ac{GP} posteriors represent the uncertainty in the underlying measured stress responses, while a \ac{NF} represents the joint material parameter density shared by all mechanical tests. This density is determined by matching the mechanically induced and target response densities using the Wasserstein-1 distance. Sobol' sensitivity analysis and mechanically admissible reduction rules are then used to discover a reduced constitutive model, followed by recalibration in the reduced parameter space. When the constitutive structure is known and fixed in advance, the sensitivity analysis and model reduction can be omitted, and the framework can be used directly for material parameter calibration with quantified uncertainty.

The results demonstrate that the constitutive structures of all five benchmark models can be recovered from noisy stress-strain data and that the uncertainty in their material parameters can be quantified. For the viscoelastic-viscoplastic benchmark, all candidate mechanisms were retained. This case therefore demonstrated material parameter calibration with quantified uncertainty without model reduction. For the viscoelastic-elastoplastic benchmark, the sensitivity analysis and reduction rules directly identified the reduced constitutive class. The elastic, viscoelastic, elastic-viscoplastic  benchmarks revealed a more challenging situation. Mechanisms absent from the benchmark model remained influential in the complete candidate model because different mechanisms compensated for one another over the finite loading protocol. In these cases, sensitivity alone could not identify the reduced model. 
In these cases, mechanically admissible reduction rules are necessary to complement the sensitivity analysis. Such rules are formulated in this work based on the underlying constitutive mechanics.

\section*{CRediT authorship contribution statement}
\textbf{Atharva Potnis:} Conceptualization, Methodology, Software, Validation, Investigation, Visualization, Formal analysis, Writing - Original Draft, Writing - Review \& Editing \textbf{Jorge-Humberto Urrea-Quintero:} Conceptualization, Methodology, Formal analysis, Supervision, Writing - Original Draft, Writing - Review \& Editing \textbf{David Anton:} Conceptualization, Methodology, Formal analysis, Supervision, Writing - Review \& Editing \textbf{Henning Wessels:} Conceptualization, Resources, Supervision, Writing - Review \& Editing, Funding acquisition.

\section*{Declaration of competing interest}
The authors declare that they have no known competing financial interests or personal relationships that could appear to influence the work reported in this paper.

\section*{Acknowledgment}

Atharva Potnis and Henning Wessels acknowledge BMUV 02E12244C: \textit{Verbundprojekt: KI-unterstützte Stoffmodellierung am Beispiel von Bentonit (KI-Stoff), Teilprojekt C}.

\section*{Data availability}

Our research code is available on GitHub and Zenodo \cite{potnis_UQInModelDiscoveryGSM_2026}.

\section*{Use of AI}

AI tools (Codex, ChatGPT, Writefull) were used for brainstorming, obtaining suggestions for the analysis, conducting literature research, performing an internal review of the draft, and improving the written text. The final review and editing were done by the authors, who take full responsibility for the content.

\clearpage

\bibliographystyle{elsarticle-num}
\bibliography{literature}

\clearpage

\appendix

\section{Incompressible material point update}
\label{sec:appendix_inc_material_point_update}

This appendix describes the predictor-corrector procedure used to solve the discrete constitutive equations in \cref{eq:cauchy_stress_update}. For notational simplicity, the test superscript $(\indTests)$ is omitted. Given the prescribed strain $\strainTensor_{n+1}$, the previous internal variables $\internalVars_n$, the time increment $\Delta t_n$, and the material parameters $\materialParams$, the update proceeds as follows. Since the strain and all tensor-valued internal variables are trace-free, the deviatoric projections are omitted.

\begin{enumerate}[label=(\roman*)]

    \item Holding the plastic strain and hardening variables fixed at their values from the previous integration step, the trial Maxwell internal variable is obtained from \cref{eq:inc_discrete_evolution_main,eq:inc_ve_dual_main} as
    \begin{equation}
    \label{eq:appendix_inc_trial_maxwell_update}
        {\maxwellStrain}_{\indMaxwell,n+1}^{\mathrm{tr}} = \frac{{\maxwellStrain}_{\indMaxwell,n}+\frac{\Delta t_n}{\maxwellRelaxationTime}\left(\strainTensor_{n+1}-{\viscoplasticStrain}_n\right)}{1+\Delta t_n/\maxwellRelaxationTime}.
    \end{equation}

    \item The trial deviatoric stress follows from \cref{eq:inc_free_energy_main,eq:inc_discrete_stress_main},
    \begin{equation}
    \label{eq:appendix_inc_trial_stress}
        {\deviatoricStress}_{n+1}^{\mathrm{tr}} = 2\shearModulus\left(\strainTensor_{n+1}-{\viscoplasticStrain}_n\right)+2\maxwellShearModulus\left(\strainTensor_{n+1}-{\maxwellStrain}_{\indMaxwell,n+1}^{\mathrm{tr}}-{\viscoplasticStrain}_n\right).
    \end{equation}
    Eliminating the Maxwell internal variable from the implicit stress relation yields the algorithmic shear modulus
    \begin{equation}
    \label{eq:appendix_inc_algorithmic_shear_modulus}
        \bar{G}_{n+1} = \shearModulus+\frac{\maxwellShearModulus}{1+\Delta t_n/\maxwellRelaxationTime}.
    \end{equation}

    \item The yield function in \cref{eq:inc_overstress_force_main} is evaluated at the trial state,
    \begin{equation}
    \label{eq:appendix_inc_trial_overstress}
        \phi_{\mathrm{y},n+1}^{\mathrm{tr}} = \sqrt{\frac{3}{2}}\norm{\ten{q}_{n+1}^{\mathrm{tr}}}-\yieldStress-\isoHardeningModulus{\isoHardeningVar}_n,
    \end{equation}
    where $\ten{q}_{n+1}^{\mathrm{tr}}={\deviatoricStress}_{n+1}^{\mathrm{tr}}-\kinHardeningModulus{\kinHardeningVar}_n$ is the trial effective deviatoric stress and $\norm{\ten{q}_{n+1}^{\mathrm{tr}}}$ denotes again the Frobenius norm of $\ten{q}_{n+1}^{\mathrm{tr}}$. 

    \item If $\phi_{\mathrm{y},n+1}^{\mathrm{tr}}\leq0$, the trial state is accepted and this step is skipped. Otherwise, the joint evolution law in \cref{eq:inc_constitutive_equations_abstract_main}, together with the dual dissipation potentials in \cref{eq:inc_vp_dual_main,eq:inc_rate_independent_dual_main}, gives the plastic and hardening increments
    \begin{equation}
    \label{eq:appendix_inc_plastic_internal_increments}
        \Delta{\viscoplasticStrain}_n = \Delta{\kinHardeningVar}_n = \Delta\gamma_n\ten{N}_{n+1}, \qquad \Delta{\isoHardeningVar}_n = \sqrt{\frac{2}{3}}\Delta\gamma_n,
    \end{equation}
    where $\Delta\gamma_n=\norm{\Delta{\viscoplasticStrain}_n}$ is the scalar plastic increment. Eliminating the Maxwell internal variable from the implicit stress relation gives
    \begin{equation}
    \label{eq:appendix_inc_stress_correction}
        \deviatoricStress_{n+1} = {\deviatoricStress}_{n+1}^{\mathrm{tr}}-2\bar{G}_{n+1}\Delta{\viscoplasticStrain}_n.
    \end{equation}
    The corresponding effective deviatoric stress satisfies $\ten{q}_{n+1}=\ten{q}_{n+1}^{\mathrm{tr}}-(2\bar{G}_{n+1}+\kinHardeningModulus)\Delta\gamma_n\ten{N}_{n+1}$. The correction is radial, such that the flow direction is obtained from the trial state,
    \begin{equation}
    \label{eq:appendix_inc_trial_flow_direction}
        \ten{N}_{n+1} = \frac{\ten{q}_{n+1}^{\mathrm{tr}}}{\norm{\ten{q}_{n+1}^{\mathrm{tr}}}}.
    \end{equation}
    Substituting the plastic and hardening increments into the yield function gives
    \begin{equation}
    \label{eq:appendix_inc_corrected_overstress}
        \phi_{\mathrm{y},n+1} = \phi_{\mathrm{y},n+1}^{\mathrm{tr}}-\left[\sqrt{\frac{3}{2}}\left(2\bar{G}_{n+1}+\kinHardeningModulus\right)+\sqrt{\frac{2}{3}}\isoHardeningModulus\right]\Delta\gamma_n.
    \end{equation}
    For $\vpViscosity>0$, the implicit Perzyna evolution requires $\phi_{\mathrm{y},n+1}=\sqrt{2/3}(\vpViscosity/\Delta t_n)\Delta\gamma_n$. Combining this relation with \cref{eq:appendix_inc_corrected_overstress} yields
    \begin{equation}
    \label{eq:appendix_inc_plastic_increment}
        \Delta\gamma_n = \frac{\phi_{\mathrm{y},n+1}^{\mathrm{tr}}}{\sqrt{\frac{2}{3}}\left(\frac{\vpViscosity}{\Delta t_n}+\isoHardeningModulus\right)+\sqrt{\frac{3}{2}}\left(2\bar{G}_{n+1}+\kinHardeningModulus\right)}.
    \end{equation}
    The rate-independent specialization follows from the consistency condition $\phi_{\mathrm{y},n+1}=0$, which corresponds to the limit $\vpViscosity\rightarrow0^+$ in \cref{eq:appendix_inc_plastic_increment}.

    The plastic strain and hardening variables are updated by adding the increments in \cref{eq:appendix_inc_plastic_internal_increments} to their previous values. Consistency with the implicit Maxwell evolution requires the correction
    \begin{equation}
    \label{eq:appendix_inc_corrected_maxwell_update}
        {\maxwellStrain}_{\indMaxwell,n+1} = {\maxwellStrain}_{\indMaxwell,n+1}^{\mathrm{tr}}-\frac{\Delta t_n}{\maxwellRelaxationTime+\Delta t_n}\Delta{\viscoplasticStrain}_n.
    \end{equation}
    The updated deviatoric stress is obtained from \cref{eq:appendix_inc_stress_correction}.

    \item The pressure $\pressure_{n+1}$ is determined from the loading-specific stress condition in \cref{eq:pressure_closure_main}, and the Cauchy stress is recovered using \cref{eq:inc_constitutive_equations_abstract_main}.

\end{enumerate}

The update assumes $\Delta t_n>0$, $\bar{G}_{n+1}>0$, nonnegative hardening moduli, and a positive yield stress for an active plastic branch. An active Maxwell branch requires $\maxwellShearModulus>0$ and $\maxwellRelaxationTime>0$. For models without a Maxwell branch, its evolution and stress contribution are omitted, and $\bar{G}_{n+1}=\shearModulus$. For models without a plastic branch, the plastic strain is zero, steps~(iii) and~(iv) are skipped, and the trial state is accepted directly.

\section{Constitutive mechanism compensation and indistinguishability in \acp{GSM}}
\label{sec:appendix_mechanism_indistinguishability}

This appendix provides the constitutive analysis underlying
\cref{subsec:gsm_mechanism_identifiability}. 
The analysis identifies the conditions under which different
constitutive mechanisms compensate for each other and produce identical
or similar stress histories.\\

\noindent\textbf{Equilibrium elasticity and a frozen Maxwell branch:} Using the constitutive equations in \cref{eq:inc_constitutive_equations_abstract_main}, the thermodynamic driving force in \cref{eq:inc_dissipative_forces_main}, and the dual dissipation potential in \cref{eq:inc_ve_dual_main}, the Maxwell evolution equation becomes
\begin{equation}
\label{eq:appendix_maxwell_evolution}
    \dot{\maxwellStrain}_{\indMaxwell} = \frac{1}{\maxwellRelaxationTime}\dev{\strainTensor-\maxwellStrain_{\indMaxwell}-\viscoplasticStrain},
\end{equation}
where $\dev{\bullet}$ denotes the deviatoric part of a second-order tensor. When $\maxwellRelaxationTime$ is much larger than the duration of every mechanical test, the Maxwell strain evolves only weakly. For bounded strain and plastic strain histories, the limit $\maxwellRelaxationTime\rightarrow\infty$, together with the initial condition $\maxwellStrain_{\indMaxwell}(0)=\ten{0}$, yields $\maxwellStrain_{\indMaxwell}(t)\rightarrow\ten{0}$ over every finite test duration. The deviatoric stress obtained from \cref{eq:inc_free_energy_main,eq:inc_constitutive_equations_abstract_main} then reduces to
\begin{equation}
\label{eq:appendix_effective_elastic_response}
    \deviatoricStress \rightarrow 2G_{\mathrm{eff}}\dev{\strainTensor-\viscoplasticStrain}, \qquad G_{\mathrm{eff}}=\shearModulus+\maxwellShearModulus.
\end{equation}
In this limit, $\shearModulus$ and $\maxwellShearModulus$ are structurally non-identifiable individually, since the constitutive response depends on them only through their sum $G_{\mathrm{eff}}$. For large but finite relaxation times, changes in $\shearModulus$ can be compensated by opposite changes in $\maxwellShearModulus$. If the resulting differences in the stress responses are small relative to the observation noise, the two mechanisms remain practically indistinguishable.\\

\noindent\textbf{Viscoelastic relaxation and viscoplastic flow:} The Maxwell and Perzyna mechanisms are mechanically distinct. The Maxwell evolution in \cref{eq:appendix_maxwell_evolution} produces recoverable, time-dependent deformation governed by $\maxwellRelaxationTime$. The evolution of the viscoplastic strain and the associated hardening variables follows from \cref{eq:inc_constitutive_equations_abstract_main} using the Perzyna-type dual dissipation potential in \cref{eq:inc_vp_dual_main}. This mechanism produces irreversible, rate-dependent deformation when the yield function in \cref{eq:inc_overstress_force_main} is positive. The rate dependence is controlled by $\vpViscosity$.

Both Maxwell relaxation and viscoplastic flow can reduce the stress during strain holds. Over a finite collection of ramps and holds, the two mechanisms may therefore produce similar stress histories. Unloading helps distinguish their contributions, as viscoplastic deformation can produce residual stresses upon return to zero total strain. If these differences are small relative to the observation noise, the two mechanisms may remain practically indistinguishable. Consequently, an accurate reconstruction of the observed stress histories does not necessarily imply a correct identification of the underlying constitutive mechanisms.\\

\noindent\textbf{Isotropic and kinematic hardening:} The two hardening mechanisms enter the yield function in \cref{eq:inc_overstress_force_main} differently. Isotropic hardening expands the elastic domain through $\isoHardeningModulus\isoHardeningVar$, whereas kinematic hardening translates it through $\kinHardeningModulus\kinHardeningVar$.

Under monotonic proportional loading, both mechanisms contribute to the apparent post-yield stiffness and may therefore produce similar stress histories. Load reversal helps distinguish their contributions, as kinematic hardening modifies the yield stress in the reverse loading direction. If the loading protocols provide insufficient reverse plastic deformation or the differences in the stress responses are small relative to the observation noise, the two mechanisms may remain practically indistinguishable. Consequently, an accurate reconstruction of the observed stress histories may be achieved with different combinations of isotropic and kinematic hardening.

\section{Admissible reduction rules}
\label{sec:appendix_admissible_reduction_rules}

The mechanics-based reduction rules used to translate the sensitivity results into reduced constitutive models are summarized in \cref{tab:appendix_admissible_reduction_rules}. Note that the reduction procedure is mechanics-informed, not an arbitrary selection among all subsets of the seven material parameters. Sensitivity results for individual parameters are mapped to complete, mechanically admissible constitutive mechanisms to define a valid reduced model within the complete constitutive library. The reduced model need not coincide with one of the five benchmark models in \cref{tab:results_true_parameters}.

\begin{table}[!htb]
\centering
\caption{Mechanics-based reduction rules used to translate the sensitivity analysis results into reduced constitutive models.}
\label{tab:appendix_admissible_reduction_rules}
\small
\begin{tabularx}{\textwidth}{
>{\raggedright\arraybackslash}p{0.23\textwidth}
>{\raggedright\arraybackslash}X
>{\raggedright\arraybackslash}p{0.30\textwidth}
}
\toprule
Reduction rule outcome
&
Constitutive interpretation
&
Dependent quantities removed or modified
\\
\midrule
Maxwell mechanism unsupported
&
Remove the complete Maxwell branch from the free energy and dual dissipation
potential.
&
\(\maxwellShearModulus\), \(\maxwellRelaxationTime\), and \(\maxwellStrain_{\indMaxwell}\)
\\
\addlinespace
Inelastic mechanism unsupported
&
Remove the complete plastic or viscoplastic branch.
&
\(\yieldStress\), \(\vpViscosity\),
\(\isoHardeningModulus\), \(\kinHardeningModulus\),
\(\viscoplasticStrain\), \(\isoHardeningVar\), and
\(\kinHardeningVar\)
\\
\addlinespace
Inelastic mechanism retained but rate dependence unsupported
&
Select the rate-independent limit and use the return-mapping update.
&
Remove \(\vpViscosity\) from the parameter vector and replace the Perzyna
evolution by the rate-independent update.
\\
\addlinespace
Isotropic hardening unsupported
&
Remove the isotropic hardening contribution.
&
\(\isoHardeningModulus\) and \(\isoHardeningVar\)
\\
\addlinespace
Kinematic hardening unsupported
&
Remove the kinematic hardening contribution.
&
\(\kinHardeningModulus\) and \(\kinHardeningVar\)
\\
\bottomrule
\end{tabularx}
\end{table}

The equivalences derived above are exact only in particular limiting regimes. For finite parameter values, distinguishability depends on the duration, amplitude, rate, hold periods, and reversals of the loading protocol, as well as on the observation noise. A nonzero Sobol' index therefore establishes that a parameter influences the fitted full candidate model, but does not by itself establish that its associated constitutive mechanism is uniquely required by the data.

\section{Mechanical test program}\label{sec:appendix_inc_strain_loading_program}

\begin{figure}[!htbp]
    \centering
    \includegraphics[width=\textwidth]{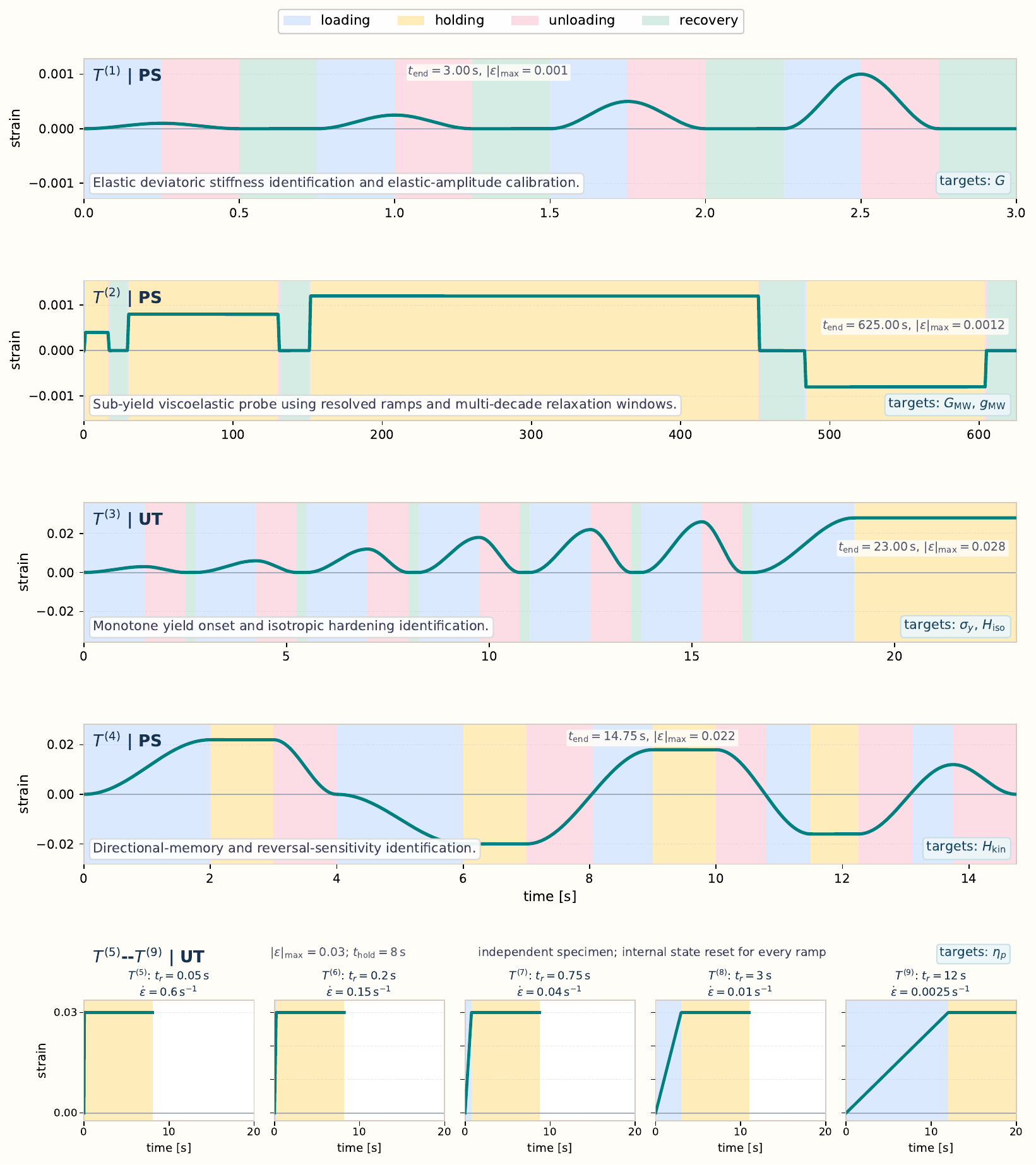}
    \caption{Prescribed scalar strain histories for the four standalone tests $T^{(1)}$-$T^{(4)}$ and the five independent rate-specific tests. Every $T^{(5)}-T^{(9)}$ test begins from the same undeformed state; it is not a continuation of another $T^{(5)}$ rate history. The scalar histories are mapped to incompressible strain tensors by the loading operators in \cref{tab:inc_loading_operators_main}. Shaded regions distinguish loading, holding, unloading, reversal, and recovery segments.}
    \label{fig:appendix_inc_strain_loading_program}
\end{figure}

This appendix gives the exact amplitudes and durations of the strain histories in the mechanical test program defined in \cref{sec:data}. The program combines \acf{UT} and \acf{PS} tests. It contains $\numTests = 9$ tests in total: $T^{(1)}$--$T^{(4)}$ and five-member rate test family $T^{(5)}$--$T^{(9)}$. All nine tests are performed independently and begin from the undeformed reference state; material history is retained only within each test. The mechanism labels in \cref{tab:appendix_inc_loading_program_details} indicate the main response features that each test was designed to expose. The prescribed histories are visualized in \cref{fig:appendix_inc_strain_loading_program}.
\begin{table}[!hbt]
\centering
\caption{Implemented incompressible mechanical test program used for the \ac{GP}, \ac{NF}, and Sobol' sensitivity studies.}
\label{tab:appendix_inc_loading_program_details}
\small
\begin{tabularx}{\textwidth}{
l
l
l
>{\raggedright\arraybackslash}X
>{\raggedright\arraybackslash}X
}
\toprule
Test & Mode & Observable & Prescribed strain history and durations & Main role \\
\midrule
$T^{(1)}$ & \acs{PS} & $\sigma_{xx}-\sigma_{yy}$ & peaks $(1.0,2.5,5.0,10.0)\times 10^{-4}$; each block: $\SI{0.25}{\second}$ ramp, $\SI{0.25}{\second}$ unload, and $\SI{0.25}{\second}$ rest; total $\SI{3.0}{\second}$ & small-amplitude deviatoric elastic stiffness probe \\
$T^{(2)}$ & \acs{PS} & $\sigma_{xx}-\sigma_{yy}$ & positive peaks $(4,8,12)\times 10^{-4}$ and reverse peak $-8\times 10^{-4}$; $\SI{1}{\second}$ ramps and unloads; positive holds $(15,100,300)\,\si{\second}$ and reverse hold $\SI{120}{\second}$; recovery rests $(12,20,30,20)\,\si{\second}$; total $\SI{625.0}{\second}$ & subyield viscoelastic amplitude and relaxation time probe \\
$T^{(3)}$ & \acs{UT} & $\sigma_{xx}$ & peaks $(3,6,12,18,22,26)\times 10^{-3}$; each block: $\SI{1.5}{\second}$ ramp, $\SI{1}{\second}$ unload, and $\SI{0.25}{\second}$ rest; final $\SI{2.5}{\second}$ ramp to $2.8\times 10^{-2}$ and $\SI{4}{\second}$ hold; total $\SI{23.0}{\second}$ & monotone yield onset and isotropic hardening probe \\
$T^{(4)}$ & \acs{PS} & $\sigma_{xx}-\sigma_{yy}$ & successive targets $(2.2,0,-2.0,1.8,-1.6,1.2,0)\times 10^{-2}$ with ramp durations $(2,1,2,2,1.5,1.5,1)\,\si{\second}$; holds $(1,1,1,0.75)\,\si{\second}$; total $\SI{14.75}{\second}$ & reversal and directional memory probe \\
$T^{(5)}$ & \acs{UT} & $\sigma_{xx}$ & ramp from $0$ to $3.0\times 10^{-2}$ in $\SI{0.05}{\second}$, then $\SI{8}{\second}$ hold; total $\SI{8.05}{\second}$ & extreme-rate viscoplastic response \\
$T^{(6)}$ & \acs{UT} & $\sigma_{xx}$ & ramp from $0$ to $3.0\times 10^{-2}$ in $\SI{0.20}{\second}$, then $\SI{8}{\second}$ hold; total $\SI{8.20}{\second}$ & ultra-fast-rate viscoplastic response \\
$T^{(7)}$ & \acs{UT} & $\sigma_{xx}$ & ramp from $0$ to $3.0\times 10^{-2}$ in $\SI{0.75}{\second}$, then $\SI{8}{\second}$ hold; total $\SI{8.75}{\second}$ & very-fast-rate viscoplastic response \\
$T^{(8)}$ & \acs{UT} & $\sigma_{xx}$ & ramp from $0$ to $3.0\times 10^{-2}$ in $\SI{3}{\second}$, then $\SI{8}{\second}$ hold; total $\SI{11}{\second}$ & fast-rate viscoplastic response \\
$T^{(9)}$ & \acs{UT} & $\sigma_{xx}$ & ramp from $0$ to $3.0\times 10^{-2}$ in $\SI{12}{\second}$, then $\SI{8}{\second}$ hold; total $\SI{20}{\second}$ & moderate-rate viscoplastic response \\
\bottomrule
\end{tabularx}
\end{table}
The roles of the integration and measurement grids are defined in \cref{sec:data}. The measurement grid is selected from the integration grid using the normalized change in slope of a noise-weighted cubic smoothing spline fitted to the noisy scalar stress history. Points are retained throughout the complete history, with increased density in regions where the response changes rapidly. In these regions, score-weighted refinement is continued until the linear interpolation error is below \(\num{5e-3}\) of the testwise stress range. The spline is used only for measurement grid selection.

\begin{figure}[!t]
    \centering
    \includegraphics[width=0.8\textwidth]{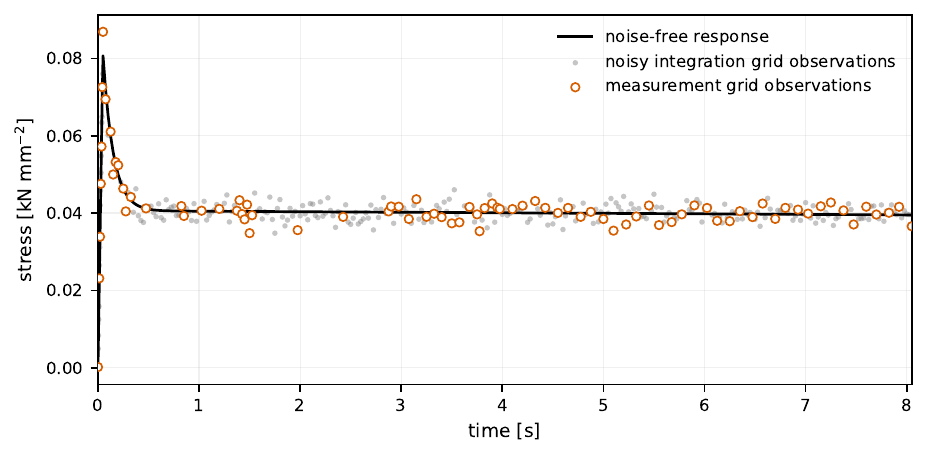}
    \caption{Representative measurement grid selection for the fastest ramp-hold test $T^{(5)}$ of the VEVP benchmark. The figure shows the noise-free response, the noisy observations on the 341-point integration grid, and the 82 measurements retained on the measurement grid. The adaptive procedure retains more points near the sharp stress peak and fewer points during the slowly varying relaxation response.}
    \label{fig:appendix_gradient_selection}
\end{figure}

The fastest ramp-hold test $T^{(5)}$ provides a representative example because its sharp loading peak is followed by a long, slowly varying hold. This combination makes the distinction between the complete numerical integration grid and the compact measurement grid especially clear. \Cref{fig:appendix_gradient_selection} shows how the selection retains dense support near the localized stress peak while using fewer points over the subsequent relaxation response.
The retained points form the measurement grid defined in \cref{sec:data}. The temporary split used for \ac{GP} fitting and interpolation checks does not define another grid and does not modify the loading protocol or the constitutive model.
\clearpage

\section{Evaluation metrics}\label{sec:appendix_parameter_uq_diagnostics}

This appendix defines the evaluation metrics for the parameters and stres responses reported in the numerical results. For parameter $\kappa_i$ under the inferred material parameter density, the centered \SI{95}{\percent} marginal interval is 
\begin{equation}\label{eq:appendix_parameter_marginal_interval}
    I_i^{95} = \left[Q_{0.025}\!\left(\kappa_i\right),
    Q_{0.975}\!\left(\kappa_i\right)\right],
\end{equation}
where $Q_q(\kappa_i)$ is its $q$ quantile. A known reference value is included when $\kappa_i^\star\in I_i^{95}$. Note that this metric is used to evaluate the marginal coverage of the material parameters but not of their joint coverage.

The accuracy of the mean response is measured by the \acf{RMSE} and the \acf{R2}. For either the target response density or the induce response density, these metrics are evaluated on the complete stacked response vector as 
\begin{equation}\label{eq:appendix_response_rmse}
    \mathrm{RMSE}
    =
    \left[
        \frac{1}{\numFuncPoints}
        \sum_{\indFuncPoints=1}^{\numFuncPoints}
        \left(
            \left[\mathbb{E}[\func]\right]_{\indFuncPoints}
            -
            \left[\referenceResponseVector\right]_{\indFuncPoints}
        \right)^2
    \right]^{1/2},
\end{equation}
and
\begin{equation}\label{eq:appendix_response_r2}
    R^2
    =
    1-
    \frac{
        \displaystyle
        \sum_{\indFuncPoints=1}^{\numFuncPoints}
        \left(
            \left[\referenceResponseVector\right]_{\indFuncPoints}
            -
            \left[\mathbb{E}[\func]\right]_{\indFuncPoints}
        \right)^2
    }{
        \displaystyle
        \sum_{\indFuncPoints=1}^{\numFuncPoints}
        \left(
            \left[\referenceResponseVector\right]_{\indFuncPoints}
            -
            \frac{1}{\numFuncPoints}
            \sum_{j=1}^{\numFuncPoints}
            \left[\referenceResponseVector\right]_{j}
        \right)^2
    }.
\end{equation}
Here, $\mathbb{E}[\func]$ denotes the mean of the response density being evaluated, and $j$ is a dummy index used to compute the arithmetic mean of the reference response. The \ac{RMSE} has the same unit as stress, whereas the \ac{R2} value is dimensionless.

Response coverage is evaluated separately for the \ac{GP} posterior and the induced response density. Let $I_{\bullet,\indTests,\indFuncPointsTesti}^{95}$ denote the centered marginal \SI{95}{\percent} interval at response coordinate $\indFuncPointsTesti$ of test $T^{(\indTests)}$, where the placeholder $\bullet$ in subscript stands for either \ac{GP} or \ac{NF}. The interval for \ac{GP} is obtained from the \ac{GP} posterior, whereas that for \ac{NF} is approximated by propagating the inferred material parameter density through the constitutive model through Monte Carlo sampling. The coverage of test $T^{(\indTests)}$ and the total coverage are
\begin{equation}
\label{eq:appendix_response_coverage}
\begin{aligned}
\coverageFor{\bullet}^{(\indTests)}
&=
\frac{100}{\numFuncPointsTesti}
\sum_{\indFuncPointsTesti=1}^{\numFuncPointsTesti}
\mathbf{1}\!\left\{
[\referenceResponseVectorTest]_{\indFuncPointsTesti}
\in I_{\bullet,\indTests,\indFuncPointsTesti}^{95}
\right\},
\\
\coverageFor{\bullet}
&=
\frac{100}{\numFuncPoints}
\sum_{\indTests=1}^{\numTests}
\sum_{\indFuncPointsTesti=1}^{\numFuncPointsTesti}
\mathbf{1}\!\left\{
[\referenceResponseVectorTest]_{\indFuncPointsTesti}
\in I_{\bullet,\indTests,\indFuncPointsTesti}^{95}
\right\},
\end{aligned}
\end{equation}
where $\numFuncPoints=\sum_{\indTests=1}^{\numTests}\numFuncPointsTesti$. Both intervals are evaluated on the complete measurement grid, with the reference synthetic response used for comparison. The total $\coverageFor{\bullet}$ gives equal weight to every response coordinate.

\clearpage

\section{Hyperparameters and computational settings}\label{sec:appendix_hyperparameters}

The \ac{GP} model, model distillation, and Sobol' sensitivity analysis are described in \cref{sec:model_distillation}. \Cref{tab:appendix_hyperparameters_gp,tab:appendix_hyperparameters_distillation} give the numerical settings used for these steps and for generating the synthetic observations. We do not claim to have found the optimal hyperparameters. However, the selected hyperparameters ultimately have led to good results in all five benchmarks.

\begin{table}[!hbt]
\centering
\caption{Numerical settings for synthetic observation noise and
testwise \ac{GP} inference.}
\label{tab:appendix_hyperparameters_gp}
{\small
\begin{tabularx}{\textwidth}{>{\raggedright\arraybackslash}p{0.35\textwidth}X}
\toprule
Setting & Value \\
\midrule
auxiliary deterministic calibration
& complete seven-parameter model library with positive parameters;
eight initializations, at most $\num{800}$ residual evaluations each \\
\ac{GP} model
& exact GPyTorch regression \cite{gardner_gpytorch_2018};
zero mean and the \ac{ARD} squared-exponential covariance function
in \cref{eq:gsm_gp_ard_rbf_kernel} \\
input features
& four features defined in \cref{eq:gsm_gp_input_vector};
standardized separately for each test using the fitting inputs,
with standard deviations bounded below by $\num{1e-12}$ \\
stress scaling
& fitting stresses and noise standard deviations divided by the
same testwise scale, without mean subtraction; posterior quantities
returned to stress units \\
fitting and validation
& \SI{70}{\percent} of measurement-grid observations used for fitting;
the remainder used for validation; posterior evaluated on the
complete measurement grid \\
\ac{GP} optimization
& Adam \cite{kingma_ADAM_2015}; five initializations,
$\num{250}$ iterations each, learning rate $\num{0.08}$;
retain the largest log marginal likelihood \\
arithmetic & float64 \\
observation-noise parameters
& $\relativeErrorStddev=\num{5e-2}$ and
$\minErrorStddev=\num{1e-2}$, both dimensionless \\
\bottomrule
\end{tabularx}
}
\end{table}

\begin{table}[!p]
\centering
\caption{Numerical settings for \ac{NF}, Wasserstein-1 minimization and Sobol' sensitivity analysis.}
\label{tab:appendix_hyperparameters_distillation}
{\small
\begin{tabularx}{\textwidth}{>{\raggedright\arraybackslash}p{0.39\textwidth}X}
\toprule
setting & value \\
\midrule
\multicolumn{2}{l}{\textbf{Normalizing flow}} \\
\midrule
software framework & \texttt{normflows} \cite{stimper_normflows_2023} \\
base density & standard multivariate normal \\
masked affine autoregressive transformations $\nfNumTransforms$ & $\num{4}$ \\
masked autoregressive blocks per transformation & $\num{1}$ \\
hidden layer width and activation & $4\numMaterialParams$ and LeakyReLU \\
\midrule
\multicolumn{2}{l}{\textbf{Wasserstein-1 minimization}} \\
\midrule
critics & one critic for each of the nine test responses; equal objective weight $1/9$ per critic \\
critic hidden layers & $\num{2}$ \\
critic hidden width and activation & four times the number of measurement grid points of the corresponding test, with
Softplus activation \\
critic regularization & spectral normalization and gradient penalty \\
critic updates per NF update & $\num{2}$ \\
response standardization's standard deviation floor
& $\num{1e-12}$ in the stress units used in the implementation \\
NF updates & $\num{20000}$ \\
\ac{GP} and model response samples per update & $\num{512}$ fresh \ac{GP} posterior samples and $\num{512}$ mechanically generated response samples \\
gradient penalty coefficient $\lipschitzPenaltyCoefficient$ & $\num{10}$ \\
critic optimizer and learning rate & AdamW \cite{loshchilov_AdamW_2018}, $\num{1e-4}$ \\
NF optimizer, initial learning rate, and learning rate decay & RMSprop \cite{tieleman_RMSprop_2012}, $\num{5e-4}$, and $\num{0.9999}$ \\
\midrule
\multicolumn{2}{l}{\textbf{Sobol' sensitivity analysis}} \\
\midrule
index and sampling method & total-order Sobol' index and Saltelli sampling \cite{saltelli_sensitivityIndices_2002,saltelli_sensitivityAnalysis_2010} \\
NF samples used to determine bounds & $\num{8192}$ \\
centered empirical marginal interval used for bounds & $\SI{80}{\percent}$, $[Q_{0.10},Q_{0.90}]$ \\
Saltelli base samples & $\num{4096}$ \\
constitutive model evaluations per batch & $\num{256}$ \\
Sobol' aggregation & duration-normalized average over physical time for each test, followed by equal weighting of the nine tests \\
Sobol' sensitivity analysis threshold $\tau_{\mathrm S}$ & $\num{0.002}$ \\
\bottomrule
\end{tabularx}
}
\end{table}
\clearpage

\section{Material parameter densities for VE and EVP benchmarks}
\label{sec:appendix_results_parameter_marginals}

\begin{figure}[!hbt]
    \centering
    \includegraphics[width=0.70\textwidth]
        {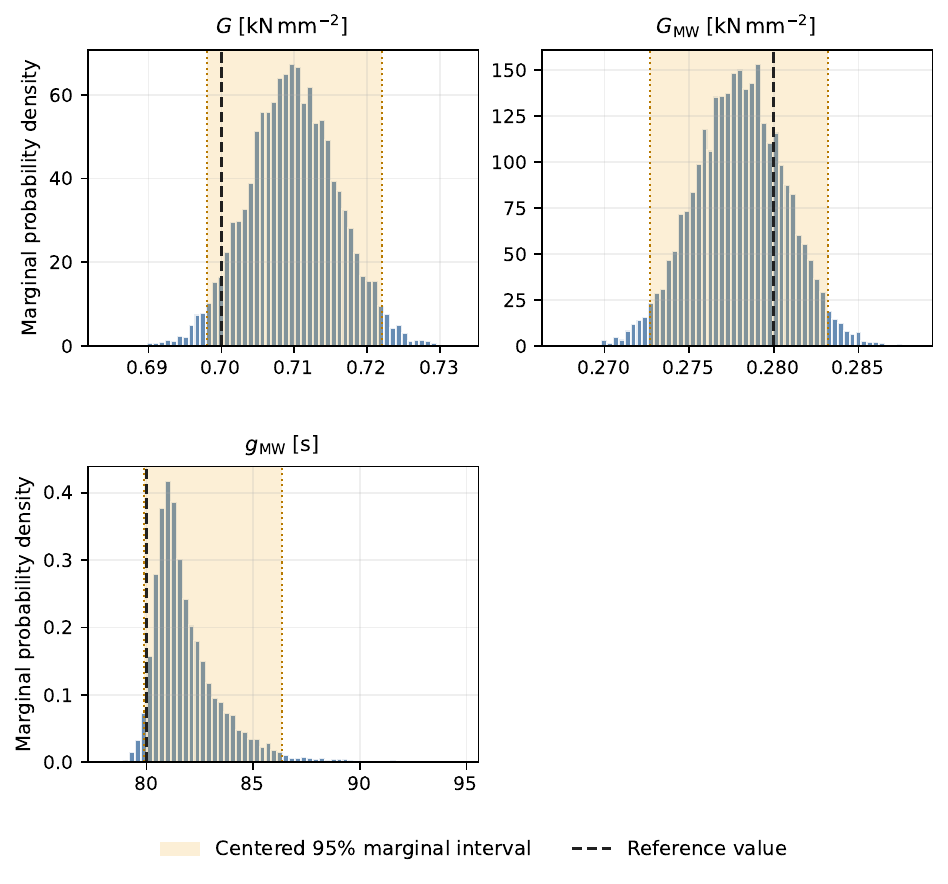}
    \caption{\textbf{VE benchmark:} Marginal probability densities obtained from samples of the
    inferred material parameter density after reduction informed by mechanics and recalibration for the VE synthetic data. The shaded regions indicate the
    centered \SI{95}{\percent} marginal
    intervals, and the dashed black lines indicate the reference values.}
    \label{fig:appendix_results_ve_recalibrated_parameters}
\end{figure}

\begin{figure}[!hbt]
    \centering
    \includegraphics[width=0.70\textwidth]
        {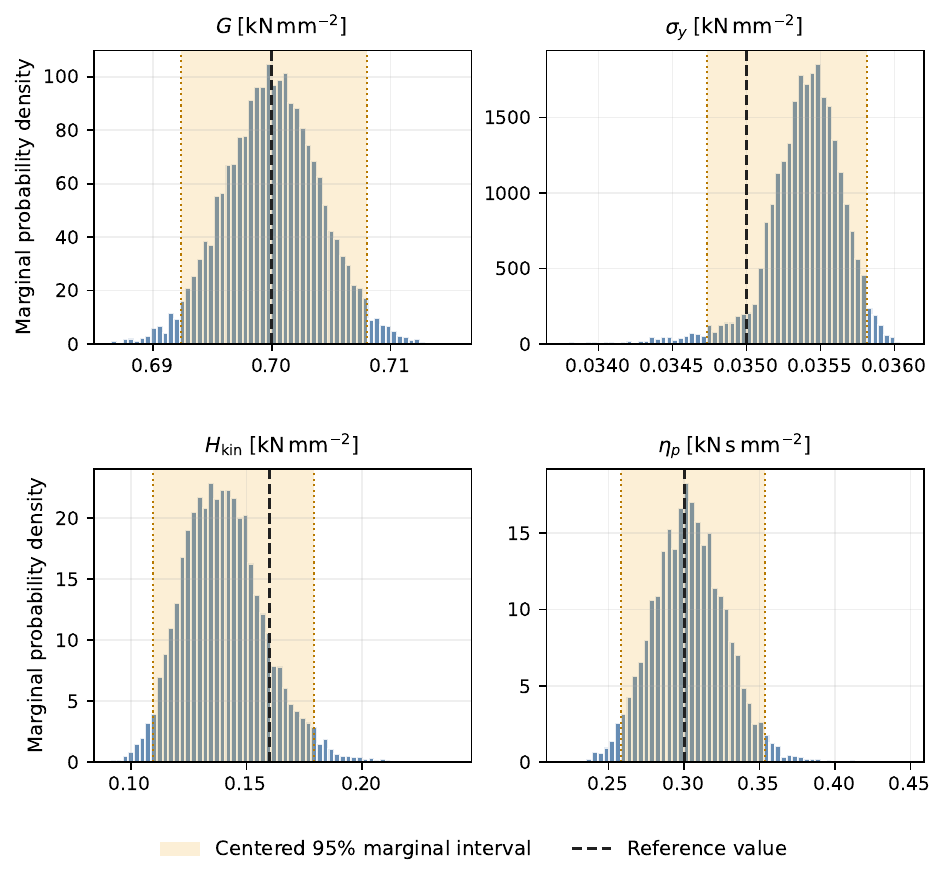}
    \caption{\textbf{EVP benchmark:} Marginal probability densities obtained from samples of the
    inferred material parameter density after reduction informed by mechanics and recalibration for the EVP synthetic data. The shaded regions indicate the centered
    \SI{95}{\percent} marginal intervals, and the dashed black lines indicate
    the reference values.}
    \label{fig:appendix_results_evp_recalibrated_parameters}
\end{figure}

The parameter densities before and after reduction for the E benchmark are reported in \cref{sec:results} in \cref{fig:results_e_full_candidate_parameters,fig:results_e_recalibrated_parameters}. The material parameter marginal densities after mechanics-informed reduction and recalibration for the VE and EVP synthetic data are reported in \cref{fig:appendix_results_ve_recalibrated_parameters,fig:appendix_results_evp_recalibrated_parameters}. The shaded regions are the centered \SI{95}{\percent} marginal intervals, and the dashed black lines mark the reference values from \cref{tab:results_true_parameters}. Every reference value of the reduced material parameters lies within its corresponding centered marginal interval.

\section{Validation of the quantified uncertainty}
\label{sec:appendix_repeated_uq_validation}

The quantified uncertainty is assessed for different realizations of observation noise, \ac{NN} initialization, and \ac{GP} posterior sampling during distillation. For run $j$, the base seeds for observation noise, \ac{GP} training and posterior sampling, and \ac{NF} training are $42000+j$, $52000+j$, and $1729+j$, respectively, with $j=0,\ldots,49$ for the VEVP benchmark and $j=0,\ldots,9$ for the four remaining benchmarks. The reference material parameters and loading protocol remain fixed. The VEVP benchmark, whose reference constitutive model includes all mechanisms in the model library, is evaluated over 50 runs, while the E, VE, EVP, and VEEP benchmarks are each evaluated over ten runs. Parameter coverage is assessed only for the VEVP benchmark, as sensitivity analysis retains the complete model library in all 50 runs. In contrast, response coverage is evaluated across all benchmarks, allowing comparisons even when the discovered constitutive models differ. \Cref{tab:appendix_repeated_response_coverage} summarizes the response coverage defined in \ref{sec:appendix_parameter_uq_diagnostics}, averaged over the runs of each benchmark. 

\begin{table}[!htbp]
\centering
\caption{Response coverage averaged over repeated runs for each benchmark. The columns report the percentage of measurement grid coordinates at which the noise-free reference stress lies within the centered \SI{95}{\percent} marginal intervals of the \ac{GP} posterior and the response density induced by the distilled material parameter density modeled by the \ac{NF}.}
\label{tab:appendix_repeated_response_coverage}
\small
\renewcommand{\arraystretch}{1.12}
\begin{tabular}{lccc}
\toprule
Benchmark & Runs & $\coverageFor{\mathrm{GP}}$ (\%) & $\coverageFor{\mathrm{NF}}$ (\%) \\
\midrule
VEVP & 50 & \num{93.06} & \num{81.57} \\
E    & 10 & \num{93.06} & \num{100.00} \\
VE   & 10 & \num{92.47} & \num{87.05} \\
EVP  & 10 & \num{93.39} & \num{79.80} \\
VEEP & 10 & \num{94.84} & \num{78.87} \\
\bottomrule
\end{tabular}
\end{table}

\subsection{VEVP benchmark: 50 runs}

\Cref{tab:appendix_vevp_parameter_inclusion} reports the total number and percentage of runs for which the centered \SI{95}{\percent} marginal intervals contain the reference parameters. Coverage varies between compensating parameters, with particularly low coverage for the Maxwell relaxation time $\maxwellRelaxationTime$. The representative VEVP results presented in the main text correspond to run $j=15$, with observation noise seed $42015$, \ac{GP} seed $52015$, and \ac{NF} seed $1744$.

To examine uncertainty in a combined constitutive quantity, we also evaluate the small-strain Maxwell relaxation response
\begin{equation}
\label{eq:appendix_maxwell_relaxation_fingerprint}
 R_{\mathrm M}(t)
 =
 \shearModulus+\maxwellShearModulus\exp\!\left(-t/\maxwellRelaxationTime\right).
\end{equation}
For each run, the joint \ac{NF} samples of $(\shearModulus,\maxwellShearModulus,\maxwellRelaxationTime)$ are transformed through \cref{eq:appendix_maxwell_relaxation_fingerprint} before centered \SI{95}{\percent} intervals are formed. This preserves the inferred dependencies among these parameters. The corresponding reference values are included in \SIrange{96}{100}{\percent} of the runs at the four evaluation times listed in \cref{tab:appendix_vevp_parameter_inclusion}, despite the lower coverage of the individual compensating Maxwell parameters. \Cref{tab:appendix_vevp_response_coverage} reports the response coverage for the nine individual mechanical tests.

\begin{table}[!htbp]
\centering
\caption{Reference value inclusion in centered \SI{95}{\percent} intervals
over the 50 VEVP benchmark runs: (a) marginal material parameter
intervals; (b) intervals of the Maxwell relaxation response
$R_{\mathrm M}(t)$ defined in
\cref{eq:appendix_maxwell_relaxation_fingerprint}.}
\label{tab:appendix_vevp_parameter_inclusion}
\small
\renewcommand{\arraystretch}{1.08}
\begin{tabular}{lcc}
\toprule
Quantity & Included runs & Coverage (\%) \\
\midrule
\multicolumn{3}{l}{\textbf{(a) Material parameters}} \\
\midrule
$\shearModulus$ & 47/50 & 94 \\
$\maxwellShearModulus$ & 35/50 & 70 \\
$\maxwellRelaxationTime$ & 11/50 & 22 \\
$\yieldStress$ & 36/50 & 72 \\
$\isoHardeningModulus$ & 27/50 & 54 \\
$\kinHardeningModulus$ & 48/50 & 96 \\
$\vpViscosity$ & 47/50 & 94 \\
\midrule
\multicolumn{3}{l}{\textbf{(b) Maxwell relaxation response}} \\
\midrule
$\SI{15}{\second}$  & 50/50 & 100 \\
$\SI{100}{\second}$ & 48/50 & 96 \\
$\SI{120}{\second}$ & 49/50 & 98 \\
$\SI{300}{\second}$ & 50/50 & 100 \\
\bottomrule
\end{tabular}
\end{table}

\begin{table}[!htbp]
\centering
\caption{Testwise response coverage averaged over the 50 VEVP benchmark runs, evaluated on the complete measurement grid of each test.}
\label{tab:appendix_vevp_response_coverage}
\small
\renewcommand{\arraystretch}{1.08}
\begin{tabular}{lcc}
\toprule
Test & $\coverageFor{\mathrm{GP}}^{(\indTests)}$ (\%) & $\coverageFor{\mathrm{NF}}^{(\indTests)}$ (\%) \\
\midrule
$T^{(1)}$     & \num{92.43} & \num{67.73} \\
$T^{(2)}$     & \num{94.22} & \num{85.87} \\
$T^{(3)}$     & \num{93.80} & \num{40.87} \\
$T^{(4)}$     & \num{93.43} & \num{83.05} \\
$T^{(5)}$ & \num{92.39} & \num{98.65} \\
$T^{(6)}$ & \num{92.81} & \num{99.01} \\
$T^{(7)}$ & \num{93.15} & \num{99.12} \\
$T^{(8)}$ & \num{90.93} & \num{97.88} \\
$T^{(9)}$ & \num{92.85} & \num{97.12} \\
\bottomrule
\end{tabular}
\end{table}

\subsection{E, VE, EVP, and VEEP benchmarks: 40 runs in total}

\Cref{tab:appendix_uq_trials_e_ve,tab:appendix_uq_trials_evp_veep} report the final results of all ten runs for the E, VE, EVP and VEEP discovery benchmarks. Bold rows identify the representative runs reported in the main text. For E, VE, and EVP, interpreting the sensitivity results together with the mechanics informed reduction rules gives the reference constitutive class in all ten runs of each benchmark. For VEEP, the sensitivity analysis selects the reference class in nine runs. In run~0, kinematic hardening is also retained, giving the six parameter model without viscoplastic viscosity $\vpViscosity$.

\begin{table}[!htbp]
\centering
\caption{Repeated model discovery results for the E and VE benchmarks. Response coverage is evaluated on the complete measurement grid.
The \ac{RMSE} is given in $\si{\kilo\newton\per\square\milli\metre}$ and \ac{R2} is unitless. Bold rows identify the representative runs reported in the main text.}
\label{tab:appendix_uq_trials_e_ve}
\small
\renewcommand{\arraystretch}{1.08}
\begin{tabular}{@{}lrrrr@{}}
\toprule
Run & RMSE & $R^2$ & $\coverageFor{\mathrm{GP}}$ (\%) & $\coverageFor{\mathrm{NF}}$ (\%) \\
\midrule
\multicolumn{5}{l}{\textbf{E benchmark}} \\
\midrule
\textbf{0} & \textbf{\num{1.605e-04}} & \textbf{\num{0.9999}} & \textbf{96.1} & \textbf{100.0} \\
1 & \num{2.537e-05} & \num{1.0000} & 92.7 & 100.0 \\
2 & \num{6.403e-05} & \num{1.0000} & 90.0 & 100.0 \\
3 & \num{1.672e-04} & \num{0.9999} & 90.6 & 100.0 \\
4 & \num{4.036e-05} & \num{1.0000} & 95.8 & 100.0 \\
5 & \num{9.324e-05} & \num{1.0000} & 92.7 & 100.0 \\
6 & \num{2.619e-05} & \num{1.0000} & 95.2 & 100.0 \\
7 & \num{3.272e-05} & \num{1.0000} & 94.0 & 100.0 \\
8 & \num{1.403e-05} & \num{1.0000} & 97.1 & 100.0 \\
9 & \num{1.090e-04} & \num{1.0000} & 86.2 & 100.0 \\
\midrule
\multicolumn{5}{l}{\textbf{VE benchmark}} \\
\midrule
\textbf{0} & \textbf{\num{4.125e-04}} & \textbf{\num{0.9998}} & \textbf{93.7} & \textbf{89.0} \\
1 & \num{9.603e-05} & \num{1.0000} & 93.9 & 86.7 \\
2 & \num{1.659e-04} & \num{1.0000} & 92.5 & 86.5 \\
3 & \num{1.902e-04} & \num{1.0000} & 88.7 & 86.8 \\
4 & \num{3.345e-05} & \num{1.0000} & 94.7 & 87.6 \\
5 & \num{1.273e-04} & \num{1.0000} & 92.9 & 85.8 \\
6 & \num{5.713e-05} & \num{1.0000} & 88.6 & 81.0 \\
7 & \num{5.392e-05} & \num{1.0000} & 93.9 & 89.7 \\
8 & \num{1.415e-04} & \num{0.9998} & 92.1 & 87.5 \\
9 & \num{6.069e-05} & \num{1.0000} & 93.7 & 90.0 \\
\bottomrule
\end{tabular}
\end{table}

\begin{table}[!htbp]
\centering
\caption{Repeated model discovery runs for the EVP and VEEP benchmarks. Response coverage is evaluated on the complete measurement grid.
The \ac{RMSE} is given in $\si{\kilo\newton\per\square\milli\metre}$ and \ac{R2} is unitless. Bold rows identify the representative runs reported in the main text.}
\label{tab:appendix_uq_trials_evp_veep}
\small
\renewcommand{\arraystretch}{1.08}
\begin{tabular}{@{}lrrrr@{}}
\toprule
Run & RMSE & $R^2$ & $\coverageFor{\mathrm{GP}}$ (\%) & $\coverageFor{\mathrm{NF}}$ (\%) \\
\midrule
\multicolumn{5}{l}{\textbf{EVP benchmark}} \\
\midrule
0 & \num{4.738e-04} & \num{0.9996} & 95.2 & 79.7 \\
1 & \num{3.948e-04} & \num{0.9997} & 96.5 & 88.1 \\
2 & \num{4.234e-04} & \num{0.9997} & 89.8 & 89.2 \\
\textbf{3} & \textbf{\num{3.443e-04}} & \textbf{\num{0.9997}} & \textbf{93.9} & \textbf{91.0} \\
4 & \num{3.371e-04} & \num{0.9998} & 94.0 & 88.8 \\
5 & \num{4.050e-04} & \num{0.9997} & 93.0 & 87.6 \\
6 & \num{4.050e-04} & \num{0.9997} & 90.0 & 80.7 \\
7 & \num{3.643e-04} & \num{0.9997} & 94.9 & 88.5 \\
8 & \num{6.473e-03} & \num{0.9222} & 97.7 & 14.5 \\
9 & \num{3.464e-04} & \num{0.9998} & 89.0 & 90.0 \\
\midrule
\multicolumn{5}{l}{\textbf{VEEP benchmark}} \\
\midrule
0 & \num{2.953e-04} & \num{0.9998} & 96.3 & 85.3 \\
1 & \num{2.424e-04} & \num{0.9998} & 97.3 & 61.8 \\
2 & \num{3.179e-04} & \num{0.9998} & 90.6 & 86.9 \\
3 & \num{2.678e-04} & \num{0.9999} & 92.5 & 87.3 \\
4 & \num{2.756e-04} & \num{0.9998} & 94.8 & 70.8 \\
5 & \num{2.786e-04} & \num{0.9998} & 93.5 & 60.4 \\
6 & \num{2.529e-04} & \num{0.9999} & 98.5 & 82.1 \\
\textbf{7} & \textbf{\num{2.585e-04}} & \textbf{\num{0.9998}} & \textbf{94.3} & \textbf{85.0} \\
8 & \num{2.453e-04} & \num{0.9999} & 96.4 & 84.0 \\
9 & \num{2.758e-04} & \num{0.9999} & 94.2 & 85.3 \\
\bottomrule
\end{tabular}
\end{table}

\end{document}